\RequirePackage[2024-06-01]{latexrelease}
\documentclass[reprint,aps,prl,superscriptaddress]{revtex4-2}

\usepackage{amsmath, amssymb, times, hyperref, array, bbm}
\usepackage{microtype}
\usepackage{graphicx}
\usepackage{longtable}
\usepackage[usenames,dvipsnames,table]{xcolor}
\hypersetup{colorlinks=false}

\newcommand{\e}{\mathrm{e}}
\DeclareUrlCommand\lean{\urlstyle{tt}}%
\makeatletter\g@addto@macro\UrlBreaks{\do\_}\makeatother
\newcommand{\heading}[1]{\par\medskip\noindent{\bfseries #1}\par\nopagebreak\smallskip}
\newcolumntype{L}[1]{>{\raggedright\arraybackslash\leftskip=4pt\rightskip=4pt plus 1fil}p{#1}}

\renewcommand{\thetable}{\arabic{table}}
\begin{document}
\title{Machine-checked limits of topological qubits}

\author{Henry~F.~Legg}
\affiliation{SUPA, School of Physics and Astronomy, University of St Andrews,
North Haugh, St Andrews, KY16 9SS, United Kingdom}
\maketitle

\textbf{Machine-checkable proofs, in languages such as Lean, have let artificial intelligence begin to change mathematics, because an AI agent can test every step it proposes against the checker. Physics has no such target that can be checked purely \emph{in silico}, since a physical claim must ultimately agree with reality. However, wherever theoretical physics describes reality even approximately, machine-checkable bounds can be proved within the mathematics of that description. Here, we prove such bounds in Lean from explicit physical premises and evaluate them with highly optimistic measured values, so that we can benchmark a technology against a best-case scenario based on current measurements. As an example, we consider proposed topological qubits based on Majorana zero modes. We find that, even with optimistic inputs, current purported topological devices are far from the more stringent requirements that potentially useful protection imposes on materials, readout, and device stability. In particular, with the fastest quantum dot readout that we found, the splitting of the zero modes estimated for a purported topological qubit exceeds the limit for useful protection without calibration by more than two orders of magnitude. Until these requirements are met, any topological qubit will require calibration and correction much like conventional qubits. Even if the requirements are met, we prove that the errors of a topological qubit cannot fall below a floor set by readout and quasiparticle poisoning, which topology does not protect and which already limit conventional superconducting qubits. This raises the question of what a topological qubit, if realised, would actually gain compared with the conventional qubits that are already widely utilised in current quantum computers.}

\begin{figure}[!t]
\includegraphics{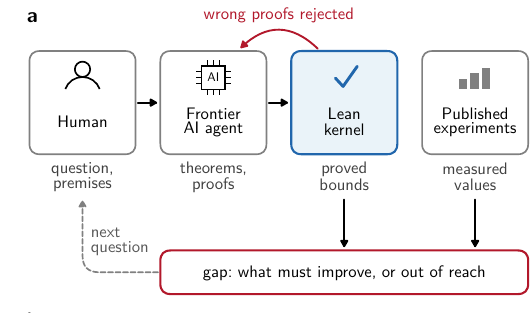}\\[4pt]
\includegraphics{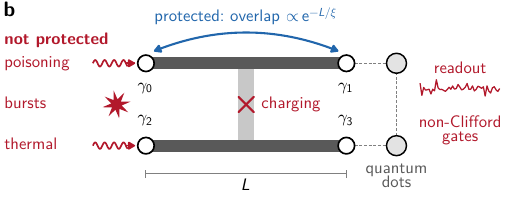}
\caption{\textbf{Machine-checked bounds evaluated with highly favourable measured values.} \textbf{a,} Workflow. A human poses the question and states the physical premises, a frontier AI agent writes theorems and proofs in Lean with each premise as an explicit hypothesis, and the Lean kernel accepts a proof only if every step is correct (blue), returning wrong proofs to the agent (red arrow). The bounds proved in Lean are then evaluated with highly optimistic measured values of their inputs. The gap between what a bound requires and what has been measured (red box) shows what must improve, or that the requirement is out of reach, and sets the next question (dashed arrow). \textbf{b,} Proposed measurement-based topological qubit (tetron): two wires of length $L$ (dark grey), joined by a superconducting backbone (light grey), with four Majorana zero modes $\gamma_0,\dots,\gamma_3$ (circles) and quantum dots for readout coupled to $\gamma_1$ and $\gamma_3$ (grey discs). In this proposal, topology would protect only part of the residual splitting $E$ of the zero modes, namely the overlap of the two zero modes of each wire (blue), which falls exponentially with $L/\xi$, where the coherence length $\xi$ is the length over which each zero mode decays into the wire. The part of $E$ set by the relative charging energy of the wires and the Josephson link in the backbone (red cross) is not protected. Quasiparticle poisoning, thermal excitation, and correlated bursts, which act on the island, and readout and non-Clifford gates, which act on the measurement, are not protected by topology, even in the topological phase (red).}
\label{fig1}
\end{figure}

Artificial intelligence (AI) now contributes to mathematics at the frontier of research, for instance through the autonomous resolution of nine open Erd\H{o}s problems~\cite{Tsoukalas2026} and a proposed human--AI proof of the Riemann hypothesis, released with a Lean formalisation~\cite{Alpoge2026}. Such progress rests on a target that a machine can check. A proof in Lean, a programming language for mathematics, is accepted by a small trusted kernel only if every step follows from the axioms~\cite{Lean4}, so an AI agent can test every step it proposes and learn from what fails.

In contrast, no computational kernel can check whether the models and approximations behind a physical claim agree with measurement. That said, where theoretical physics describes reality accurately, bounds proved within the mathematics of a model also hold for the systems that the model describes, to the accuracy of the description. Such bounds can be proved in Lean with each physical premise entered as an explicit hypothesis, so that the kernel checks the implication from premises to bound [see Fig.~\ref{fig1}(a)]. Evaluating each bound with highly favourable measured values of its inputs then shows which quantity must improve and by how much, or that a requirement is out of reach of the values measured so far. Conversely, an experimental result that clearly exceeds a bound can show that one of the premises of the bound is incorrect or that the result has been misinterpreted.

Quantum computing is a natural first application of a machine-checked workflow, since the threshold of an error-correcting code~\cite{Google2025} sets a quantitative target for a proved bound. Topological quantum computing has been proposed as a way to reduce the overhead of error correction at the level of the physical qubit~\cite{Kitaev2003}. In the most prominent proposals, quantum information is stored nonlocally in the fermion parity shared by Majorana zero modes at the ends of topological superconducting wires~\cite{Kitaev2001,Lutchyn2010,Oreg2010}. The idea is that local perturbations then cannot change the stored information, except through a residual splitting of the zero modes, which is predicted to be suppressed exponentially with the length of the wire, $L$, as $\e^{-L/\xi}$. Here, $\xi\sim\hbar v/\Delta$ is the coherence length, i.e., the length over which each zero mode decays into the wire, with $v$ the Fermi velocity and $\Delta$ the topological gap. However, the topological phase has not been conclusively established in any platform~\cite{Yazdani2023,Hess2023,Legg2025TGP}, and claims to have realised Majorana zero modes and to have measured the parity of such modes~\cite{Aghaee2025,Tetron2025} remain strongly disputed~\cite{Legg2025TGP,Legg2026MA}.

\begin{figure}[!t]
\includegraphics{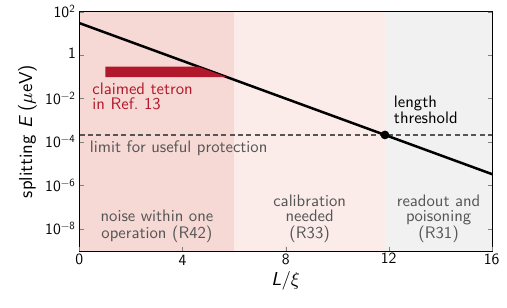}
\caption{\textbf{The readout sets a length threshold for topological protection.} Splitting $E$ of the zero modes of a wire of length $L$ and coherence length $\xi$. Black line: the exponential envelope $c\Delta\,\e^{-L/\xi}$ predicted for a topological wire, with $c\Delta=30\,\mu$eV. Dashed line: the limit for useful protection, i.e., the largest splitting that can be left untracked, about $200$\,peV for the fastest dot readout that we found and an error budget of $10^{-4}$ (R35). The two lines cross at the length threshold of Eq.~\eqref{eq:tradeoff}, $L/\xi\approx12$ (circle). The shading marks the three regimes that we consider. In wires shorter than the length threshold, the splitting must be calibrated (R33). For $L/\xi\le6$ (darker shading), no correction at a zero of the splitting, at a fixed operating point, keeps the rotation within the tolerance if the charge noise measured on quantum dots acts on the wire and extends to the frequency of an operation, which are premises (R42). In longer wires (grey), the qubit is limited by the readout and by quasiparticle poisoning (R31). Red: the purported tetron device of Ref.~\citenum{Tetron2025}, drawn from the stated lower bound, $L/\xi\gtrsim1$, to the envelope. Taken at face value, the splitting of each wire of $0.1$ to $0.3\,\mu$eV on average estimated in that work is more than $5\times10^4$ times the limit at the readout rate that it claims and more than 400 times the limit shown. The bar ends where a topological wire with this envelope would have the same splitting, which does not imply that the device follows the envelope or hosts zero modes.}
\label{figthr}
\end{figure}

In this work, we apply the approach of machine-checked bounds to measurement-based topological qubits~\cite{Karzig2017,Aasen2025}. Each input either comes from experiments independent of the claims under test or is a value claimed for a purported device and stated as such. We take every input at face value, without implying that it is correct. We find that the readout limits the splitting that a qubit can tolerate without tracking it. A splitting that falls as $\e^{-L/\xi}$ stays within this limit only in wires longer than a length threshold, $L/\xi\gtrsim12$ for the fastest readout that we found and an error budget of $10^{-4}$ (Fig.~\ref{figthr}). In contrast, the splitting of a wire that Ref.~\citenum{Tetron2025} estimates for its purported device exceeds the limit at the readout rate claimed in the same reference more than $5\times10^4$ times. A qubit made of two such wires could then meet the limit only if the splittings of the two wires were tuned to cancel to better than one part in $5\times10^4$ (R35). With the fastest readout that we found in place of the claimed one, the estimated splitting still exceeds the limit more than 400 times.

In wires shorter than the length threshold, the splitting must instead be calibrated, as in a conventional qubit. For the material, we find that reaching the length threshold in nearly every wire of a processor requires a mobility two to ten times higher than entering the topological phase, which itself remains disputed~\cite{Legg2025TGP,Legg2026MA}. Finally, wires longer than the length threshold remain limited by the readout and by quasiparticle poisoning, which also limit superconducting qubits such as the transmon~\cite{Koch2007}.

\heading{Bounds proved from explicit premises}

The bounds derived below and their evaluation with measured values are statements about the physics of a topological qubit and would be informative without Lean or any other proof checker. Many of the individual steps are mathematically simple and several of the bounds express physics that was known qualitatively~\cite{Karzig2017}. Formal proof adds certainty about the premises of each bound, since every measured input and every physical premise appears in Lean as a named hypothesis rather than an axiom and the kernel accepts a theorem only if the bound follows from these hypotheses alone. It is therefore clear which premise would have to fail for a topological qubit to do much better than a bound allows and, as long as the premises hold, how far the measured values are from what is required (Extended Data Tables~1 and 3).

Our bounds rest on 1253 theorems, lemmas, and definitions in Lean, built on the Mathlib library of formalised mathematics~\cite{Mathlib2020}, which the kernel accepts without any axioms beyond the standard ones of Lean (see Methods). Labels R1--R43 refer to the proved results and labels A, C, and I to the physical premises, criteria, and measured inputs (Extended Data Tables~1 and 3). AI agents did most of the formal work and of the analysis (see Methods). Every step could in principle have been done before, but searching the literature for highly favourable values of each input and writing proofs of this length would have taken far longer, whereas the kernel allows proofs written by AI agents to be trusted without re-deriving them.

As in mathematics, formal proof also allows AI agents to accumulate known results. A result that the kernel has accepted can be used through its statement alone, so that an agent can build on earlier results without retaining their proofs in its context window, the text that a language model can draw on at once. The statements and proofs of our package together would fill only about a quarter of the $10^6$ tokens that the context window of the models used holds, whereas the statements, which are all that an agent needs to build on the results, amount to less than a tenth. For human readers, the proofs fill around 120 pages when rewritten as conventional mathematics (see Methods).

The premises and inputs are where the approach is most vulnerable. The kernel cannot catch errors in physical inputs, such as a unit conversion by an agent that was off by a factor of 1000, which were found by independent checks against the sources (Extended Data Table~2). Nor can it check that a premise describes a real device. Every input is therefore listed with its source so that any reader can check it (Extended Data Table~3). The independent inputs are highly favourable values that we found, but other data could give somewhat different numbers and measured values can improve.

\heading{Error channels that topology does not protect}

Before asking what topological protection requires, we establish which errors it could remove at all. The six error channels that we consider are the residual splitting of the zero modes, quasiparticle poisoning, thermal excitation, readout, and non-Clifford gates (which Ref.~\citenum{Karzig2017} discusses in its proposal of the tetron), together with correlated bursts (which limit superconducting qubits~\cite{McEwen2022}). The bounds of this section assume anticommuting Majorana operators (A1), weak coupling to an environment in detailed balance (A2, A3), and the standard action of a braid (A10).

For poisoning, the key property is that the fermion parity of a tetron [Fig.~\ref{fig1}(b)], $P=-\gamma_0\gamma_1\gamma_2\gamma_3$, anticommutes with every single Majorana operator $\gamma_j$. Writing each jump operator of a Lindblad generator for poisoning as $J_a=C_a+A_a$, where $C_a$ commutes and $A_a$ anticommutes with $P$, we prove that the expectation value of the parity in a normalised code state decreases at the instantaneous rate
\begin{equation}
\Gamma_P=2\sum_a\langle A_a^\dagger A_a\rangle,
\label{eq:poisoning}
\end{equation}
where $\langle\dots\rangle$ denotes the expectation value in that state (R1). The separation of the zero modes does not forbid such jumps, so the rate of poisoning is set by the quasiparticles of the superconductor and is not guaranteed to fall with $L/\xi$. The charging energy of a floating island suppresses only the jumps that change its charge and does not affect charge-conserving jumps, such as a Cooper pair broken inside the island (R28).

For the poisoning time, we take the mean quasiparticle-free period of $0.4$\,s measured in real time on a Coulomb-blockaded Al island~\cite{Mannila2022}, the superconductor of the purported devices of Refs.~\citenum{Aghaee2025,Tetron2025}. Such a lifetime causes little error by itself, about $2.5\times10^{-6}$ during an operation of $1\,\mu$s, but poisoning is not protected by topology (R1). Furthermore, in islands that combine a semiconductor with Al, the parity lifetime is suppressed exponentially above a certain magnetic field~\cite{Erlandsson2023}.

Three further channels are likewise not suppressed exponentially with the length of the wire (Supplementary Section~S1). After a correlated burst that adds a uniformly random error on the islands supporting a logical operator (A15), every decoder of every stabiliser code fails with probability at least $1/2$, whatever the code distance (R20). In thermal equilibrium, topology acts on the occupation of the excited states only through the size of the gap (A16, R21). Finally, every braid acts on the Majorana operators as a signed permutation, so that braids are Clifford operations and the $T$ gate must come from outside braiding (R3, R4). Poisoning and these three channels are therefore set by the same physics in a topological qubit as in a superconducting qubit, although our theorems do not say which of the two is more exposed to them. The energy splitting is thus the one channel that topology is proposed to suppress, so the remaining question is how small it must be.

\heading{The threshold for topological protection}

How small the energy splitting of the Majorana zero modes must be depends on how long an operation takes. In a measurement-based architecture every operation is a parity measurement of duration $\tau$. During it, a residual splitting $E$ of the zero modes rotates every idle qubit coherently by the angle $E\tau/\hbar$, the readout noise can misassign the outcome, and the parity can switch. We therefore first bound the duration and the error of a measurement, which do not involve topology, and then the splitting that a qubit can tolerate during a measurement. Throughout this section, we assume Gaussian readout noise with a signal-to-noise ratio that grows as $\sqrt{\tau}$ (C2) and a parity that switches as a Poisson process (C3).

For the noise alone to misassign the outcome with a probability below $p$, we prove that the integration time must satisfy
\begin{equation}
\tau\geq\frac{z_p^2}{s^2},
\label{eq:time}
\end{equation}
where $s$ is the signal-to-noise ratio per square root of integration time, which we call the readout rate (see Methods), and $z_p$ is the point below which the tail of the Gaussian readout noise exceeds $p$ (R17, R30). The distribution of the readout noise enters this bound and those below only through $z_p$, so another distribution would change the length required of the wire below only logarithmically (see Methods).

A longer measurement lowers the error from the noise but gives the parity more time to switch. If a measurement also fails when the parity has flipped by the end of the window, we prove that the error of the measurement exceeds $p$ at every integration time whenever
\begin{equation}
s^2\,T\,\frac{-\ln(1-2p)}{2}<z_p^2,
\label{eq:floor}
\end{equation}
where $T$ is the switching time of the parity, which we call the parity lifetime (R5). In Eq.~\eqref{eq:floor}, a measurement counts as failed when the noise misassigns a static signal or when the parity has switched an odd number of times, which is a convention (C4) and not the error of a particular estimator. We note, however, that the convention changes little, since for white Gaussian noise the optimal estimator of the measurement record does better by a factor of at most $2.6$ for our readouts (see Methods). We also prove a floor on the error of every estimator of a sampled record (R41).

Topology enters through the splitting, on which the time of the readout sets a limit. Requiring the rotation to stay below a tolerance $\theta$ during the time of Eq.~\eqref{eq:time}, we prove that a splitting that is not tracked must satisfy $E\le\hbar\theta s^2/z_p^2$, a limit that holds for any wire, since no model of the wire enters it (R35). The splitting of a topological wire is predicted to oscillate with maxima at $c\Delta\,\e^{-L/\xi}$, where $\Delta$ is the topological gap and $c$ a prefactor of order unity. For a splitting of this size, we prove that
\begin{equation}
\frac{L}{\xi}\geq\ln\!\left(\frac{c\,\Delta\,z_p^2}{\hbar\,\theta\,s^2}\right),
\label{eq:tradeoff}
\end{equation}
such that a lower readout rate $s$, i.e., a readout process that needs longer to distinguish the two parities, demands a longer wire (R7).

The exponential form is the only property of the wire that enters Eq.~\eqref{eq:tradeoff}. We prove it for the uniform Kitaev chain, the simplest lattice model of such a wire (R9, R27, R36), and assume it with $c=1$ for a semiconductor wire, in which the Majorana wave functions decay exponentially from the ends~\cite{Klinovaja2012} (A9, A12).

In the following, we refer to the requirement of Eq.~\eqref{eq:tradeoff} as the length threshold, i.e., the threshold for topological protection (see Methods). Between the maxima, the splitting of a given wire is smaller and vanishes at tuned parameters, a case that we consider below.

To evaluate the length threshold, we take the fastest dot readout that we found~\cite{deJong2021}, $s=15\,\mu\mathrm{s}^{-1/2}$, an error budget of $10^{-4}$, the generous tolerance $\theta=2\sqrt{p}$, and $c\Delta=30\,\mu$eV. For these optimistic values, Eq.~\eqref{eq:tradeoff} still requires $L/\xi\gtrsim12$ (R7, Fig.~\ref{figthr}). Inserting the readout rate claimed in Ref.~\citenum{Tetron2025} into Eq.~\eqref{eq:tradeoff} instead raises the requirement to $L/\xi\gtrsim17$. For comparison, the stated requirements are $L/\xi\sim10$ for fault-tolerant operation in Ref.~\citenum{Tetron2025} and $L/\xi\gtrsim20$ in Ref.~\citenum{Aasen2025}; neither work even claims a device beyond $L/\xi\gtrsim1$. Since Eq.~\eqref{eq:tradeoff} is logarithmic in its inputs, a hundred times larger $s^2$ together with a ten times smaller gap would still require $L/\xi\gtrsim5$ (R8, Methods).

Since Ref.~\citenum{Tetron2025} states only $L/\xi\gtrsim1$ for its devices, we compare the splitting directly. The measurement that would test protection in that work is that of the interferometer loop that bridges the two wires, since the splitting of a wire would switch the parity that such a loop is claimed to measure. The authors attribute the switching of this loop mainly to the residual coupling of the zero modes of a wire, i.e., to the channel that topology is proposed to protect. They estimate this coupling, averaged over the two wires, as $0.1$ to $0.3\,\mu$eV from the switching times away from the operating point to which the device is tuned. We take this estimate and the readout rate that the same work claims for the loop, $s\approx1.35\,\mu\mathrm{s}^{-1/2}$, at face value. Inserting the claimed readout rate into the limit $E\le\hbar\theta s^2/z_p^2$, with an error budget of $10^{-4}$ and $\theta=2\sqrt{p}$, we prove $E<2$\,peV, so that the lower end of the estimated coupling, $0.1\,\mu$eV, exceeds the limit more than $5\times10^4$ times (R35). With the fastest dot readout that we found in place of the claimed one, the limit is about $200$\,peV, which the estimated coupling still exceeds more than 400 times (R35, Methods).

Since a tetron has two wires, the splitting of the qubit at fixed total parity is set by the sum of the couplings of the two wires in one parity sector and by the difference in the other (A34)~\cite{Tetron2025,Laubscher2026}. The estimated average coupling therefore exceeds the limit in one sector, whereas in the other sector a qubit would be within the limit only if the two couplings cancel. Since the splitting in that sector bounds the difference of the magnitudes of the two couplings, we prove that these magnitudes must then agree to better than one part in $5\times10^4$ of the average at the claimed readout rate and to better than one part in 400 at the fastest dot readout (R35). Such a cancellation must be tuned and held, i.e., it is a calibration of the kind considered below, and noise that differs between the two wires is not cancelled. In addition, a recent model of that experiment finds that the measurement itself can extend the switching time to microseconds when the coherence time of the idle qubit is only tens of nanoseconds~\cite{Laubscher2026}.

\begin{figure}[!t]
\includegraphics{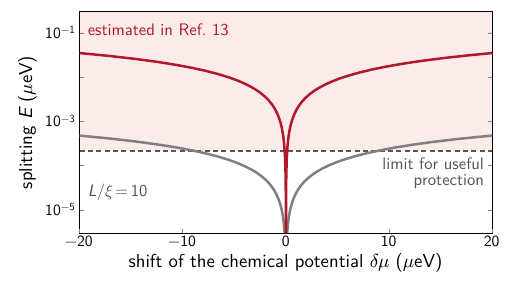}
\caption{\textbf{Holding an untracked splitting below the limit requires tuning near a zero.} Splitting $E$ against the shift $\delta\mu$ of the chemical potential of the wire from a zero of the splitting, for a wire $3\,\mu$m long and the smallest susceptibility of the phase of the oscillation to the chemical potential that we prove for a Rashba wire (A33, I18, R43). Red: an oscillation with the amplitude of $0.1\,\mu$eV estimated in Ref.~\citenum{Tetron2025}. Grey: an oscillation with the amplitude of the envelope of Fig.~\ref{figthr} at $L/\xi=10$, about $1.4$\,neV, which is below the limit within about $9\,\mu$eV of the zero. On the same envelope, the red curve corresponds to $L/\xi\approx5.7$. Dashed line: the limit for useful protection, as in Fig.~\ref{figthr}. In the shaded region, the splitting exceeds the limit. The red curve is below the limit only within about $120$\,neV of the zero, where we prove a bound of $0.19\,\mu$eV for every oscillation of this amplitude and a limit of about $200$\,peV (R33), an interval that shrinks by a factor of $\e$ for each unit of $L/\xi$ by which the wire is shorter. For comparison, the smallest amplitude at $1$\,Hz that we found for the $1/f$ charge noise of quantum dots is $0.54\,\mu$eV, the value claimed for the dots of a purported Majorana device~\cite{Aghaee2025} (I17), which acts on the wire only under the premise A30.}
\label{figcal}
\end{figure}

\heading{Wires shorter than the length threshold: calibration}

In a wire shorter than the length threshold, the splitting at the maxima of its oscillations is too large to be left untracked. In principle, the splitting could instead be measured and corrected for, as the frequency of a transmon is, cancelled by an echo (R10), or removed by tuning the wire to a zero of its oscillations, since the splitting oscillates with the gate voltages and the magnetic field~\cite{Rainis2013}. The purported tetron device already relies on a tuned operating point. Ref.~\citenum{Tetron2025} reports that the plunger voltages of its wires are set to a tuning point that it calls optimal, that this point shifted by about $100\,\mu$V between measurements taken up to five days apart, and that the switching time is shorter away from it (Supplementary Section~S3). We therefore ask what calibration can achieve, first for slow drift and then for the noise within one operation.

A calibration must be repeated whenever the gate voltages drift. For gate voltages that drift as a random walk, as measured in an array of quantum dots~\cite{Rao2025}, we prove an upper bound on the interval between calibrations, which is smaller by a factor of $\e^2\approx7$ for a wire that is shorter by one unit of $L/\xi$, at fixed values of the other inputs (R33). The number of calibrations needed per unit time also grows in proportion to the number of wires (R33).

A wire tuned to a zero of its splitting must in addition be held there. We prove that the largest shift of the chemical potential from the zero for which the splitting stays below the limit shrinks by a factor of $\e$ for each missing unit of $L/\xi$ (R33, Fig.~\ref{figcal}). The shift enters through the phase of the oscillation, $\varphi=k_FL$, with $k_F$ the Fermi wavevector of the wire (A33). From the dispersion of the Rashba wire, we prove that a shift $\delta\mu$ changes the phase by at least $L\,\delta\mu/\hbar v$, with $\hbar v\le168$\,meV\,nm (I18, R43, Methods). For the splitting of a wire estimated in Ref.~\citenum{Tetron2025} and the limit at the fastest dot readout, the allowed shift is then about $0.19\,\mu$eV, i.e., about 3 to 9 times smaller than the amplitude at $1$\,Hz of the charge noise of quantum dots (I17).

A calibration can correct only what can be predicted, whereas charge noise also changes the splitting during an operation. The dephasing of topological qubits by charge noise through the overlap of the zero modes was estimated in Ref.~\citenum{Knapp2018}, which found an exponential dependence on the length and a coherence time of hundreds of nanoseconds for $L\sim5\xi$. Such an estimate is for a qubit without correction. The bound below assumes that the charge noise has a $1/f$ spectrum up to about the inverse duration of an operation (A31) and holds for every correction based on the record of this noise, i.e., on measurements of it taken before and after the operation, at a fixed operating point.

To derive such a bound, we consider a single splitting $E=E_M\cos\varphi$ with a phase $\varphi$ set by the chemical potential of the wire (A11, A33), an operating point $\varphi_0$ that is held during an operation, and Gaussian noise of the phase with the spectrum $A_\varphi^2/f$ at frequency $f$ (A31). During one operation, an idle qubit rotates by the angle $\Theta=\hbar^{-1}\int_0^\tau E\,\mathrm{d}t$. We prove that every correction of this rotation that is based on records of the noise taken outside the operation, including the complete record before and after it, leaves a mean-square error of at least
\begin{equation}
\langle\delta\Theta^2\rangle\ge\left(\frac{E_M\tau}{\hbar}\right)^{\!2}W\left[\kappa_1A_\varphi^2\sin^2\!\varphi_0+\frac{\kappa_1^2A_\varphi^4}{2}\cos^2\!\varphi_0\right],
\label{eq:fastnoise}
\end{equation}
where $\kappa_1\approx0.85$ is the part of the noise within the operation that cannot be predicted from outside it and $W=\e^{-C_0}$, with $C_0$ the variance of the phase noise within the operation, accounts for the average of the splitting over the fast noise (R42, Methods). The proof is for an operation sampled at any number of times and a fixed operating point (A32). The instances below in addition require noise weak enough that $C_0\le0.4$.

The remaining error is of first order in the noise at a zero of the splitting, $\varphi_0=\pi/2$, and of second order at a maximum. As such, a splitting with the exponential envelope (A9) has a second length threshold, and in shorter wires the rotation exceeds the tolerance $\theta$ whatever such a correction does (R42). The bound applies to the splitting of each wire and does not cover noise common to both wires, which can cancel in one parity sector, and a rotation beyond the tolerance is not by itself a lower bound on the error probability (Supplementary Section~S3).

To evaluate the second threshold, the charge noise on the chemical potential of the wire is needed, which to our knowledge has not been measured for a proximitised wire. We therefore take as premises that it is the charge noise measured on gate-defined quantum dots, about $0.5$ to $2\,\mu$eV$/\sqrt{\mathrm{Hz}}$ at $1$\,Hz, multiplied by a transfer factor, and that its $1/f$ spectrum extends to frequencies of the order of the inverse duration of an operation, about $10$ to $100$\,MHz (A30, A31, I17). The smallest of these values is a claimed one~\cite{Aghaee2025}, slightly below those measured independently. With the smallest of these values, a transfer factor of one, the fastest dot readout, an error budget of $10^{-4}$, and the smallest susceptibility of R43, we prove that no such correction reaches the tolerance for $L/\xi\le6$ at a zero of the splitting (R42). For an arbitrary fixed operating point, we prove a bound only at the readout rate claimed in Ref.~\citenum{Tetron2025}, namely $L/\xi\le5$, compared with $L/\xi\le11$ at a zero for the same rate (R42). If the noise acts on the wire reduced by the ratio of the lever arms of the gates on the wire and on a dot, $0.16$ to $0.19$, the bound at a zero becomes $L/\xi\le4$ (R42).

For a transfer factor of one, the theorem at a zero implies that an oscillation of the splitting of a wire with an amplitude of $0.1\,\mu$eV, the lower end of the estimate of Ref.~\citenum{Tetron2025}, exceeds the tolerance at a zero for every such correction. Evaluated numerically with $\kappa_1=0.85$ in place of the weaker constant proved in Lean and with the smallest susceptibility of R43, the second threshold at a zero is $L/\xi\approx7.1$ to $8.3$ for a transfer factor of one, compared with $12$ without calibration. Supplementary Section~S3 gives the corresponding numerical values for the ratio of the lever arms, at a maximum of the splitting, and for a larger susceptibility.

In summary, a qubit with wires shorter than the length threshold relies on its calibration, as a conventional qubit does. For gate voltages that drift as a random walk, the required rate of calibration increases exponentially as the wire becomes shorter (R33). A correction based on the record of the noise taken before and after each operation, at a fixed operating point, can also replace only part of the missing length. Under the premises above, the proved bounds imply that such a correction at a zero of the splitting stands in for fewer than six units of $L/\xi$ for a transfer factor of one and fewer than eight for the ratio of the lever arms (R7, R42). In comparison, the splitting of a wire estimated in Ref.~\citenum{Tetron2025} exceeds the limit by a factor that corresponds to six to seven units. The bound does not cover a scheme that modulates the gates faster than one operation or that senses the chemical potential of the wire during an operation. The bound also weakens if the noise averages along the wire (Supplementary Section~S3).

\heading{Reaching the length threshold: materials}

Whether real materials can reach the length threshold is a question of disorder, which has been studied extensively~\cite{Brouwer2011,BrouwerPRB2011}, so we only summarise our bounds here (Methods and Supplementary Sections~S4--S6). A wire must first be topological and must then be clean enough for its splitting to fall within the limit. As an optimistic value, we take the highest mobility that we found for a gated Hall bar on InAs--Al wafers, measured independently of the claims under test and with the superconductor removed, $5\times10^4$\,cm$^2$/Vs~\cite{Suto2022}, hereafter the reference mobility. For the first step, the class-D criterion (A8), with the backscattering reduced by spin--orbit coupling (A23), requires about $0.8$ to $1.0$ times the reference mobility for spin--orbit coefficients of up to $10$\,meV\,nm and the largest topological gaps that pair breaking by the magnetic field allows (R12, R32). With these highly optimistic inputs, our bounds, which are necessary conditions, therefore exclude the topological phase only if the coefficient is at the lower end of the estimated range of $5$ to $15$\,meV\,nm~\cite{Aghaee2023}; they do not establish that the phase is reached.

The estimated range of the spin--orbit coefficient $\alpha$ refers to the quantum well without the superconductor and was inferred from measurements on shallow InAs quantum wells and simulated electric fields, since the coefficient is difficult to measure under the superconductor~\cite{Aghaee2023}. It corresponds to spin--orbit lengths $l_{\rm so}=\hbar^2/(m^*\alpha)$, with $m^*$ the effective mass, of about $660$ to $180$\,nm for $m^*$ between $0.023$ and $0.028$ times the free-electron mass. In the simulations of the same work, a coefficient of $10$\,meV\,nm in the quantum well becomes an effective coefficient of $8.3$ to $8.7$\,meV\,nm in the wire under the superconductor, i.e., $l_{\rm so}\approx280$\,nm for the effective mass of $0.032$ times the free-electron mass used there. Strong coupling to a superconductor is known to metallise the semiconductor and to reduce the spin--orbit splitting of the bands~\cite{Reeg2018,Legg2022}. Since a larger coefficient lowers the requirements, the upper end of the estimate, $15$\,meV\,nm ($l_{\rm so}\approx200$\,nm), is an optimistic value for the wire of a device. The largest coefficient that we found for such quantum wells, $28$\,meV\,nm ($l_{\rm so}\approx100$\,nm), was likewise measured without the superconductor~\cite{Shabani2016} and is therefore an extremely optimistic value. At this value our bounds exclude neither the topological phase nor the length threshold at the reference mobility (Supplementary Sections~S4 and S6).

For the second step, reaching the length threshold, we prove that the splitting of a disordered Kitaev chain is the clean exponential envelope multiplied by the amplitude that the zero-energy state of the normal chain reaches at the far end, up to an explicit factor (R40), so that disorder enters only through the localisation of the normal state. The mean free path that the length threshold requires is not proved and enters as a premise from numerical calculations (A13, A28). With this premise, we prove that a processor that tolerates $1\%$ of defective tetrons, in wires $3$ to $3.5\,\mu$m long as in the purported devices, needs more than twice the reference mobility for coefficients of up to $10$\,meV\,nm and more than the reference mobility for up to $15$\,meV\,nm, for topological gaps of at least $20\,\mu$eV (R34, R38).

The reference mobility is itself a generous proxy, since the wire of a device is about $100$\,nm wide, is covered by the superconductor, and is defined by several gates (A14). As an even more optimistic value, we consider the mobility of $1.2\times10^5$\,cm$^2$/Vs reported for a wide Hall bar without the superconductor~\cite{Zhang2023}. If this value applied to the wire of a device, which has not been shown, the requirement for $99\%$ of the wires would still be $0.8$ to $4.3$ times the reported value for coefficients of up to $10$\,meV\,nm and $0.4$ to $1.7$ times for up to $15$\,meV\,nm (R38, Supplementary Section~S4).

A processor adds a further requirement, since the gates are local whereas the magnetic field is common to all wires, so that every wire must reach a sufficiently small splitting at the same field. For instance, the regions that are claimed to be topological in two devices of Ref.~\citenum{Aghaee2023} do not overlap in magnetic field (Supplementary Section~S7). A common field has therefore not been demonstrated for these devices, although our bounds do not exclude one. In summary, for wires as short as those of the purported devices, obtaining a sufficiently small splitting reproducibly across a processor requires, by our lower bounds, a mobility about two to ten times that required for entering the topological phase, a phase that itself remains disputed~\cite{Legg2025TGP,Legg2026MA}.

\heading{Wires longer than the length threshold: readout and poisoning}

We now ask what a qubit would gain beyond the length threshold, which Eqs.~\eqref{eq:time}--\eqref{eq:tradeoff} together determine. At fixed $s$ and $T$, the error, counted as in Eq.~\eqref{eq:floor}, cannot fall below its floor, which depends only on $M=s^2T$, the squared readout rate times the parity lifetime, and on no quantity that is topologically protected (R31). The $0.41\%$ error of the two-qubit gate of a transmon processor~\cite{Google2025} requires $M\gtrsim1.7\times10^3$ (R31). The same quantity limits the number of operations that fit into one parity lifetime, for which we prove (R31)
\begin{equation}
N=\frac{T}{\tau}\le\frac{s^2T}{z_p^2}.
\label{eq:ops}
\end{equation}

We now evaluate Eqs.~\eqref{eq:floor} and \eqref{eq:ops} with the values claimed for the purported tetron of Ref.~\citenum{Tetron2025}. For the loop that bridges the two wires, the claimed readout rate, $s\approx1.35\,\mu\mathrm{s}^{-1/2}$, and switching time, $14.5\,\mu$s, give $M\approx26$, far below the $1.7\times10^3$ that the error of the gate requires (see Methods). Using these claimed values and no model of the wire or of the mechanism of the switching, we prove that at no integration time are the probability of misassigning a static signal and the probability of an odd number of switches both smaller than $6\%$ (R37, C2--C4). The conclusion does not rest on the convention of Eq.~\eqref{eq:floor}, since the optimal estimator of the same record and the floor that we prove for every estimator of a sampled record give comparable values (R41, Methods). None of these statements requires the signal to be a parity. The operational assignment error of $16\%$, the probability that two successive measurements disagree, that Ref.~\citenum{Tetron2025} reports for the signal of this loop at an integration time of $2\,\mu$s is above this floor.

If the switching that Ref.~\citenum{Tetron2025} attributes to the splitting were absent, another process would limit the lifetime of this loop. As an assumption, we take for it the switching time of $12.4$\,ms claimed for the loop along one wire of the same device. With these claimed values, the readout would allow fewer than $3.3\times10^3$ measurements per lifetime at the error of the gate (R31), each lasting more than $3.8\,\mu$s, i.e., more than 90 times as long as the gate (R30, Supplementary Section~S2). This upper bound for a hypothetical case counts single measurements, whereas a Clifford gate is built from a sequence of such measurements~\cite{Karzig2017}. The number of gates per lifetime would therefore be smaller, compared with the $1.6\times10^3$ gates per energy-relaxation time of a transmon processor~\cite{Google2025}. The bound is also not an estimate of the logical overhead of an architecture.

In summary, in wires longer than the length threshold, a further suppression of the overlap of the Majorana zero modes cannot overcome the independent limits set by the readout and by poisoning (R31, R41).

A switching time of about $20$\,s has since been claimed for a purported InAs--Pb tetron~\cite{InAsPb2026}, although only for a loop along a single wire. Such a long switching time does not demonstrate topological protection, since parity lifetimes of seconds to a minute have been measured in conventional superconducting devices that do not contain Majorana zero modes~\cite{vanWoerkom2015,Connolly2024} (Supplementary Section~S7).

\heading{Discussion}

We have shown that the readout sets a length threshold for topological protection. In wires shorter than this threshold, a topological qubit must be calibrated, as a conventional qubit is, at a rate that increases exponentially as the wire becomes shorter (R33), and the noise within an operation limits what a calibration can recover (R42). Taken at face value, the splitting estimated for the purported tetron device exceeds the limit set by its claimed readout rate more than $5\times10^4$ times and the limit set by the fastest dot readout that we found more than 400 times (R35). In this device, the presence of Majorana zero modes is itself disputed~\cite{Legg2025TGP,Legg2026MA}. Reaching the threshold reproducibly across a processor requires a mobility two to ten times higher than entering the topological phase (R34, R38). In longer wires, the readout and quasiparticle poisoning, which are not topologically protected, set the limit (R31, R41). Apart from the requirements on the materials, which are specific to nanowires, these conclusions apply equally to other proposed platforms, such as chains of quantum dots~\cite{Luethi2024,vanLoo2026} (Supplementary Section~S8).

We stress that none of our results excludes topological qubits, or an advantage in architecture once they are realised. However, they show that such an advantage requires far more than the topological phase. Until the requirements on materials, readout, and stability are met, a topological qubit must be calibrated like a conventional one. Once they are met, it remains limited by readout and quasiparticle poisoning, like a transmon~\cite{Koch2007}, but in a far more complex device.

Beyond topological qubits, our results show that an AI agent can use Lean to prove bounds on a physical system from explicit premises. Since the kernel guarantees each step, a disagreement between a bound and an experiment originates in the premises or in the experiment. In this way, formal proof can become a practical tool for physics, as it has for mathematics.

\heading{Methods}

\emph{Lean package and audit.} All theorems are written in Lean~4 (toolchain v4.36.0) with Mathlib~\cite{Lean4,Mathlib2020}. The package contains 1253 declarations in 90 modules (664 theorems, 397 lemmas, and 192 definitions) and builds without errors in 18432 jobs, including Mathlib. The source contains no \texttt{sorry}, \texttt{admit}, \texttt{native\_decide}, \texttt{implemented\_by} or \texttt{extern}. A script prints the axioms of every constant that the package defines, 2617 when the constants that Lean generates automatically are included. All of them depend only on a subset of the three standard axioms of Lean, \texttt{propext}, \texttt{Classical.choice}, and \texttt{Quot.sound}, and none is declared by the project. The kernel replay tool \texttt{leanchecker}, distributed with Lean, re-checks every module from its compiled form. Since a theorem with contradictory hypotheses would hold trivially, we prove for the main bounds that their hypotheses can hold simultaneously (R7, R12, R30, R31, R42). For R12 and R42, the witnesses exhibit a parameter set at which the topological gap of the nanowire instance is at least $50\,\mu$eV, and non-zero noise that meets every hypothesis of the instances with the floor proved. Physical premises, such as the class-D criterion for the topological phase, enter as explicit hypotheses, many of them named with the prefix \texttt{P\_}, and measured values enter as numerical hypotheses, for instance $s\le15\,\mu\mathrm{s}^{-1/2}$. The package has two parts, which pass the same checks together. For R1--R31, it contains the 715 declarations on which the cited theorems depend, as computed in Lean from the proof terms. They were extracted, without editing any statement or proof, from an earlier development of 1404 declarations. The other 538 declarations, in 36 modules, were written for R32--R43, for the instances of R14 and R38 with the ratios of A13, and for the witnesses of R12 and R42, and are included in full. Eighteen of these modules were written by separate AI agents and rebuilt and audited with the rest. Numerical inputs enter rounded towards the weaker claim, i.e., in the direction more favourable to a topological qubit, so every inequality that we describe as proved in Lean holds for the stated inputs.

\emph{Length of the proofs.} The source of the package fills 221 pages as plain Lean. Rewritten as conventional mathematics by AI agents, as a reading aid that is not itself machine-checked, it fills 123 pages, which we provide with the package. The statements of the package and its statements with their proofs amount to $2.7\times10^5$ and $7.4\times10^5$ characters with comments removed, i.e., to about $0.09$ and $0.25$ million tokens at an estimated three characters per token, since no tokeniser was run. The context window of the models used, the text that a language model can draw on at once, holds $10^6$ tokens. Since a result that the kernel has accepted can be used through its statement alone, formalisation lets an AI agent build on previously verified results at about a third of the length of the package, without retaining their proofs in its context window.

\emph{Error channels.} The list of six channels is neither formalised nor exhaustive, so an error outside it, or an effect of topology on several channels together, would be outside our comparison. Supplementary Section~S1 gives the theorems on braids (R3, R4), correlated bursts (R20), and thermal excitation (R16, R21). Supplementary Section~S3 gives the part of the splitting set by the relative charging energy of the two wires, which enters as a premise and which topology does not protect (A17, R22, R23).

\emph{Physical premises.} Extended Data Table~1 sorts the hypotheses of each headline theorem into physical premises, operating criteria, and measured inputs. Of the three kinds of physical premise, the first comprises descriptions of reality that have been tested against experiment in the regime we use. These are the anticommutation relations that define Majorana zero modes; Markovian dynamics for a system weakly coupled to a bath, with golden-rule rates that agree with the measured quasiparticle relaxation of superconducting qubits~\cite{Catelani2011}; the Bogoliubov--de Gennes description of a proximitised wire~\cite{Lutchyn2010,Oreg2010}; detailed balance; the Drude relation, which defines the transport time that a mobility measures; and the charge dispersion of a Josephson junction, measured in transmons~\cite{Koch2007,Schreier2008}.

The second kind comprises results of the models on which the proposals rest, none of which can be tested until the topological phase has been established. These are the class-D criterion that a disordered wire is topological only if its mean free path exceeds half the coherence length~\cite{Brouwer2011}; the exponential envelope of the splitting~\cite{Kitaev2001}; the braiding rule for two Majorana zero modes~\cite{Ivanov2001}; and the description of the link between the two wires of a tetron as a single Josephson junction~\cite{vanHeck2012}. The third kind is a single result of our disorder simulations, the mean free path at which a wire of given length reaches the required splitting, which is the weakest premise and enters only the requirement for the length threshold. For this premise, we prove the structure of the splitting of the disordered chain (R40) and the consistency of its values with the published distribution of the splitting~\cite{Brouwer2011} (R39), but not the values themselves. One further premise (A28) is an identification that we neither derive nor validate.

Each of Eqs.~\eqref{eq:poisoning}--\eqref{eq:tradeoff} and \eqref{eq:ops}--\eqref{eq:ceiling} follows from stated premises by a proof that the kernel has checked, and Eq.~\eqref{eq:fastnoise} is proved for a sampled operation. Numbers that rely instead on the sharp Gaussian quantile or on our simulations are stated as such. Supplementary Sections~S3 and S6 discuss how far the model premises have been tested, how the requirement depends on the prefactor $c$, and the consequences where a premise is known to fail in real wires.

\emph{Readout input.} We define $s$ by $s\sqrt\tau=A/(2B)$, where $A$ is the separation of the two outcome distributions and $B$ their standard deviation, so that the assignment error is $Q(s\sqrt\tau)$, with $Q$ the tail function of the noise, and the power signal-to-noise ratio is $(A/B)^2=4s^2\tau$. Ref.~\citenum{deJong2021} reports $A/(2B)=15$ in $1\,\mu$s, i.e., $s=15\,\mu\mathrm{s}^{-1/2}$, at a drive optimised for this ratio. It is the fastest dispersive readout of a quantum dot that we found in the literature. We use dispersive readouts of the dot itself, as in the proposed devices, and not charge sensors placed next to a dot, which detect the charge of a whole electron rather than a parity-dependent capacitance. Supplementary Section~S2 gives the other readouts of I1, a positive control proved in Lean (R6), a control with a published transmon readout, and the conventions for counting decay during the measurement.

\emph{Error floor and operations per lifetime.} The floor of Eq.~\eqref{eq:floor} contains no splitting, so it holds with any coherent error added to the failure events, i.e., whatever $L/\xi$ (\lean{floor_any_coherent_term}). Read in the contrapositive, an assignment error and a flip probability of at most $p$ at some integration time require $M=s^2T\geq z_p^2/[-\ln(1-2p)/2]$ (\lean{merit_needed}). We prove $M>1686$ at the error of the gate and $M>1.368\times10^5$ at $10^{-4}$ (\lean{merit_gate}, \lean{merit_1e4}), whereas the loop that bridges the two wires of the purported tetron has, as claimed, $M\le26.5$ (\lean{tetron_X_cannot_reach_gate_error}). For an assignment error of at most $p$, Eq.~\eqref{eq:time} gives Eq.~\eqref{eq:ops} (\lean{ops_per_lifetime}). The floors quoted in the text for given $s$ and $T$ are the smallest $p$ for which some $\tau$ obeys $Q(s\sqrt\tau)\le p$ and $(1-\e^{-2\tau/T})/2\le p$, evaluated numerically with the sharp quantile.

For a parity that switches at the rate $1/T$ and is recorded in white Gaussian noise (C2, C3), the smallest probability with which any estimator assigns the final parity wrongly or erases the outcome has a closed form that depends on $M$ alone and is not formalised [Supplementary Eq.~(S4)]. This optimum is $1.0$ to $2.6$ times below the floor of Eq.~\eqref{eq:floor} for our readouts and is $7.2\%$ for the loop that bridges the two wires of the purported tetron, with the values claimed for it. The floor that we prove for every estimator of a sampled record (R41) evaluates numerically to $4.6\%$ for the same loop for fine sampling. Supplementary Section~S2 gives both floors, the theorems behind Eqs.~\eqref{eq:time} and \eqref{eq:floor} for any distribution of the noise, the instances of Eq.~\eqref{eq:ops}, and the readout times at matched error (R24, R30).

\emph{Trade-off and robustness.} The theorem \lean{readout_protection_tradeoff} combines $s\sqrt\tau\ge z_p$ with $E\tau/\hbar\le\theta$ and $E\ge c\Delta\e^{-L/\xi}$ to give the length threshold of Eq.~\eqref{eq:tradeoff}. The length threshold is the length beyond which a splitting with the exponential envelope can be left untracked at the chosen error budget, since in a shorter wire a splitting of this size rotates an idle qubit beyond the tolerance within the time that the readout needs. The instances of this theorem use the certified quantile $z=3.7$ and $\hbar\le6.6\times10^{-4}\,\mu$eV\,$\mu$s (R7). The requirement depends on its inputs only logarithmically, so that a hundred times larger $s^2$ or a ten times smaller gap still requires $L/\xi>7.2$ and $9.5$, respectively (R8), and the worst-case tolerance $\theta=2p$ raises it to $L/\xi>16.4$. For another distribution of the noise, the same theorems hold with the value of $z_p$ of that distribution (Supplementary Section~S2). For an error budget of $1\%$, a hundred times larger, Eq.~\eqref{eq:tradeoff} still requires $L/\xi>8.6$ at the fastest dot readout, with an estimated splitting of a wire of $18$ times the limit $E\le\hbar\theta s^2/z_p^2$ at this budget. These two values use the sharp quantile $z=2.326$ and are not theorems.

Supplementary Section~S3 gives the numerical evaluation, with measured noise spectra, of the theorems on echoes, zeros, sweet spots, calibration, randomised compiling, and the cost of recalibration (R10, R25, R26, R33), together with the bounds for the uniform Kitaev chain (R9, R27, R36).

\emph{Claims for the purported tetron device.} Ref.~\citenum{Tetron2025} defines its signal-to-noise ratios as $A/(2B)$, which gives $s=1.35\,\mu\mathrm{s}^{-1/2}$ for the loop that bridges the two wires (Supplementary Section~S7). From its switching times, in a model in which noise drives the switching at a rate proportional to $E^2$, that work estimates a splitting of a wire, defined as the average of the couplings of its two wires, of $0.1$ to $0.3\,\mu$eV, a comparison that involves neither the envelope nor the coherence length. The limit on an untracked splitting, obtained by inserting each readout rate into $E\le\hbar\theta s^2/z_p^2$ with $\theta=2\sqrt{p}$, is about $2$\,peV at the claimed readout rate and $200$\,peV at the fastest dot readout for an error budget of $10^{-4}$, and about $20$\,peV and $3$\,neV at the error of the gate. The lower end of the estimated splitting of a wire, $0.1\,\mu$eV, exceeds these four limits more than $5\times10^4$, 400, 4500, and 36 times, respectively (R35), so that a qubit of two such wires could meet a limit only in a parity sector in which the couplings cancel to the corresponding accuracy. Supplementary Section~S7 also gives the theorems for the floor of $6\%$ and for the switching model of that work (A27, R37), the tolerance assumed in Ref.~\citenum{Aasen2025}, and the claims for the purported InAs--Pb tetron~\cite{InAsPb2026}.

\emph{Noise within one operation and second length threshold.} The noise $\eta(t)$ of the phase of the oscillating splitting, $\varphi(t)=\varphi_0+\eta(t)$, is a sum of independent Gaussian fluctuators with exponentially decaying correlations and the spectrum $A_\varphi^2/f$ (A31). In Lean, we prove the bound of Eq.~\eqref{eq:fastnoise} for an operation sampled at $n$ times and a fixed operating point $\varphi_0$, with the noise at each sample a function of the record of the noise outside the operation plus a Gaussian remainder that is independent of this record (A32, R42). We also prove $\kappa_1>0.2463$ for a spectrum that extends to $32/\tau$, the same bound for the average over the pairs of samples at every $n$, and the step from Eq.~\eqref{eq:fastnoise} to a requirement on $L/\xi$ (R42). The value $\kappa_1=0.85$, the limit of continuous time, and an operating point chosen from the record before the operation are not formalised.

The phase of the oscillation is $\varphi=k_FL$, with $k_F$ the Fermi wavevector of the lower band of the Rashba wire (A33). From the dispersion, we prove for two such Fermi points at chemical potentials $\mu\le V_Z$, as in the topological phase, that $\lvert\delta\mu\rvert\le\hbar v\lvert\delta k_F\rvert$, where $V_Z$ is the Zeeman energy and $\hbar v\le167.7$\,meV\,nm for $m^*\ge0.023\,m_e$, $\alpha\le15$\,meV\,nm, and $V_Z\le1.74$\,meV (I18, R43; \lean{mu_step}, \lean{phase_step}, \lean{velocity_le}, \lean{velocity_instance}). The susceptibility $L/\hbar v$ is therefore at least $0.0178\,\mu$eV$^{-1}$ for $L\ge3\,\mu$m (\lean{chi_ge}). The bound on the Zeeman energy is an assumption, more than three times the largest value that follows from I6, and for a larger Zeeman energy the bound on $\hbar v$ grows at most as $V_Z^{1/2}$. To linear order in the noise, the phase noise follows from the noise on the chemical potential, with amplitude $A_\mu$, as $A_\varphi=(L/\hbar v)A_\mu$, where $\hbar v$ is the local slope $\delta\mu/\delta k_F$, which enters the instances as a hypothesis.

The instances of the main text take the susceptibility of R43 and $A_\mu\ge0.54\,\mu$eV, the smallest value claimed for the dots of a purported Majorana device~\cite{Aghaee2025}, or $0.087\,\mu$eV for the smallest ratio of the lever arms (A30, I17). They extend the $1/f$ spectrum from near $1$\,Hz, where the amplitudes are measured, to $10$ to $100$\,MHz, a premise (A31) that has not been tested for these devices. The numerical values of the main text use $\kappa_1=0.85$, rates up to $10^3/\tau$, the weight $W=\e^{-2C_0}$, and amplitudes of $0.54$ to $1.8\,\mu$eV. Supplementary Section~S3 gives the derivation of Eq.~\eqref{eq:fastnoise}, the Lean name of every instance, the tolerance on the chemical potential at a zero (R33), the other numerical values (Supplementary Table~S2), and the scope of the bound.

\emph{Disorder.} The simulations use a Kitaev chain with uncorrelated on-site disorder and a fixed velocity, a model input set by the coherence length of $0.36\,\mu$m that Ref.~\citenum{Pan2024} estimates for a pristine wire as a lower bound, together with a topological gap of $60\,\mu$eV, the largest claimed in Ref.~\citenum{Aghaee2023}, which we assume. We compute the median splitting on a grid of $l/\xi$, with $l$ the Born backscattering length, and read off the value at which it reaches the required splitting, $214$\,peV at the fastest dot readout for an error budget of $10^{-4}$ and $\theta=2\sqrt p$. The premises of A13 are the smallest values of a scan over the Fermi wave vector $k_F$, $2\le k_F\xi\le29$, reduced by $3\%$ for half and by $10\%$ for $99\%$ of the wires and rounded down. Supplementary Section~S5 gives the model, the scan, the checks of these values, the theorems on the splitting of a disordered chain (R39, R40), and the topological transition of the chain (A8).

\emph{Requirements on the materials.} We bound the mobility that each of the two steps of the main text requires, starting with the topological phase, for which we use the class-D criterion (A8). In a wire with spin--orbit coupling, a potential that does not depend on spin backscatters between the two Fermi points only in proportion to the overlap of their spinors (A23)~\cite{BrouwerPRB2011}. For a single-band Rashba wire (A5), with the Drude relation between the transport time and the mobility $\mu$ (A7), we prove that the topological phase requires
\begin{equation}
\mu>\frac{e\hbar\,\Delta_{\rm top}}{4m^*(\Delta_{\rm top}+2E_{\rm so})^2},\qquad E_{\rm so}=\frac{m^*\alpha^2}{2\hbar^2},
\label{eq:mobility}
\end{equation}
at every field and chemical potential, where $m^*$ is the effective mass, $e>0$ the elementary charge, $\Delta_{\rm top}$ the topological gap, and $\alpha$ the spin--orbit coefficient (R32). Without spin--orbit coupling, Eq.~\eqref{eq:mobility} reduces to $\mu>e\hbar/4m^*\Delta_{\rm top}$ (R13).

The requirement of Eq.~\eqref{eq:mobility} falls as the gap grows for $\Delta_{\rm top}\ge2E_{\rm so}$, so we bound the largest possible gap, i.e., the case that favours the proposal. If a magnetic field $B$ suppresses the induced gap $\Delta_{\rm ind}$ of such a wire by pair breaking (A6), $\Delta_{\rm ind}^2\le\Delta_0^2[1-(B/B_c)^2]$, we prove that, for every field and every other parameter of the wire,
\begin{equation}
\Delta_{\rm top}\le\frac{\Delta_0Z_c}{\sqrt{Z_c^2+4\Delta_0^2}},\qquad Z_c=\frac{g^*\mu_BB_c}{2},
\label{eq:ceiling}
\end{equation}
where $\Delta_0$ is the induced gap at zero field, $B_c$ the critical field, $g^*$ the effective $g$ factor, and $\mu_B$ the Bohr magneton (R12).

With directly measured values, Eq.~\eqref{eq:ceiling} gives $\Delta_{\rm top}<0.13$ to $0.18$\,meV for the two-dimensional electron gases of the purported Majorana devices~\cite{Suominen2017,OFarrell2018} and $0.12$\,meV for epitaxial nanowires~\cite{Deng2016}. We take $m^*\le0.028\,m_e$, with $m_e$ the free-electron mass, as measured in the wafers of the reference mobility~\cite{Suto2022}, and assume that a wire under the superconductor and the gates has the transport time of such a Hall bar (A14). For spin--orbit coefficients up to $10$\,meV\,nm and gaps between $2E_{\rm so}$ and the ceilings of the two-dimensional electron gases, we prove that the topological phase requires more than $3.9$ to $4.9\times10^4$\,cm$^2$/Vs (R32), i.e., about $0.8$ to $1.0$ times the reference mobility. At $15$\,meV\,nm, Eq.~\eqref{eq:mobility} gives about $0.5$ to $0.6$ times the reference mobility, whereas for coefficients up to $5$\,meV\,nm, as without spin--orbit coupling (R13), the requirement exceeds it.

Reaching the length threshold requires more than the topological phase, since the mean free path of a wire of finite length must exceed a larger multiple of the coherence length. The multiple is not proved and enters as the weakest premise (A13). To include the spin--orbit coupling, we apply the same premise to a wire with the backscattering rate reduced by the spin overlap of Eq.~\eqref{eq:mobility} (A28). We prove that a processor that tolerates $1\%$ of defective tetrons needs at least $99\%$ of its wires longer than the length threshold (R34). The requirement of the main text for such a processor is proved with the corresponding premise (R38, Supplementary Sections~S5 and S6).

Supplementary Section~S4 gives the requirement for the length threshold without spin--orbit coupling [Supplementary Eq.~(S10)], the requirements for half of the wires and at each gap ceiling (R14), the measured mobilities, and three effects that could relax the comparison. Supplementary Section~S6 gives the theorems for Eq.~\eqref{eq:mobility}, which is the lowest requirement over the fields and chemical potentials of the topological phase and need not be attained, and for the length threshold with spin--orbit coupling (R38). It also bounds, in the Born approximation and for the spinless case, the step from the transport time of the Hall bar to that of the wire (A14, A22, R29). The Hall-bar mobilities claimed in Ref.~\citenum{Aghaee2023} are treated in Supplementary Section~S7.

\emph{Use of AI.} The formal proofs, the numerical checks, and most of the analysis were produced by AI agents (Claude Opus~5.5 and Claude Fable~5.1, Anthropic) under the direction of the author and the agents also helped to draft and edit the text. Opus~5.5 did most of the proofs and calculations, while Fable~5.1 took the more complex tasks and most of the checking, so that the work of one model was checked by another. Fable~5.1 also optimised proofs, for instance by shortening them. Independent checks were run by separate agents on different computers and by the author. ChatGPT (Astra, OpenAI) was used for cross-checks. Every experimental input was checked against its source. Extended Data Table~2 gives examples of the errors that the agents made and how each was found. The author directed all of this work and is accountable for all of the content.

{\bf Acknowledgements:} I am grateful to Andreas Rost for discussions about AI and the future of theoretical physics, to Philip H\"olzenspies for training me in formal logic, to both for reading an initial version of this draft, and to Finlay Robinson for discussions that encouraged me to look into Lean.

{\bf Competing interests:} The author declares no competing interests.

{\bf Data and code availability:} The Lean package (1253 declarations), with build and audit instructions, the rewriting of the proofs as conventional mathematics, the numerical scripts, and the simulation data are available on Zenodo, DOI~\href{https://doi.org/10.5281/zenodo.25199905}{{\urlstyle{same}\nolinkurl{10.5281/zenodo.25199905}}}.

\bibliography{refs_verified}

\clearpage
\onecolumngrid
\renewcommand{\tablename}{Extended Data Table}
\renewcommand{\thetable}{\arabic{table}}
\setcounter{table}{0}
\def\theHtable{ED\arabic{table}}
\setlength{\LTcapwidth}{\textwidth}
\setlength{\LTpre}{0pt}\setlength{\LTpost}{12pt}

\begingroup\footnotesize
\setlength{\tabcolsep}{0pt}\renewcommand{\arraystretch}{1.18}\rowcolors{2}{white}{gray!11}
\begin{longtable}{L{5.8cm}L{5.4cm}L{2.5cm}L{4.0cm}}
\caption{\textbf{Proved results and what each assumes.} The labels in the last two columns refer to the assumptions listed in Extended Data Table~3: physical premises (A), criteria (C), and measured inputs (I). The choice of the six error channels is not formalised.}\label{tab:bounds}\\
\hline\hline
\rowcolor{white}\textbf{Result} & \textbf{Lean theorems} & \textbf{Physical premises} & \textbf{Criteria and measured inputs} \\ \hline
\endfirsthead
\multicolumn{4}{l}{\textbf{Extended Data Table 1} (continued)}\\[2pt]
\hline\hline
\rowcolor{white}\textbf{Result} & \textbf{Lean theorems} & \textbf{Physical premises} & \textbf{Criteria and measured inputs} \\ \hline
\endhead
\hline\hline
\endfoot
\hline\hline
\endlastfoot
\textbf{R1} Poisoning is unprotected: the expectation value of the parity decreases at the rate $\Gamma_P$ of Eq.~\eqref{eq:poisoning}, i.e., the state leaves the code space at the rate $\Gamma_P/2$, set by the parity-odd parts $A_a$ of the jumps, for any Hermitian parity operator and any state of definite parity; for jumps that are odd products of Majorana operators, also on any Ising platform in which the product of the Majorana operators that defines the parity is Hermitian, as for a number of zero modes that is a multiple of four & \lean{tetron_parity_rate}, \lean{parity_rate_eigenstate}, \lean{parity_rate_odd_monomials} & A1, A2 & -- (rate in the text from Ref.~\citenum{Mannila2022}) \\
\textbf{R2} Two poisoning events on different wires flip the logical state undetectably & \lean{tetron_cross_pair_logical_flip} & A1 & -- \\
\textbf{R3} Braiding acts as a signed permutation, Supplementary Eq.~(S1), for any even number of zero modes; for the four zero modes of a tetron, the braid group does not contain the $T$ gate, including up to a global phase, and does contain the phase gate $S$ & \lean{braidGroup_signedPerm}, \lean{T_not_braid}, \lean{S_is_braid} & A1, A10 & -- \\
\textbf{R4} Braids map Pauli operators, i.e., products of Majorana operators, to Pauli operators up to a sign & \lean{braid_conj_monomial} & A1, A10 & -- \\
\textbf{R5} Readout floor, Eq.~\eqref{eq:floor}, counting a flipped parity at the end of the window (an odd number of switches, a lower bound on the probability of any switch) as a failure & \lean{readout_floor}, \lean{no_readout_below_1e4} (the latter with the weaker quantile $z=3$) & -- & C1--C4 (no numerical input; instances in R17 and R31) \\
\textbf{R6} The floor does not exclude every device: a readout with $s=6\,\mu$s$^{-1/2}$, slower than the fastest dot readouts, and the lifetime of I2 have an assignment error and a flip probability of at most $1\%$ each at $\tau=4\,\mu$s & \lean{readout_floor_positive_control} & -- & C2--C4; I2 \\
\textbf{R7} Readout--protection trade-off, Eq.~\eqref{eq:tradeoff}, with the certified quantile $z=3.7$: $L/\xi>11.8$ at the fastest dot readout and $L/\xi>16.6$ at the readout rate claimed in Ref.~\citenum{Tetron2025}; $L/\xi>16.4$ at the fastest dot readout with the worst-case tolerance $\theta=2p$; the hypotheses can hold together & \lean{readout_protection_tradeoff}, \lean{gaussTail_37_gt}, \lean{core37}, \lean{protection_exponent_fastest_dot_37}, \lean{protection_exponent_tetron_claimed_37}, \lean{protection_exponent_worst_37}, \lean{fastest_dot_37_satisfiable}, \lean{tetron_claimed_37_satisfiable}, \lean{worst_37_satisfiable} & A9 & C1, C2; I1, I3 \\
\textbf{R8} Robustness: $L/\xi>7.2$, $9.5$, and $4.9$ for a hundred times larger $s^2$, a gap ten times smaller, and both & \lean{robust_readout_100x_37}, \lean{robust_gap_10x_37}, \lean{robust_both_37} & A9 & C1, C2; I1, I3; $s\le150\,\mu$s$^{-1/2}$ \\
\textbf{R9} Uniform Kitaev chain with an even number of sites at zero chemical potential: exponential form of the splitting, with at least 24 sites needed at the fastest dot readout, while 26 suffice (the necessity proved with the weaker quantile $z=3$, the sufficiency with the Chernoff quantile $4.3$); with an odd number of sites, the upper bound of R36 vanishes at zero chemical potential, so the chain has an exact zero mode there, a zero of the oscillating splitting (R25); this instantiation is not a separate theorem & \lean{eps0_lower_sharp}, \lean{eps0_upper}, \lean{chain_min_length_window_fastest_dot} & A12 & C1, C2; I1; $t=60\,\mu$eV, $\Delta_{\rm p}=30\,\mu$eV \\
\textbf{R10} A static rotation by an angle that is not a multiple of $\pi/2$ is not in the braid group of the four zero modes of a tetron; an echo cancels it; the residual is first order in the jitter away from a sweet spot and second order at one; $L/\xi>4$ for a residual of at least $10^{-3}$ (proved with the weaker quantile $z=3$) & \lean{rotation_not_braid}, \lean{echo_cancels_static}, \lean{echo_residual_abs}, \lean{echo_residual_sweet_bound}, \lean{echo_tradeoff_01pct_v11} & A1, A9, A10, A11 & C1, C2; I1, I3 \\
\textbf{R11} Topological gap below the induced gap & \lean{topGap_lt_induced} & A5 & -- \\
\textbf{R12} Gap ceiling, Eq.~\eqref{eq:ceiling}: topological gap below $116\,\mu$eV with nanowire parameters, and below $126$ and $178\,\mu$eV with parameters of two-dimensional electron gases, for every field and every parameter of the wire; the general bound is proved as a non-strict inequality and the three instances as strict ones; at one parameter set that meets every hypothesis of the nanowire instance ($g=4$, $B=1.5$\,T, $\Delta=86.85\,\mu$eV, $\mu=0$, $\alpha\approx15$\,meV\,nm for $m^*=0.028\,m_e$) the gap is at least $50\,\mu$eV, so the hypotheses of the ceiling and mobility instances, which need a positive gap, can hold together & \lean{field_ceiling_alg}, \lean{field_gap_instance_lowg}, \lean{field_gap_2deg_device}, \lean{field_gap_2deg_optimistic}, \lean{energy_sq_ge}, \lean{topGap_pos_instance} & A5, A6 & I6 \\
\textbf{R13} Mobility for the topological phase, Eq.~\eqref{eq:mobility} without spin--orbit coupling: $\mu>3.4\times10^4$\,cm$^2$/Vs for any gap below the induced gap; at the gap ceilings $8.9\times10^4$ (nanowires) and $5.8\times10^4$ to $8.1\times10^4$\,cm$^2$/Vs (two-dimensional electron gases); these use the class-D value $l/\xi>1/2$ (A8), which overstates the requirement of the chain when the Fermi energy is not far above the gap, by up to a factor of $2.3$ at $k_F\xi=2$ (Methods) & \lean{mobility_needed_Al_v8}, \lean{mobility_needed_ceiling}, \lean{mobility_phase_2deg_device}, \lean{mobility_phase_2deg_optimistic} & A5, A6, A7, A8 & I4, I5, I6 \\
\textbf{R14} Mobility for the required splitting at the fastest dot readout, without spin--orbit coupling, Supplementary Eq.~(S10): for a $10\,\mu$m wire $\mu>5.5\times10^4$ (nanowires) and $3.0\times10^4$ to $4.9\times10^4$\,cm$^2$/Vs (two-dimensional electron gases); for a $5\,\mu$m wire $1.2\times10^5$ and $4.7\times10^4$ to $9.5\times10^4$\,cm$^2$/Vs; for $3.5$ and $3\,\mu$m wires $7.1\times10^4$ to $1.8\times10^5$ and $9.7\times10^4$ to $2.7\times10^5$\,cm$^2$/Vs; the instances with the suffix \texttt{\_v11} in place of \texttt{\_kf} hold for the larger ratios found at $k_F\xi\approx12$ to $19$ & \lean{mobility_10um_nanowire_kf}, \lean{mobility_5um_nanowire_kf}, \lean{mobility_10um_2deg_device_kf}, \lean{mobility_10um_2deg_optimistic_kf}, \lean{mobility_5um_2deg_device_kf}, \lean{mobility_5um_2deg_optimistic_kf}, \lean{mobility_3um5_2deg_device_kf}, \lean{mobility_3um5_2deg_optimistic_kf}, \lean{mobility_3um_2deg_device_kf}, \lean{mobility_3um_2deg_optimistic_kf} & A5, A6, A7, A8, A13 & I4, I6 (I1 through A13) \\
\textbf{R15} No generic error floor for operations of finite duration & \lean{zero_error_protocol} & A4 & -- \\
\textbf{R16} The thermal steady state is the Gibbs state for any number of levels, with rates that connect every pair of levels, directly or through other levels (irreducibility); in a two-level model every solution converges to it, so no parity information survives & \lean{stationary_unique_gibbs_irred}, \lean{information_lost} & A2, A3 & -- \\
\textbf{R17} Readout time, Eq.~\eqref{eq:time}, for an error of $10^{-4}$, with the certified quantile $z=3.7$: $\tau>0.0608\,\mu$s at the fastest dot readout, $7.51\,\mu$s at the readout rate claimed in Ref.~\citenum{Tetron2025}, and $534\,\mu$s for a minimal Kitaev chain; with the lifetime of I2, the Kitaev-chain readout cannot reach $10^{-4}$. These times exceed $1.44$, 178, and 12700 times the $42$\,ns gate, which has the larger error of $0.41\%$, so they are not a comparison at matched error (for that, see R30) & \lean{readout_time_needed}, \lean{readout_time_fastest_dot_37}, \lean{readout_time_tetron_claimed_37}, \lean{readout_time_kitaev_chain_37}, \lean{per_op_ratios_37}, \lean{kitaev_chain_floor} & -- & C2, C3, C4; I1, I2, I7 \\
\textbf{R18} Gap threshold without spin--orbit coupling: a wire with $\mu\le5\times10^4$\,cm$^2$/Vs is topological only if $\Delta_{\rm top}>0.2$\,meV; Zeeman bound $\Delta_{\rm top}<g^*\mu_BB/4$; with the field claimed for the purported InAs--Pb tetron and the $g$ factor of up to $6.4$ inferred in Ref.~\citenum{Aghaee2023}, $\Delta_{\rm top}<353\,\mu$eV, and $\mu>1.4\times10^5$\,cm$^2$/Vs at $70\,\mu$eV & \lean{gap_needed_best_gated}, \lean{topGap_lt_half_zeeman}, \lean{topGap_lt_350_claimedPb}, \lean{mobility_phase_claimedPb} & A5, A7, A8 & I4, I8; I15 (claimed) \\
\textbf{R19} Claims of Ref.~\citenum{Aghaee2023}, without spin--orbit coupling: with topological gaps of at most $60$ ($20$)\,$\mu$eV, Hall bars with $\mu\le10^5$\,cm$^2$/Vs and $m^*\le0.032\,m_e$, the wire scatters at least $1.5$ ($4.5$) times less than the Hall bar, with the class-D value $l/\xi>1/2$ (A8) & \lean{wire_tau_over_hallbar}, \lean{tgp_claim_60ueV}, \lean{tgp_claim_20ueV} & A7, A8 & I15 (claimed) \\
\textbf{R20} Correlated bursts: a burst that adds a uniformly random error on the islands it hits, whatever the earlier error, leaves a distribution invariant under every error on these islands; if they support the logical operators of a block that encodes one logical qubit, every decoder of every stabiliser code fails with probability at least $3/4$, so $P_L\ge3q/4$ per cycle whatever the distance, Supplementary Eq.~(S2); with one logical operator covered, at least $1/2$; if a fraction $r$ of bursts cover a logical operator, $P_L\ge qr/2$; a bound for any mixture of footprints & \lean{logical_error_floor_three_quarters}, \lean{logical_error_floor_subgroup}, \lean{randomise_inv}, \lean{randomised_success_le_half}, \lean{randomised_success_le_inv}, \lean{randomised_floor_half}, \lean{randomised_floor_three_quarters}, \lean{partial_floor_randomised}, \lean{mixture_floor}, \lean{half_block_instance}, \lean{full_block_instance}, \lean{partial_instance} & A15 & -- \\
\textbf{R21} Thermal excitation: the steady-state population exceeds its value at the induced gap, Supplementary Eq.~(S3) (the step from the induced gap to $\Delta_0$ is monotonic and not formalised); without detailed balance, any stationary state has an excited population of at least $a/(a+b)$, with $a$ the smallest total excitation rate and $b$ the largest total relaxation rate, a bound that a two-level system attains and that gives Supplementary Eq.~(S3) at an effective temperature if $a\ge\e^{-\Delta E/k_BT_{\rm eff}}b$; per quasiparticle, a $\nu=5/2$ state with an activation gap of $0.82$\,K is excited at $20$\,mK at least $1/70$ as often as a nanowire with a $30\,\mu$eV gap & \lean{thermal_floor_induced}, \lean{pop_is_gibbs}, \lean{flux_balance}, \lean{excited_pop_ge}, \lean{excited_pop_ge_boltzmann}, \lean{hotter_raises_floor}, \lean{two_level_sharp}, \lean{two_level_detailed_balance}, \lean{fqh_5_2_quasiparticle_instance}, \lean{fqh_5_2_vs_nanowire} & A2, A3, A5, A6, A16 & I9 \\
\textbf{R22} Charging term on the protected channel, Supplementary Eq.~(S8): a splitting budget $\varepsilon$ needs both $L/\xi\geq\ln(c\Delta/\varepsilon)$ and $E_J/E_{C0}\geq X(E_{C0},\varepsilon)$, and below $X$ the charging term alone exceeds it at the worst-case gate charge without an echo, whatever the wire length; at a splitting budget of $214$\,peV, the requirement at the fastest dot readout, which enters as a hypothesis, and $E_{C0}\geq160\,\mu$eV, $E_J\geq45.6\,E_{C0}$; together with the overlap term, $L/\xi>11$ (the latter proved with the weaker quantile $z=3$) & \lean{twoU_eq_g}, \lean{g_strictAntiOn}, \lean{joint_requirement_max}, \lean{no_length_rescues}, \lean{stiffness_160_214}, \lean{X_160_214_bounds}, \lean{no_length_rescues_160_214}, \lean{joint_instance_160_214} & A9, A17, A19 & C1, C2; I1, I3, I10 \\
\textbf{R23} Charge-noise dephasing through the charging term: $T_\varphi\sqrt\Lambda$ between $2.22$ and $2.23$\,ms, $12.9$ and $13.2$\,ms, and $0.146$ and $0.148$\,s at $E_J/E_{C0}=50$, $60$, and $75$, with $E_{C0}=160\,\mu$eV and charge noise $A=10^{-3}\,e$ on $q$, at the gate charge of largest slope, $q=e/2$ & \lean{dephasing_bound}, \lean{dephasing_instances_worst} & A17, A18 & I10 \\
\textbf{R24} Readout floor for any estimator, including filters with an erasure outcome: $P_{\rm wrong}+P_{\rm erase}\ge(\delta/T)\e^{-\delta/T}/2$ for $\delta\le\tau$ with $2s^2\delta\le\ln(T/\delta)$, and $\ge\e^{-\tau/T}Q(s\sqrt\tau)$ at every $\tau$; in terms of $M=s^2T$ alone, at least $[\ln M/(8M)]\,\e^{-\ln M/(4M)}$ for $M>1$ and a record of duration at least $\ln M/(4s^2)$; at least $1.9\times10^{-4}$ at every $\tau$ for the Kitaev-chain readout ($s=0.16\,\mu$s$^{-1/2}$) with the lifetime of I2 and at least $2.5\%$ for the readout claimed for a purported tetron at its own switching time; erasures count as failures, so these are probabilities of a failed measurement, not of an undetected error; the reduction of the full record to a Gaussian test (Cameron--Martin) is part of A20 & \lean{joint_floor}, \lean{floor_weighted}, \lean{floor_explicit_M}, \lean{any_estimator_floor_log}, \lean{floor_short}, \lean{switch_prob_ge}, \lean{leakProb_le_switch_prob}, \lean{kitaev_chain_no_estimator_below_19e5}, \lean{tetron_claimed_no_estimator_below_25e3}, \lean{nonvacuity_joint_floor} & A20 & C2, C3; I1, I2, I13; claimed readout rate~\cite{Tetron2025} \\
\textbf{R25} Zeros and sweet spots of $E=E_M\cos\varphi$: $E^2+(\partial_\varphi E)^2=E_M^2$, so no point is both a zero and a sweet spot; a slowly varying envelope cannot flatten a zero; $\lvert E\rvert<\eta E_M$ on a fraction $(2/\pi)\arcsin\eta\le\eta$ of the gate range; holding $\lvert E\rvert\le\varepsilon$ at a zero needs $\lvert\delta\varphi\rvert\le\arcsin(\varepsilon/E_M)\le(\pi/2)\varepsilon/E_M$, i.e., $\lvert\delta\mu\rvert\le(\pi/2)(\varepsilon/E_M)(\hbar v/L)$ for $\delta\varphi=L\,\delta\mu/\hbar v$, where $\hbar v=\delta\mu/\delta k_F$ is bounded in R43, with $\lvert\delta\varphi\rvert\le\pi/2$ and $\varepsilon\le E_M$ & \lean{cos_sq_add_deriv_sq}, \lean{no_zero_and_sweet}, \lean{zero_and_sweet_cost}, \lean{envelope_general}, \lean{near_zero_lower_abs}, \lean{bad_fraction_periods}, \lean{bad_fraction_le_eta}, \lean{stability_at_zero}, \lean{stability_mu} & A11, A33 & -- \\
\textbf{R26} Calibration, echo, and randomised compiling: for a Gaussian drift of $\varphi$ with variance $v$, a mean-square splitting of at least $E_M^2(1-\e^{-2v})/2$ at a zero and of $E_M^2(3/2+\e^{-2v}/2-2\e^{-v/2})$ at a calibrated sweet spot; the mean square after an echo; the floor $(4/\pi^2)E_M^2\langle\chi^2\rangle$ at a zero for a drift $\chi$ bounded by $\pi/2$; the Pauli twirl of a rotation by $\theta$ is a Pauli error of probability $\sin^2(\theta/2)$, between $\theta^2/\pi^2$ and $\theta^2/4$ for $0\le\theta\le\pi$; with $c\ge1$, an rms residual of at least $10^{-2}$ ($10^{-3}$) of the envelope needs $L/\xi>6.8$ ($4.5$) at the fastest dot readout (proved with the weaker quantile $z=3$) & \lean{mean_sq_splitting_floor}, \lean{mean_sq_floor_bounded}, \lean{calibrated_mean_sq}, \lean{calibrated_sweet}, \lean{calibrated_floor}, \lean{echo_mean_sq}, \lean{pauli_twirl_rz}, \lean{generous_is_twirl}, \lean{twirl_error_ge}, \lean{readout_protection_tradeoff_rms}, \lean{requirement_residual_1pct}, \lean{requirement_residual_1permille} & A9, A11, A21 & C1, C2; I1, I3; $c\ge1$ \\
\textbf{R27} Prefactor of the envelope: $L/\xi\le5$ at the fastest dot readout needs $c<1.7\times10^{-3}$ (proved with the weaker quantile $z=3$); the lower bound proved for the uniform Kitaev chain with an even number of sites gives $c=1$ if $\Delta$ is taken as the bulk gap of the chain (2 relative to its pairing), an identification that is not formalised; with a hopping of $60\,\mu$eV and a pairing of $30\,\mu$eV such a chain cannot reach $N/\xi\le5$ at the fastest dot readout & \lean{small_c_needed}, \lean{eps0_lower_sharp}, \lean{splitting_exp_form}, \lean{chain_cannot_reach_five} & A9, A12 & C1, C2; I1, I3 \\
\textbf{R28} Poisoning split by island charge, for a pure code state $v$ ($Pv=v$) of definite island charge, with the charge $N$ and the parity $P$ diagonal in one basis: Eq.~\eqref{eq:poisoning} splits into charge-conserving and charge-changing parts; a charging energy $E_C(N-N_g)^2$ in the Hamiltonian, with $N$ the charge of the island and $N_g$ the gate charge, both in units of $e$, leaves it unchanged; the parity leaves at least at the charge-conserving rate; charge-conserving jumps cost no charging energy and are invisible to a charge sensor; a jump that changes $N$ from $n$ to $n+m$ costs $E_Cm(m+2n-2N_g)$, which is positive for $m=\pm1$ when $\lvert n-N_g\rvert<1/2$ (a reading of the identity, not a separate theorem), and, with detailed balance, a thermal source, and an uphill energy $E_C$, as at integer gate charge, is suppressed relative to the reverse transfer by a factor of at most $5\times10^{-5}$ at $100$\,mK for $E_C\ge90\,\mu$eV; pair breaking in one wire followed by absorption in the other flips the logical state at fixed charge; for Poisson events at rate $\Gamma$, two or more events within $\tau$ have probability at most $(\Gamma\tau)^2/2$; for any mixture of code states of definite, possibly different, total island charges, the parity-odd parts of the charge-conserving jumps bound the rate at which the parity leaves from below (coherent superpositions of different charges are not covered) & \lean{norm_sq_charge_split}, \lean{parity_rate_charge_split}, \lean{charging_energy_invisible}, \lean{rate_floor_any_charging}, \lean{cons_jump_zero_charging_cost}, \lean{change_jump_charging_cost}, \lean{detailed_balance_suppression_100mK}, \lean{cons_jump_charge_sensor_blind}, \lean{pair_break_then_absorb_flips_logical}, \lean{model_rate_floor}, \lean{two_events_before_check_le}, \lean{mixed_rate_charge_split}, \lean{mixed_hyps_two_charges}, \lean{mixed_equal_mixture_rate} & A2, A3 (A1 only in identifying $P$ with the tetron parity) & C3; I12 \\
\textbf{R29} Mobility and backscattering in the Born approximation, in one theorem from the physical premises: for a continuous, non-negative disorder spectrum that does not increase with $q$, with $W(0)\le\rho W(q_0)$, an integrable form factor normalised to $1/w_{\rm eff}$, the Born rates, the Drude relation, and $\xi=\hbar v_{\rm w}/\Delta_{\rm top}$, $l_b\le C\,l_\mu$ with $C=k_vw_{\rm eff}(1+\kappa)/[2(1-\zeta)]$, and every requirement on $l_b/\xi$ multiplies the required mobility by $1/C$ (symbols defined in Supplementary Section~S6); the intermediate bounds, $W_{\rm tr}\le W(q_0)(1+\kappa)$ for the Hall bar and a lower bound of $(1-\zeta)W(q_0)/w_{\rm eff}$ on the average of the wire, are derived; for white noise with the whole form factor kept, $l_b=(1-\zeta)C\,l_\mu$ exactly, strictly below $C\,l_\mu$ for $\zeta>0$; for the parameters of I11, $C\le0.72$, so $l_b\le0.72\,l_\mu$ and every required mobility rises by a factor of at least $1.38$; all hypotheses of this instance can hold together & \lean{l_b_le_C_l_mu_chain}, \lean{l_b_le_072_l_mu_InAs}, \lean{white_noise_chain}, \lean{chain_hyps_satisfiable_InAs}, \lean{W1_ge_finite}, \lean{Wtr_le}, \lean{l_b_le_C_l_paper}, \lean{mobility_needed_class}, \lean{instance_InAs_smooth}, \lean{mobility_needed_InAs_smooth} & A7, A8, A22 & I4, I11 \\
\textbf{R30} Readout time at the error of the gate: $Q(2.635)>0.0041$, so a Gaussian readout with an assignment error of at most $0.41\%$ has $s\sqrt\tau>2.635$; for a gate time $\tau_g\le42$\,ns, $\tau>3.8\,\mu$s and $\tau>90\,\tau_g$ at $s\le1.35\,\mu$s$^{-1/2}$ (claimed tetron readout), $\tau>271\,\mu$s and $\tau>6450\,\tau_g$ at $s\le0.16\,\mu$s$^{-1/2}$ (Kitaev chain), $\tau>0.0308\,\mu$s and $\tau>0.73\,\tau_g$ at $s\le15\,\mu$s$^{-1/2}$, and $\tau>0.41\,\mu$s and $\tau>9.7\,\tau_g$ at $s\le4.1\,\mu$s$^{-1/2}$; the hypotheses can hold together for the tetron instance & \lean{gaussTail_2635_gt}, \lean{quantile_0041_gt_2635}, \lean{readout_time_bound_gate_2635}, \lean{kitaev_chain_rate_le}, \lean{matched_error_tetron_claimed_2635}, \lean{matched_error_kitaev_chain_2635}, \lean{matched_error_fastest_dot_2635}, \lean{matched_error_dot41_2635}, \lean{matched_error_satisfiable} & -- & C2; I1, I7 \\
\textbf{R31} Error floor and operations per lifetime, Eqs.~\eqref{eq:floor} and \eqref{eq:ops}: a readout with an assignment error of at most $p$ fits at most $N=T/\tau\le s^2T/z_p^2$ measurements into a lifetime $T$; at the error of the gate, $N<4$ for the readout claimed for a purported tetron with its own switching time, $N<3255$ with the $12.4$\,ms of its other loop, $N<7$ for the Kitaev-chain readout with its own switching time (I14), and, with the lifetime of I2, $N<1475$ for the Kitaev-chain readout and $N<1.3\times10^7$ for the fastest dot readout; an error of at most $p$ at some integration time needs $M=s^2T\ge z_p^2/[-\ln(1-2p)/2]$, i.e., $M>1686$, $1.368\times10^5$, and $2.208\times10^7$ for $p=0.41\%$, $10^{-4}$, and $10^{-6}$, the last with $Q(4.7)>10^{-6}$; the loop that bridges the two wires of the purported tetron has, as claimed, $M\le26.5$ and cannot reach the error of the gate at any integration time; the floor holds with any coherent error added, i.e., whatever $L/\xi$; a lifetime $1/(\Gamma_P+\Gamma_E)$ is at most $1/\Gamma_P$ for any rate $\Gamma_E\ge0$ of the protected channel; the hypotheses can hold together; the instances at $10^{-4}$ include the rate of $0.85\,\mu$s$^{-1/2}$ claimed for the loop along one wire & \lean{ops_per_lifetime}, \lean{ops_tetron_X_gate}, \lean{ops_tetron_12ms_gate}, \lean{ops_kitaev_chain_own_gate}, \lean{ops_kitaev_chain_gate}, \lean{ops_fastest_dot_gate}, \lean{ops_instances_1e4}, \lean{merit_needed}, \lean{merit_gate}, \lean{merit_1e4}, \lean{merit_1e6}, \lean{gaussTail_47_gt}, \lean{tetron_X_merit_le}, \lean{tetron_X_cannot_reach_gate_error}, \lean{floor_any_coherent_term}, \lean{lifetime_cap}, \lean{ops_per_lifetime_satisfiable}, \lean{merit_needed_satisfiable} & -- & C2--C4; I1, I2, I7, I13, I14 \\
\textbf{R32} Mobility for the topological phase with spin--orbit coupling, Eq.~\eqref{eq:mobility}: the lower-band spinors at the two Fermi points of a Rashba wire overlap by $c=V_Z^2/(V_Z^2+\alpha^2k_F^2)$; with the backscattering rate multiplied by $c$, $\mu>c\,e\hbar/4m^*\Delta_{\rm top}$; for every field and chemical potential of the topological phase, $c\ge[\Delta_{\rm top}/(\Delta_{\rm top}+2E_{\rm so})]^2$ with $E_{\rm so}=m^*\alpha^2/2\hbar^2$, so $\mu>e\hbar\Delta_{\rm top}/[4m^*(\Delta_{\rm top}+2E_{\rm so})^2]$, which decreases with the gap for $\Delta_{\rm top}\ge2E_{\rm so}$; for gaps between $2E_{\rm so}$ and the ceilings of R12, taken as hypotheses, $\mu>5.1$, $4.9$, and $3.9\times10^4$\,cm$^2$/Vs for $2E_{\rm so}\le36.8\,\mu$eV ($\alpha\le10$\,meV\,nm) and $7.6$, $7.1$, and $5.2\times10^4$\,cm$^2$/Vs for $2E_{\rm so}\le9.2\,\mu$eV ($\alpha\le5$\,meV\,nm); an upper bound on the spectral gap from the gap at the Fermi points & \lean{spin_overlap}, \lean{spin_overlap_unique}, \lean{mobility_needed_soi}, \lean{overlap_ge_of_fermi}, \lean{overlap_ge_topological}, \lean{mobility_needed_soi_gap}, \lean{mobility_needed_soi_wire}, \lean{soi_requirement_antitone}, \lean{mobility_soi_alpha10_gap116}, \lean{mobility_soi_alpha5_gap116}, \lean{topGap_sq_le_fermi} & A5, A7, A23 & I4, I6; $\alpha\le10$ or $5$\,meV\,nm \\
\textbf{R33} Calibration and scaling: for a Gaussian drift of the phase with a variance of at least $Dt$ a time $t$ after calibration, a mean-square splitting of at most $\varepsilon^2$, with $2\varepsilon\le E_M$, at any operating point needs $t\le2(\varepsilon/c\Delta)^2\e^{2L/\xi}/D$, a bound that shrinks by $\e^2$, with $7<\e^2<7.4$, for each unit of $L/\xi$; for a chemical potential that has moved by at least $rt$, $t\le(\pi/2)(\varepsilon/c\Delta)\e^{L/\xi}(\hbar v/L)/r$ at a zero, with the bounded form of A21; $\lvert\delta\mu\rvert<0.189\,\mu$eV ($1.53$\,neV) for $\varepsilon\le214$ ($1.73$)\,peV, $E_M\ge0.1\,\mu$eV, $L\ge3\,\mu$m, and $\hbar v\le167.7$\,meV\,nm (R43), for a phase linear in $\delta\mu$ and, at $214$\,peV, for two Fermi points of the dispersion with no linear relation assumed; $17$\,neV ($0.14$\,neV) for $\hbar v\le15$\,meV\,nm, which for the inputs of I18 holds only when the spin--orbit energy dominates or close to the bottom of the band; $N$ elements calibrated at least once per $T_{\rm cal}$, each for $t_{\rm cal}$ on one of $K$ channels, need $K\ge Nt_{\rm cal}/T_{\rm cal}$ and at least $N/T_{\rm cal}$ calibrations per unit time, with an availability of at most $1-t_{\rm cal}/T_{\rm cal}$; readout dot: the curvature of the lower level of an anticrossing is $[1+(\delta/2t)^2]^{-3/2}$ of its value at degeneracy and at most $1/(3\sqrt3\lvert\delta\rvert)$ for every $t$; for a readout rate proportional to it, half of $s^2$ needs $\lvert\delta\rvert\le1.02\,t$ and $\lvert\delta\rvert\ge2t$ leaves at most $s^2/8$; the curvatures for two couplings $t_1<t_2$ are equal at a detuning below $2t_2$ & \lean{variance_le_of_mean_sq}, \lean{calibration_interval_diffusive_envelope}, \lean{interval_bound_scaling}, \lean{exp_two_gt_seven}, \lean{exp_two_lt}, \lean{calibration_interval_linear_envelope}, \lean{stability_mu_instance}, \lean{stability_mu_instance_fine}, \lean{stability_mu_velocity}, \lean{stability_mu_velocity_fine}, \lean{stability_mu_dispersion}, \lean{channels_needed_rate}, \lean{calibration_rate_total}, \lean{duty_bound}, \lean{channels_needed_diffusive_gaussian}, \lean{curv_ratio}, \lean{curv_le_universal}, \lean{detuning_window}, \lean{signal_sq_at_two_t}, \lean{contrast_vanishes} & A9, A11, A21, A24, A25, A33 & C1; I1, I18; I16 (claimed) \\
\textbf{R34} Yield of a processor: if each of $n$ wires reaches the length threshold independently with a probability of at most $q$, all of them do with a probability $Y\le q^n\le\e^{-n(1-q)}$, so that $1-q\le\ln(1/Y)/n$; at the mobility of the median, $q\le1/2$, $Y\le2^{-n}$ and at most a quarter of tetrons have both wires longer than the length threshold (at most half without independence); $Y\ge1/2$ for a thousand (a million) tetrons requires that at most $3.5\times10^{-4}$ ($3.5\times10^{-7}$) of the wires fall short; a fraction of at least $1-f$ of working tetrons requires $1-q\le f$; the hypotheses can hold together & \lean{all_wires_yield_le}, \lean{pow_le_exp_neg}, \lean{all_wires_shortfall_le}, \lean{yield_at_median}, \lean{yield_at_median_tetron}, \lean{tetron_fraction_le}, \lean{tetron_fraction_independent}, \lean{wire_shortfall_le_defects}, \lean{shortfall_thousand_tetrons}, \lean{shortfall_million_tetrons}, \lean{shortfall_hyps_satisfiable} & A26 (A13 enters only through R38) & -- \\
\textbf{R35} Limit on the splitting for any wire: an assignment error of at most $p$ and a rotation $E\tau/\hbar\le\theta$ require $E\le\hbar\theta s^2/z_p^2$, with no premise on the wire; at an error budget of $10^{-4}$ and $\theta\le1/50$, $E<217$\,peV at the fastest dot readout and $E<1.76$\,peV at the readout rate claimed in Ref.~\citenum{Tetron2025}, so that a splitting of at least $0.1\,\mu$eV is more than 400 and $5\times10^4$ times too large; at the error of the gate and $\theta\le0.1281$, $E<2.75$\,neV and $22.2$\,peV, exceeded more than 36 and 4500 times; for a qubit of two wires with couplings $a$ and $b$, a splitting of at most $\varepsilon$ in one parity sector, $\lvert a+b\rvert\le\varepsilon$ or $\lvert a-b\rvert\le\varepsilon$, requires $\lvert\lvert a\rvert-\lvert b\rvert\rvert\le\varepsilon$, i.e., agreement to one part in 467 of an average coupling of at least $0.1\,\mu$eV for $\varepsilon\le214$\,peV and, chained to the proved limits, to one part in 56000 at the readout rate claimed in Ref.~\citenum{Tetron2025} and one part in 460 at the fastest dot readout, and the splitting in the other sector is then at least $0.1997\,\mu$eV; the hypotheses of the fastest dot instance can hold together & \lean{splitting_budget}, \lean{splitting_budget_fastest_dot}, \lean{splitting_budget_tetron_claimed}, \lean{estimated_splitting_exceeds_fastest_dot}, \lean{estimated_splitting_exceeds_tetron_claimed}, \lean{splitting_budget_gate_fastest_dot}, \lean{splitting_budget_gate_tetron_claimed}, \lean{estimated_splitting_exceeds_gate_fastest_dot}, \lean{estimated_splitting_exceeds_gate_tetron_claimed}, \lean{two_sqrt_gate_lt}, \lean{splitting_budget_satisfiable}, \lean{sector_matching}, \lean{sectors_sum_ge}, \lean{tetron_matching}, \lean{tetron_matching_tetron_claimed}, \lean{tetron_matching_fastest_dot}, \lean{tetron_other_sector} & A34 (two wires) & C1, C2; I1, I7, I16 \\
\textbf{R36} Uniform Kitaev chain with any number of sites $N$ at any chemical potential $\mu$ with $\mu^2<4(t^2-\Delta_{\rm p}^2)$, the range in which the splitting oscillates, for $0<\Delta_{\rm p}<t$: $2\Delta_{\rm p}\sin\theta\,\rho^{N/2}\lvert\sin[(N+1)\theta]\rvert\le\varepsilon_0\le(t+\Delta_{\rm p})\rho^{N/2}\lvert\sin[(N+1)\theta]\rvert/\sin\theta$, with $\rho=(t-\Delta_{\rm p})/(t+\Delta_{\rm p})$ and $\sin^2\theta=1-\mu^2/[4(t^2-\Delta_{\rm p}^2)]$, so that the decay length of the envelope does not depend on $\mu$; of any two consecutive $N$, at least one has $\varepsilon_0\ge\Delta_{\rm p}\sin^2\theta\,\rho^{(N+1)/2}$; at $\mu=0$ and even $N$ the lower bound is that of R9 & \lean{eps0_lower_mu}, \lean{eps0_upper_closed}, \lean{envelope_two_lengths}, \lean{params_exist} & A12 & -- \\
\textbf{R37} Qubit that is being measured: with the readout rate and switching time claimed for the loop that bridges the two wires of a purported tetron, $s\le1.35\,\mu$s$^{-1/2}$ and $T\le14.5\,\mu$s, the assignment error of a static signal or the probability of an odd number of switches exceeds $6\%$ at every integration time, with $Q(1.45)>0.06$ and no model of the wire or of the mechanism of the switching; if the parity that the loop is claimed to measure switches at a rate of at least $\gamma E^2/(2t)^2$ (A27), an error of at most $p$ at some integration time requires $\gamma E^2z_p^2\le(2t)^2s^2[-\ln(1-2p)/2]$; for $p=10^{-4}$, $t\le2\,\mu$eV, and $\gamma\ge10^8\,\mathrm{s}^{-1}$, $E<16.3$\,neV at the fastest dot readout and $E<1.46$\,neV at the claimed readout rate, which a splitting of at least $0.1\,\mu$eV exceeds more than 6 and 68 times, so that no integration time reaches $10^{-4}$; on the envelope with $c\Delta\ge30\,\mu$eV, $L/\xi>7.5$ and $9.9$, and $L/\xi>5.9$ at the fastest dot readout with $t\le9.2\,\mu$eV; at the error of the gate, $E<0.147\,\mu$eV and $13.2$\,neV; the model gives a switching time of at most $16\,\mu$s for $E\ge0.1\,\mu$eV; the hypotheses can hold together & \lean{tetron_X_error_gt_6pct}, \lean{gaussTail_145_gt}, \lean{measured_parity_budget}, \lean{measured_parity_fastest_dot}, \lean{measured_parity_tetron_claimed}, \lean{estimated_splitting_exceeds_measured_fastest_dot}, \lean{estimated_splitting_exceeds_measured_tetron_claimed}, \lean{measured_parity_length_fastest_dot}, \lean{measured_parity_length_tetron_claimed}, \lean{measured_parity_length_largest_coupling}, \lean{measured_parity_gate_fastest_dot}, \lean{measured_parity_gate_tetron_claimed}, \lean{model_switching_time_le}, \lean{measured_parity_satisfiable} & A9, A27 & C1--C4; I1, I3, I13, I16 \\
\textbf{R38} Mobility for the required splitting with spin--orbit coupling: with the ratio $l/\xi\ge r$ of A13 applied to the transport time $\tau_{\rm tr}/c$ (A28) and the overlap bound of R32, $\mu\ge r\,e\hbar\Delta_{\rm top}/[2m^*(\Delta_{\rm top}+2E_{\rm so})^2]$, and for a gap in a window the smaller of the values at its ends; for gaps between $20\,\mu$eV and the ceilings of $126$ and $178\,\mu$eV, taken as hypotheses, and wires of $3.5$ and $3\,\mu$m: for half of the wires $\mu>4.3$, $6.4$, $2.4$, and $3.2\times10^4$\,cm$^2$/Vs for $\alpha\le15$\,meV\,nm and $\mu>10$, $16$, $4.9$, and $6.6\times10^4$\,cm$^2$/Vs for $\alpha\le10$\,meV\,nm; for $99\%$ of the wires, $\mu>10$, $20$, $5.0$, and $6.8\times10^4$\,cm$^2$/Vs for $\alpha\le15$\,meV\,nm and $\mu>26$, $52$, $10$, and $13\times10^4$\,cm$^2$/Vs for $\alpha\le10$\,meV\,nm; the instances without the suffix \texttt{\_kf} hold for the larger ratios found at $k_F\xi\approx12$ to $19$; the hypotheses can hold together & \lean{mobility_ratio_soi_instance}, \lean{mobility_3um5_2deg_device_yield50_alpha15_kf}, \lean{mobility_3um5_2deg_optimistic_yield50_alpha15_kf}, \lean{mobility_3um5_2deg_device_yield99_alpha15_kf}, \lean{mobility_3um5_2deg_optimistic_yield99_alpha15_kf}, \lean{mobility_3um_2deg_optimistic_yield99_alpha15_kf}, \lean{mobility_3um5_2deg_optimistic_yield50_alpha10_kf}, \lean{mobility_3um5_2deg_optimistic_yield99_alpha10_kf}, \lean{mobility_kf_satisfiable}, \lean{mobility_yield_soi_satisfiable} and nine further instances & A5, A7, A13, A23, A28 & I4, I6 \\
\textbf{R39} Disorder ratios from the published distribution of the splitting: if $\ln(\varepsilon_0/2\Delta_{\rm top})$ of a disordered $p$-wave wire is normal with mean $-L[1/\xi-1/(2l)]$ and variance $L/(2l)$, up to a correction $\sigma$ in favour of the wire (A29), a median splitting of at most $E$ requires $l/\xi\ge r$ whenever $2r(1-q_0)\le1$, where $q_0\le[\ln(2\Delta_{\rm top}/E)-\sigma]\,\xi/L$, and likewise for $99\%$ of the wires with the normal quantile $z\ge2.32$; proved for the ratios found at $k_F\xi\approx12$ to $19$, which exceed those of A13, with $\sigma=1.7$, $1.3$, $2.6$, and $2.3$ for half and $1.5$, $1.0$, $3.0$, and $2.25$ for $99\%$ of the wires of $3.5$ and $3\,\mu$m at $126$ and $178\,\mu$eV, and with $\sigma=2.4$ to $4.7$ for wires of $5\,\mu$m; for wires of $10\,\mu$m the tolerated correction, $7.6$ to $12.5$, is not of order unity, and the ratios rest on the simulations; a ratio derived at a gap ceiling holds at every smaller gap; the hypotheses can hold together & \lean{ratio_of_lognormal_median}, \lean{ratio_of_lognormal_quantile}, \lean{log_ratio_window}, \lean{ratio_3um5_gap126_median}, \lean{ratio_3um_gap126_yield99}, \lean{lognormal_ratio_satisfiable} and twelve further instances & A29 & I1 and $\hbar v\ge21.6$\,meV\,nm, which enter through $n_0=L/\xi$ and $q_0$, computed outside Lean \\
\textbf{R40} Splitting of a disordered Kitaev chain of $N$ sites with hopping $t$, pairing $\Delta$, $\lvert\Delta\rvert\ne t$ (for the moments, $\lvert\Delta\rvert<t$), and any site potentials: $\lvert K\rvert/\sqrt Q\le\varepsilon_0\le\lvert K\rvert$ with an explicit $Q\ge1$, where $K=-(t+\Delta)\kappa^NW_N$, $\kappa^2=(t-\Delta)/(t+\Delta)$, and $W_N$ solves the normal chain with hopping $(t+\Delta)\kappa$ at zero energy; for independent bounded potentials with common first and second moments, an exact linear recursion for $\langle W_N^2\rangle$ and a fraction of chains with $\varepsilon_0\ge E$ of at most $(t+\Delta)^2\kappa^{2N}\langle W_N^2\rangle/E^2$; at $t=\Delta$ and non-zero potentials, the same sandwich with $K$ the last potential times the product of the ratios $\mu_j/2t$ over the other sites, and bounds on both tails of the distribution; these results bound the required ratio $l/\xi$ from above only; the hypotheses can hold together & \lean{splitting_sandwich_tneq}, \lean{K_anderson}, \lean{moments_exact}, \lean{splitting_reach_moment}, \lean{moment_hyps_satisfiable}, \lean{splitting_sandwich}, \lean{splitting_small_prob}, \lean{splitting_reach_prob}, \lean{splitting_yield_pz}, \lean{prob_hyps_satisfiable} & -- & -- \\
\textbf{R41} Readout floor for every estimator of a sampled record, without A20: for a parity that flips with probability $q$ before each of $m$ samples and is recorded as $\pm a$, $a\ne0$, in Gaussian noise of unit variance, every estimator with an erasure outcome fails with a probability of at least $q(1-q)^{m-1}\sum_{v=1}^{m}Q[(2a^2v-K)/(2\lvert a\rvert\sqrt v)]$, with $K=\ln[(1-q)/(mq)]$; the log-likelihood ratio of two such records is normal, which replaces the Gaussian step of A20; the limit of a continuous record and the values quoted in the Methods are not formalised & \lean{final_parity_floor_exact}, \lean{final_parity_floor}, \lean{llr_law} & -- & C2, C3 \\
\textbf{R42} Noise within one operation: for one Gaussian fluctuator, the variance of its integral over an operation, given its values at both ends, which enters as a definition, equals $\sigma^2\tau^2[2y-4\tanh(y/2)]/y^2$; for a $1/f$ spectrum up to $32/\tau$, the unpredictable part exceeds $0.2463A_\varphi^2\tau^2$; the bound of Eq.~\eqref{eq:fastnoise} with $W=\e^{-C_0}$, for an operation sampled at any number of times, a fixed operating point, and every square-integrable estimator of the rotation from the record of the noise outside the operation; for every number of samples, the average over the pairs of samples of the covariance of the fluctuators, given their values at both ends, is at least $0.2463A_\varphi^2$; with these two results and the susceptibility of R43, every wire with $L/\xi\le6$ at a zero of the splitting exceeds the tolerance at the fastest dot readout for every correction from the record; the same for $L/\xi\le11$ at a zero and for $L/\xi\le5$ at any fixed operating point at the readout rate claimed in Ref.~\citenum{Tetron2025}; $L/\xi\le4$ at a zero for the noise reduced by the smallest ratio of the lever arms; no instance at an arbitrary operating point at the fastest dot readout; the instances with the bound proved require $C_0\le0.4$ (A32), the five that take Eq.~\eqref{eq:fastnoise} as a hypothesis assume $W\ge0.6$ instead, and all are for a single splitting $E_M\cos\varphi$; the instances with the susceptibility of R43 take $\hbar v\le167.7$\,meV\,nm as a hypothesis, so I18 enters through R43; for a susceptibility of at least $0.2\,\mu$eV$^{-1}$, the values are $8$ at a zero and $5$ at any operating point at the fastest dot readout, $13$ and $10$ at the claimed rate, and $6$ for the lever arms; the hypotheses of every instance with the floor proved, including the sampled noise model and the band data of the fluctuators, can hold together with non-zero noise, and so can those of the instance at any operating point for a susceptibility of at least $0.2\,\mu$eV$^{-1}$; the sampled noise model holds for independent Gaussian parts of any variances; the limit of continuous time and an operating point chosen from the record are not formalised & \lean{bridgeVar_eq_tanh}, \lean{onef_floor}, \lean{kappa_formal_value}, \lean{V1_from_bands}, \lean{fast_noise_threshold}, \lean{fast_noise_threshold_zero}, \lean{fastest_dot_zero}, \lean{fastest_dot_any_point}, \lean{claimed_readout_zero}, \lean{claimed_readout_any_point}, \lean{fastest_dot_zero_gate_referred}, \lean{fastest_dot_satisfiable}, \lean{fast_noise_floor_sampled}, \lean{floorAt_sampled}, \lean{TrigGaussian.of_laws}, \lean{fastest_dot_zero_sampled}, \lean{fastest_dot_any_point_sampled}, \lean{claimed_readout_zero_sampled}, \lean{claimed_readout_any_point_sampled}, \lean{fastest_dot_zero_gate_referred_sampled}, \lean{sampledModel_one}, \lean{floor_one_sample}, \lean{bridgeKer_avg_ge}, \lean{kappa_sampled_ge}, \lean{fastest_dot_zero_ou}, \lean{fastest_dot_any_point_ou}, \lean{claimed_readout_zero_ou}, \lean{claimed_readout_any_point_ou}, \lean{fastest_dot_zero_gate_referred_ou}, \lean{Aphi_sq_ge_chi}, \lean{zero_ou_core}, \lean{any_ou_core}, \lean{fastest_dot_zero_chi}, \lean{claimed_readout_zero_chi}, \lean{claimed_readout_any_point_chi}, \lean{fastest_dot_zero_gate_referred_chi}, \lean{chiWitness_of}, \lean{loAWitness_of}, \lean{fastest_dot_zero_chi_satisfiable}, \lean{claimed_readout_zero_chi_satisfiable}, \lean{claimed_readout_any_point_chi_satisfiable}, \lean{fastest_dot_zero_gate_referred_chi_satisfiable}, \lean{fastest_dot_zero_ou_satisfiable}, \lean{fastest_dot_any_point_ou_satisfiable}, \lean{claimed_readout_zero_ou_satisfiable}, \lean{claimed_readout_any_point_ou_satisfiable}, \lean{fastest_dot_zero_gate_referred_ou_satisfiable} & A9, A11, A30, A31, A32, A33 & C1, C2; I1, I3, I17, I18 \\
\textbf{R43} Susceptibility of the phase of the oscillation: for two Fermi points of the lower Rashba band, $bk^2-\mu-(V_Z^2+\alpha^2k^2)^{1/2}=0$ with $b=\hbar^2/2m^*$, $\lvert\delta\mu\rvert\le\hbar v\lvert\delta k\rvert$ if $2bk\le\hbar v$ at both points and $\alpha\le\hbar v$, so that $\lvert\delta\varphi\rvert\ge(L/\hbar v)\lvert\delta\mu\rvert$ for $\varphi=kL$; $2bk\le\alpha+(\alpha^2+8bV_Z)^{1/2}$ for $\mu\le V_Z$; $2bk\le167.7$\,meV\,nm for $b\le1657$\,meV\,nm$^2$ ($m^*\ge0.023\,m_e$), $\alpha\le15$\,meV\,nm, and $V_Z\le1.74$\,meV, and $L/\hbar v\ge0.0178\,\mu$eV$^{-1}$ for $L\ge3\,\mu$m; the hypotheses can hold together & \lean{sqrt_step}, \lean{sqrt_mono}, \lean{mu_step_ordered}, \lean{mu_step}, \lean{phase_step}, \lean{velocity_le}, \lean{velocity_instance}, \lean{chi_ge}, \lean{velocity_instance_satisfiable} & A5, A33 & I18 \\
\end{longtable}
\endgroup

\clearpage
\begingroup
\setlength{\tabcolsep}{0pt}\renewcommand{\arraystretch}{1.18}\rowcolors{2}{white}{gray!11}
\begin{longtable}{L{7.6cm}L{6.2cm}L{3.9cm}}
\caption{\textbf{Examples of errors made by the AI agents and how each was found.} ``Same agent'' is the agent that made the error, ``second agent'' an independent instance given the same sources, and ``author'' the human. Proof steps rejected by the Lean kernel are not listed. None survives in the statements or proofs of the final package.}\label{tab:errors}\\
\hline\hline
\rowcolor{white}\textbf{Error} & \textbf{Effect} & \textbf{Found by} \\ \hline
\endfirsthead
\multicolumn{3}{l}{\textbf{Extended Data Table 2} (continued)}\\[2pt]
\hline\hline
\rowcolor{white}\textbf{Error} & \textbf{Effect} & \textbf{Found by} \\ \hline
\endhead
\hline\hline
\endfoot
\hline\hline
\endlastfoot
Signal-to-noise ratios of dispersive readout read as amplitude ratios, while the sources define power ratios $(A/B)^2$ & For the readout then used, $s^2$ overstated 24-fold and the required $L/\xi$ too low by $\ln24\approx3$ & Second agent, from the definitions in the sources \\
Unit conversions in plot labels and text (feV and neV for peV) & Required splitting misstated by factors of 1000 & Same agent and second agent \\
Value from a preprint quoted in place of the less favourable value of the peer-reviewed paper & Reported improvement overstated & Author \\
Transport time of a one-dimensional wire taken equal to the backscattering time & Required mobilities too high by a factor of 2 & Same agent, on rederiving the conversion \\
Activation gap of a fractional quantum Hall state, which is the energy of a quasiparticle--quasihole pair, used as the energy of a single excitation; in the correction, the gap of one sample described as the largest reported & Thermal population per quasiparticle underestimated by a factor of about $10^9$ at $20$\,mK; in the correction, the comparison with nanowires reversed & Same agent, on rereading the source; then a second agent, in an independent review \\
Readout input taken from one dot readout described as the fastest, without a systematic search & Time per parity measurement stated as ten times a transmon gate, whereas the fastest dot readouts approach the gate & Referee report by ChatGPT (Astra), then a second agent searching the literature \\
Gap ceiling evaluated only with aluminium parameters, although the newest purported devices use lead & Materials verdict stated for all devices, although for InAs--Pb no $g$ factor or gap-closing field has been reported independently & Author \\
\end{longtable}
\endgroup

\clearpage
\begingroup\footnotesize
\setlength{\tabcolsep}{0pt}\renewcommand{\arraystretch}{1.18}\rowcolors{2}{white}{gray!11}
\begin{longtable}{L{5.4cm}L{2.9cm}L{3.3cm}L{6.1cm}}
\caption{\textbf{Assumptions entering the Lean proofs.} Every hypothesis of the headline theorems that is not proved, sorted by kind, with the results of Extended Data Table~1 that use it. Weak coupling to a bath (A2), for instance, enters only the poisoning and thermal results (R1, R16, R21, R28). Established physics and definitions are descriptions of reality tested against experiment in the regime used. Model results and the results of our simulations are stated as named premises. Criteria are choices reported with their alternatives. Measured inputs enter as numerical hypotheses with their sources. Values marked as claimed come from the works on purported Majorana devices~\cite{Aghaee2023,Aghaee2025,Tetron2025,InAsPb2026}, which remain disputed~\cite{Legg2025TGP,Legg2026MA}. They are taken at face value, without implying that they are correct, and enter only the results that are stated as conditional on them.}\label{tab:assumptions}\\
\hline\hline
\rowcolor{white}\textbf{Assumption} & \textbf{Kind} & \textbf{Used in} & \textbf{Why it is reasonable} \\ \hline
\endfirsthead
\multicolumn{4}{l}{\textbf{Extended Data Table 3} (continued)}\\[2pt]
\hline\hline
\rowcolor{white}\textbf{Assumption} & \textbf{Kind} & \textbf{Used in} & \textbf{Why it is reasonable} \\ \hline
\endhead
\hline\hline
\endfoot
\hline\hline
\endlastfoot
\textbf{A1} Majorana operators anticommute, $\{\gamma_i,\gamma_j\}=2\delta_{ij}$, and the parity is their product & Established physics & R1--R4, R10, R28 & Holds for any fermionic mode; defines a Majorana zero mode \\
\textbf{A2} Weak coupling to the environment, described by a Lindblad generator with a Hamiltonian that conserves the fermion parity & Established physics & R1, R16, R21, R28 & Standard weak-coupling description, with golden-rule rates that agree with experiment~\cite{Catelani2011}; only the form of the rate is used \\
\textbf{A3} Detailed balance with a bath at the electron temperature, with non-negative rates and positive Gibbs weights; in R16, rates that connect every pair of levels, i.e., irreducibility (\lean{stationary_unique_gibbs_irred}); the floor of R21 without detailed balance assumes instead only non-negative rates and a ratio of excitation to relaxation rates & Established physics & R16, R21, R28 & Equilibrium statistical mechanics; any bath that can move the system between all of its levels; a bath out of equilibrium enters through its rates alone \\
\textbf{A4} Schr\"odinger evolution & Established physics & R15 & Quantum mechanics \\
\textbf{A5} Single-band Bogoliubov--de Gennes model of a proximitised Rashba wire & Established model, used for the ceilings, for the spin overlap, and, through its normal dispersion, for R43 & R11--R14, R18, R21, R32, R38, R43 & Widely used model~\cite{Lutchyn2010,Oreg2010}; the induced gap cannot exceed the gap of the parent superconductor \\
\textbf{A6} Pair breaking by the field, $\Delta_{\rm ind}^2\le\Delta_0^2[1-(B/B_c)^2]$ & Established physics; model form & R12--R14, R21 & Upper bound on the Abrikosov--Gor'kov gap of a thin film in a parallel field, i.e., for orbital pair breaking; for a film at the paramagnetic limit, $\Delta_{\rm ind}\le\Delta_0-\mu_BB$ together with $\Delta_{\rm top}<g^*\mu_BB/4$ gives lower ceilings, $92$ and $133\,\mu$eV for the two-dimensional electron gases of I6 (not formalised) \\
\textbf{A7} Drude relation, $\mu m^*=e\tau_{\rm tr}$ & Definition & R13, R14, R18, R19, R29, R32, R38 & Defines the transport time that a mobility measures \\
\textbf{A8} Class-D criterion, $l>\xi/2$, with the transport time half the backscattering time & Model result & R13, R14, R18, R19, R29 & Theoretically exact for a spinless $p$-wave channel with weak short-range disorder~\cite{Brouwer2011}; for a wire with spin--orbit coupling, the effective gap and mean free path depend on the regime~\cite{BrouwerPRB2011}, and using the spectral gap together with a spin-independent transport time is an identification that is not formalised (A23, Supplementary Section~S6); with several channels the onset is stricter, although windows reappear at shorter mean free paths~\cite{Rieder2013}; in the Kitaev chain of A13 with the Born mean free path, the transition is at $l/\xi=0.48$ for $k_F\xi=17$, $0.38$ for $k_F\xi=5$, and $0.22$ for $k_F\xi=2$, so that the criterion overstates the requirement when the Fermi energy is not far above the gap (Supplementary Section~S5); not tested experimentally \\
\textbf{A9} Exponential envelope $E\ge c\Delta\e^{-L/\xi}$ with $c=1$, for a semiconductor wire & Model result, assumed for the wire & R7, R8, R10, R22, R26, R27, R33, R37, R42 & For the uniform Kitaev chain with an even number of sites at zero chemical potential, proved with $c=1$ when $\Delta$ is the bulk gap of the chain (R9, R27, with A12); for the maxima of its oscillating splitting, proved at any number of sites and any chemical potential with $\mu^2<4(t^2-\Delta_{\rm p}^2)$ (R36); for a semiconductor wire, the form and $c=1$ are assumed; the Majorana wave functions of a Rashba wire decay exponentially~\cite{Klinovaja2012}; the limit on the splitting itself needs no envelope (R35); in general an envelope, since the splitting oscillates and can vanish; tuning to a zero or a sweet spot is covered by R10, R25, and R26; $c<1$ changes $L/\xi$ by $\ln(1/c)$; $L/\xi\le5$ at the fastest dot readout needs $c<1.7\times10^{-3}$ (R27) \\
\textbf{A10} Braiding acts as $(1+\gamma_i\gamma_j)/\sqrt2$ & Defining property of the proposal & R3, R4, R10 & Ref.~\citenum{Ivanov2001} \\
\textbf{A11} Oscillating splitting $E=E_M\cos\varphi$ & Model result & R10, R25, R26, R33, R42 & Oscillation proved for the Kitaev chain \\
\textbf{A12} The uniform Kitaev chain describes the wire; the smallest singular value $\varepsilon_0$ of its Majorana matrix is the parity splitting; its bulk gap is the gap $\Delta$ of Eq.~\eqref{eq:tradeoff} & Model result (identifications not formalised) & R9, R27, R36 & Standard for quadratic Hamiltonians, for which the quasiparticle energies are the singular values of the Majorana matrix \\
\textbf{A13} For a median splitting of $214$\,peV, the requirement at the fastest dot readout, $l/\xi\ge0.31$ ($10\,\mu$m) and $0.68$ ($5\,\mu$m) at $\Delta_{\rm top}=116\,\mu$eV, $0.30$ and $0.58$ at $126\,\mu$eV, and $0.26$ and $0.41$ at $178\,\mu$eV; for $3.5$ and $3\,\mu$m, $1.12$ and $1.65$ at $126\,\mu$eV and $0.62$ and $0.84$ at $178\,\mu$eV; for $99\%$ of the wires of $3.5$ and $3\,\mu$m, $2.75$ and $5.34$ at $126\,\mu$eV and $1.30$ and $1.74$ at $178\,\mu$eV & Our simulations & R14, R38 & Single-channel Kitaev chain with white-noise disorder; smallest value over the Fermi wave vector for $2\le k_F\xi\le29$, reduced by $3\%$ (half) or $10\%$ ($99\%$ of the wires) and rounded down (Methods, Supplementary Section~S5); at $k_F\xi\approx12$ to $19$ the values for half of the wires are $0.56$, $0.87$, $0.56$, $0.80$, $0.51$, $0.65$, $1.25$, $1.8$, $0.84$, and $0.97$ in the same order, stable within $6\%$ with half the lattice constant and four times the realisations, and consistent with the published distribution of the splitting (R39); the structure of the splitting is proved (R40), the values are not; with Gaussian-correlated disorder of correlation length $\lambda$, the requirement for $3$ and $10\,\mu$m rises by 10 to 23\% at $2k_F\lambda=1$ and by a factor of 2.3 to 2.7 at $2k_F\lambda=2$, relative to white noise in the same simulations (Supplementary Section~S6); the lengths of $3$ and $3.5\,\mu$m are those reported for the purported devices of Refs.~\citenum{Aghaee2025,Tetron2025}; the velocity uses a topological gap of $60\,\mu$eV, the largest claimed in Ref.~\citenum{Aghaee2023} (Methods) \\
\textbf{A14} A wire under the superconductor and the gates has the transport time of a gated Hall bar on the same kind of wafer, measured with the superconductor removed, for which we take the highest mobility that we found (I8) & Empirical assumption; in the Born approximation, its direction for weakly correlated disorder follows from R29 & Every comparison of R13, R14, R18, R32, R38 with measured mobilities & The superconductor and the further elements of a device add disorder; in the Born approximation the two-dimensional transport time overstates the mean free path of a wire $100$\,nm wide, within the widths of $100$ to $120$\,nm of gate-defined InAs--Al wires~\cite{Nichele2017}, with a spin-orbit coefficient of at most $50$\,meV\,nm by a factor of at least $1.38$ for weakly correlated disorder and spin-independent matrix elements, i.e., without the spin overlap that reduces backscattering in a wire with spin--orbit coupling (R29; at $100$\,meV\,nm, $C\approx1.2$) and by far more in Born estimates for correlated disorder with $2k_F\lambda\lesssim4$; the conversion could understate the mean free path only for smoother disorder, which in our simulation at $2k_F\lambda=6$ removes the topological phase at every $l_b/\xi\le4$, or for rare strong scatterers outside the Born approximation (Supplementary Section~S6); the Al could also screen the charged impurities that limit a gated Hall bar, in which case the mobility of ungated wafers, $(0.9$--$1.3)\times10^5$\,cm$^2$/Vs~\cite{Suto2022}, would be the better proxy, and R29 omits the spin overlap of a band with spin--orbit coupling, which suppresses backscattering in the wire (A22) \\
\textbf{A15} A burst adds, independently of the error already present, a uniformly random error on the islands that it hits, and these islands support a logical operator of the block & Model of the burst & R20 & The theorems hold for a uniformly random error from any group $R$ of errors and need only that $R$ contain an undetectable logical operator; a poisoned island is left with a random parity whatever its earlier state; the invariance of the error distribution then follows (\lean{randomise_inv}); bursts spread over many qubits~\cite{McEwen2022}; how often they cover a logical operator and how fully they randomise the qubits of a given platform must come from experiment \\
\textbf{A16} The excitation energy of the two-level thermal model is the gap; for fractional quantum Hall states, half the activation gap $\Delta$ of $R_{xx}\propto\e^{-\Delta/2k_BT}$ & Model result (identification not formalised) & R21 & Lowest excitation of a gapped system; activation gaps are fitted with $R_{xx}\propto\e^{-\Delta/2k_BT}$ \\
\textbf{A17} The relative charge of the two wires of a tetron splits the parity states by the charge dispersion of a single lumped Josephson link, Supplementary Eq.~(S8), at the worst-case gate charge, for $E_J\geq3E_{C0}$ & Established physics; model result (lumped link) & R22, R23 & Asymptotic result of Ref.~\citenum{vanHeck2012} for a stiff link; measured in transmons~\cite{Koch2007,Schreier2008}; possibly an overestimate for a continuous backbone \\
\textbf{A18} Gaussian, quasistatic $1/f$ charge noise, $T_\varphi=\hbar/(DA\sqrt\Lambda)$ & Model result & R23 & Standard form for charge qubits~\cite{Koch2007}, with $\Lambda$ of order 1 to 8 \\
\textbf{A19} The total splitting is at least each of its two parts, the overlap and the charging term, which do not cancel & Model premise & R22 & The parts depend differently on length and gate charge; the requirement also holds for their sum \\
\textbf{A20} Readout model for any estimator: a symmetric telegraph process with switching time $T$ and a uniform prior on the initial parity, observed in white Gaussian noise; window weights $\e^{-\delta/T}$ for no switch and $(\delta/T)\e^{-\delta/T}$ for one switch; window independent of the earlier history; Bayes error of the test between two Gaussian distributions of the window increment with equal or unequal prior weights (named premises \texttt{P\_gauss\_tv\_overlap}, \texttt{P\_gauss\_weighted\_overlap}); for the full record, even with the switching time given to the estimator, the two hypotheses are Gaussian processes with mean paths that differ by a known drift; by the Cameron--Martin theorem their total-variation distance equals that of two one-dimensional Gaussian distributions separated by the norm of the drift difference, the matched-filter signal (not formalised: measures on trajectories are beyond the scope of the package) & Model premise; established results (Bayes error, Cameron--Martin theorem) & R24 & The process and the noise are C2 and C3, from which the window weights and the independence follow; the uniform prior is that of an unknown parity; Bayes error of the two-point test (Supplementary Section~S2), with unequal weights by the same likelihood-ratio test; both forms checked by quadrature to seven digits \\
\textbf{A21} Phase drift since calibration Gaussian with variance $v$, or bounded by $\pi/2$; drift and change during an echo independent & Model premise & R26, R33 & A bound on the variance alone gives no floor; the bounded form needs no Gaussian law \\
\textbf{A22} Born approximation, single subband, hard-wall transverse mode, spin-independent matrix elements without the spin overlap of a band with spin--orbit coupling, same quantum well for wire and Hall bar; disorder spectrum continuous, non-negative, and not increasing with $q$, with $W(0)\le\rho W(q_0)$; continuous, integrable form factor normalised to $1/w_{\rm eff}$; the Born rates enter as hypotheses of \lean{l_b_le_C_l_mu_chain} & Model premise & R29 & Lowest order in the disorder; fails for rare strong scatterers and for dense smooth disorder (Supplementary Section~S6); for the parameters of I11 at a Zeeman energy of $0.3$\,meV, the spin overlap is about $0.03$, so R29 bounds the spinless case only; the bound on the average of the wire is derived, since the part of the form factor beyond $4\pi/w$ is non-negative \\
\textbf{A23} Class-D criterion with spin--orbit coupling: the backscattering rate of a spin-independent potential is multiplied by the spin overlap of the two Fermi points, with the spectral gap in the criterion & Model premise & R32, R38 & Lowest order in the disorder~\cite{BrouwerPRB2011}; the reduction of the gap at the Fermi points, which raises the requirement, and the choice between the spectral gap and the pairing gap at the Fermi points are not formalised (Supplementary Section~S6) \\
\textbf{A24} Drift since calibration: the variance of the phase of the splitting is at least $Dt$ a time $t$ after calibration, or the chemical potential has moved by at least $rt$ & Model premise & R33 & Drift with a $1/f^2$ spectrum, i.e., a variance that grows linearly in time, dominates the low-frequency noise of the gate voltages in an array of ten quantum dots~\cite{Rao2025}; for a $1/f$ spectrum the variance grows more slowly (Supplementary Section~S3); we found no drift data for a purported Majorana device beyond I16 \\
\textbf{A25} Readout rate proportional to the quantum capacitance of a two-level anticrossing, i.e., to the curvature of $E_-=-(\delta^2+4t^2)^{1/2}/2$, at fixed noise & Model premise & R33 & Standard description of the dispersive readout of a quantum dot at zero temperature and low frequency; for a parity readout the signal is the difference of two such capacitances with couplings that depend on the parity \\
\textbf{A26} Each wire reaches the length threshold independently of the others with a probability of at most $q$; a tetron works only if both of its wires do & Model premise & R34 & Independent disorder realisations, as in the simulations (A13); defects that are correlated between wires would change the count; the defective qubits that an error-correcting code tolerates enter as the fraction $f$ \\
\textbf{A27} The parity that the loop is claimed to measure switches at a rate of at least $\gamma E^2/(2t)^2$ for a splitting $E$ that does not commute with it, with $t$ the coupling of the readout dots to the zero modes and $\gamma$ the strength of the charge noise on the dots & Model premise; claimed & R37 & Estimate of Ref.~\citenum{Tetron2025} away from the tuned operating point of its interferometer, taken at face value, without implying that it is correct; with the values of I16 it gives a switching time of at most $16\,\mu$s (R37), against the $14.5\,\mu$s claimed at the tuned point and $2$ to $5\,\mu$s away from it; in one of the two sectors of the total parity the model rate is smaller at the tuned flux and balanced couplings; the $6\%$ bound of R37 does not use this premise \\
\textbf{A28} For a splitting at the maxima of its oscillations, the disorder requirement $l/\xi\ge r$ of the spinless chain (A13) holds for the Rashba wire with the transport time $\tau_{\rm tr}/c$, i.e., $r\hbar c/2\tau_{\rm tr}\le\Delta_{\rm top}$, where $c$ is the spin overlap of the two Fermi points (A23); for $99\%$ of the wires, $r$ is the value of A13 & Model premise & R38 & An identification that we do not derive or validate; the ratio simulated at the gap ceiling is applied at every smaller gap, where the wire is shorter in units of $\xi$; the spin overlap is that of an infinite wire in the Born approximation and the simulations are those of a single-channel chain without spin; in a numerical test on a disordered Rashba wire, the identification held within a factor of three in the median splitting at generic operating points and failed at operating points tuned to a zero of the splitting, where half of the wires reached the required splitting at $1.7$ to $17$ times the reference mobility, above the bounds of R38 (Supplementary Section~S6) \\
\textbf{A29} Distribution of the splitting of a disordered $p$-wave wire: $\ln(\varepsilon_0/2\Delta_{\rm top})$ is normal with mean $-L[1/\xi-1/(2l)]$ and variance $L/(2l)$, up to a correction of at most $\sigma$ in favour of the wire & Model result & R39 & Eq.~(18) of Ref.~\citenum{Brouwer2011}, derived for $\xi,l\gg1/k_F$ with a correction of order unity that the asymptotic argument leaves undetermined; in the chain of A13 at $k_F\xi\approx19$, the mean decay rate agrees within $4\%$ for $l/\xi\ge1.5$ and the correction is $0.9$ to $2.0$ in favour of the wire; not valid close to the critical disorder or for $k_F\xi$ of order one \\
\textbf{A30} Charge noise on the chemical potential of the wire: a $1/f$ spectrum with an amplitude of at least the amplitude measured on quantum dots (I17) times a transfer factor & Model premise, untested & R42 & We found no measurement of the charge noise on the chemical potential of a proximitised wire; Ref.~\citenum{Tetron2025} names charge noise that leads to fluctuations of the Majorana splitting without a value; the second threshold changes by half the logarithm of the transfer factor in power at a zero and by the logarithm at a maximum; averaging over independent patches along the wire lowers it further (Supplementary Section~S3); for a qubit of two wires, noise common to both wires can cancel in the parity sector set by the difference of the couplings, which R42 does not cover \\
\textbf{A31} Noise model within one operation: the phase of the splitting is the operating point, held during the operation, plus independent stationary Gaussian fluctuators with exponentially decaying correlations and a $1/f$ distribution of rates up to at least $32/\tau$; every record used for a correction is taken outside the operation & Model premise & R42 & A widely used model of $1/f$ noise; a few strong two-level fluctuators are not Gaussian; a scheme that modulates the gates faster than $1/\tau$ or senses the chemical potential of the wire during the operation is not covered; $32/\tau$ corresponds to $84$\,MHz at the fastest dot readout, whereas the amplitudes of I17 are measured near $1$\,Hz, so the extension of the spectrum is untested; the numerical values use rates up to $10^3/\tau$ \\
\textbf{A32} Sampled noise model: at each of $n$ sampling times of the operation, the noise is a function of the record of the noise outside the operation plus a remainder that is independent of this record; both parts are centred Gaussian vectors with non-negative covariances and a total variance $C_0\le0.4$; the covariance of the remainder at the midpoints of $n$ equal intervals is at least the sum of the covariances of the fluctuators of A31 given their values at the two ends of the operation & Model premise & R42 & For jointly Gaussian noise and record, the two parts are the conditional mean and its remainder; for the fluctuators of A31, the record outside the operation enters through the values at its two ends, and both covariances are non-negative (checked numerically); the formula for the covariance of one fluctuator (Supplementary Section~S3) agrees with a numerical Gaussian conditioning and is not derived in Lean; $C_0\le0.4$ holds for $A_\varphi^2\le0.043$ with rates between $0.1/\tau$ and $10^3/\tau$, so the instances of R42 do not cover stronger noise; for an operating point chosen from the earlier record, the weight $\e^{-2C_0}$ is supported only numerically \\
\textbf{A33} Phase of the oscillation of the splitting: $\varphi=k_FL$, with $k_F$ the Fermi wavevector of the lower band of the Rashba wire (A5) at a chemical potential $\mu\le V_Z$ & Model result & R25, R33, R42, R43 & The splitting of a Rashba wire oscillates with $k_FL$~\cite{Rainis2013}; the pairing shifts $k_F$ from its value in the normal dispersion, which we do not include; $\mu\le V_Z$ follows from the criterion for the topological phase; the susceptibility $L/\hbar v$ equals $L/\alpha$ only when the spin--orbit energy exceeds the Zeeman energy; in the limit of weak spin--orbit coupling, the pairing lowers $k_F$ and raises the susceptibility, and we have not shown this in general; the susceptibility grows without bound towards the bottom of the band, so that R43 is a lower bound, whereas the instances of R42 also require an upper limit on the phase noise ($C_0\le0.4$, A32) \\
\textbf{A34} Splitting of a qubit of two wires at fixed total parity: $\lvert a+b\rvert$ in one parity sector and $\lvert a-b\rvert$ in the other, with $a$ and $b$ the couplings of the zero modes of the two wires; the splitting of a wire estimated in Ref.~\citenum{Tetron2025} read as the average $(\lvert a\rvert+\lvert b\rvert)/2$ & Model result, not formalised & R35 & As defined in Ref.~\citenum{Tetron2025} and in the model of Ref.~\citenum{Laubscher2026}; factors of two between a coupling and a splitting weaken none of the statements of R35 \\
\textbf{C1} Error budget $p=10^{-4}$; tolerance $\theta=2\sqrt p$ or $2p$ for a coherent error & Criterion & R5, R7--R10, R22, R26, R27, R33, R35, R37, R42 & Both tolerances reported; the tolerance is a sufficient condition on the rotation angle: a Pauli twirl of a rotation by $\theta$ has an error probability of at most $\theta^2/4$ (R26) \\
\textbf{C2} Gaussian readout noise with a signal-to-noise ratio growing as $\sqrt\tau$ & Criterion & R5--R10, R17, R22, R24, R26, R27, R30, R31, R35, R37, R41, R42 & Noise of a readout limited by its amplifier and, by the central limit theorem, of any integrated signal of many independent samples; R5, R7, R17, R30, R35, and R37 use only the tail function of the integrated signal with a threshold and hold for any distribution of the noise with its own $z_p$; for noise that is correlated in time the signal-to-noise ratio grows more slowly than $\sqrt\tau$; for an estimator that processes the record in any other way, Eq.~\eqref{eq:time} and R24 hold for Gaussian noise only (Supplementary Section~S2) \\
\textbf{C3} Parity switching as a Poisson process & Criterion & R5, R6, R17, R24, R28, R31, R37, R41 & A burst that randomises the parity, at the rate $1/T$, corresponds to Eq.~\eqref{eq:floor} with $T$ replaced by $2T$; bursts correlated across qubits are treated in R20 \\
\textbf{C4} Failure criterion of Eq.~\eqref{eq:floor}: a measurement fails when the noise misassigns a static signal or when the parity has switched an odd number of times during the integration & Criterion & R5, R6, R17, R31, R37 & A convention; the optimal estimator does better by a factor of at most $2.6$ for our readouts (Methods); R24 and R41 bound every estimator, with erasures counted as failures \\
\textbf{I1} $s\le15\,\mu$s$^{-1/2}$ for the fastest dispersive readout of a quantum dot that we found, $s\approx4.1$ and $6.9\,\mu$s$^{-1/2}$ for other dot readouts; $s\le1.35$ and $0.16\,\mu$s$^{-1/2}$ for the readout claimed for a purported tetron ($0.85\,\mu$s$^{-1/2}$ for its loop along one wire, in \lean{ops_instances_1e4}) and the parity readout of a minimal Kitaev chain & Measured; claimed & R5, R7--R10, R14, R17, R22, R24, R26, R27, R30, R31, R33, R35, R37, R39, R42 & $A/(2B)=15$ in $1\,\mu$s at optimised drive~\cite{deJong2021}; Refs.~\citenum{Ibberson2021,Stehlik2015}; claimed in Ref.~\citenum{Tetron2025}, with the signal-to-noise ratio as defined there, $A/(2B)$, and taken at face value, without implying that it is correct; $d/(\sigma_e+\sigma_o)=1.958$ in $150\,\mu$s~\cite{vanLoo2026}, with $s\le0.16\,\mu$s$^{-1/2}$ checked in Lean \\
\textbf{I2} Parity lifetime $0.4$\,s & Measured & R5, R6, R17, R24, R31 & Reference parity lifetime, measured in real time on an Al island, Coulomb-blockaded with $E_C\approx90\,\mu$eV at integer gate charge, so the suppression by the charging energy is included; mean quiet period, ended by Cooper-pair breaking~\cite{Mannila2022}; longer times have been reported for a NbTiN island (about a minute, from switching-current histograms~\cite{vanWoerkom2015}) and for the charge parity of transmons (of the order of seconds~\cite{Connolly2024}), which would lower the floors and raise the numbers of operations that use I2, so that the statements that the Kitaev-chain readout cannot reach $10^{-4}$ (R17, R24) are not guaranteed for a lifetime of several seconds; about $0.7$\,s, the inverse of the burst rate of $1.5$\,Hz corrected for the finite traces, which changes no result except that the floor of R24 for the Kitaev-chain readout falls to about $1.2\times10^{-4}$, still above $10^{-4}$ \\
\textbf{I3} $c\Delta\ge30\,\mu$eV, or $\ge3\,\mu$eV in the robustness bounds & Favourable choice & R7, R8, R10, R22, R26, R27, R37, R42 & A larger gap raises the requirement; at the smallest gap claimed in I15, $20\,\mu$eV, the requirement of R7 is lower by $0.4$, and R8 covers gaps down to $3\,\mu$eV \\
\textbf{I4} $m^*\le0.028\,m_e$ & Measured & R13, R14, R18, R29, R32, R38 & In the wafers compared~\cite{Suto2022} \\
\textbf{I5} $\Delta_{\rm ind}\le0.3$\,meV & Measured & R13 & Largest induced gap that we found for InAs--Al wires, $270\,\mu$eV~\cite{Deng2016} \\
\textbf{I6} Nanowires: $g\le4$, $B_c\le2.2$\,T, induced gap at zero field $\le270\,\mu$eV. Two-dimensional electron gases: $g\le4.2$, with $B_c\le2.9$\,T and a gap $\le180\,\mu$eV in one device, or $B_c\le4$\,T and $\le260\,\mu$eV in a second, highly favourable device & Measured & R12--R14, R32, R38 & Epitaxial InAs--Al wires~\cite{Deng2016} and two-dimensional electron gases~\cite{Suominen2017,OFarrell2018}; $g$ from the slope of subgap states; larger $g$ factors have been measured in the same way in nanowires at higher carrier density, where the induced gap is softer, and inferred for two-dimensional electron gases (Supplementary Section~S4) \\
\textbf{I7} Two-qubit gate of $42$\,ns with an error of $0.41\%$ & Measured & R17, R30, R31, R35 & Mean CZ error including crosstalk and leakage on the 105-qubit processor, Supplementary Table~S5 of Ref.~\citenum{Google2025}; the same processor runs a surface-code cycle of $1108$\,ns including readout \\
\textbf{I8} $\mu\le5\times10^4$\,cm$^2$/Vs & Measured & R18 & Highest mobility that we found in the literature for a gated Hall bar on InAs--Al wafers, measured with the superconductor removed and independently of the claims under test~\cite{Suto2022} \\
\textbf{I9} Activation gap of $0.82$\,K ($\nu=5/2$), as reported; temperature $\ge20$\,mK & Measured & R21 & Ref.~\citenum{Chung2021}, with the convention of A16 (Supplementary Section~S1) \\
\textbf{I10} $E_{C0}=160\,\mu$eV (range $22\,\mu$eV to $1.6$\,meV); charge noise $A=10^{-4}$ to $10^{-3}\,e$ & Assumed; measured in other devices & R22, R23 & Island charging energy of the proposal of Ref.~\citenum{Karzig2017}, a design value and not a measurement, as a stand-in, since no $E_{C0}$ has been reported; range as in InAs--Al islands (Supplementary Section~S3); noise amplitude of superconducting charge devices~\cite{Koch2007} \\
\textbf{I11} $k_v\le0.02$\,nm$^{-1}$, $w=100$\,nm ($w_{\rm eff}\le67$\,nm), $\rho\le2$, $q_0/2k_2\le0.3$, $\zeta\le10^{-3}$ & Model parameters; $w$ from gate-defined InAs--Al wires & R29 & Rashba wire with a spin-orbit coefficient of $50$\,meV\,nm and $m^*=0.028\,m_e$ ($C\approx1.2$ at $100$\,meV\,nm); Hall bar at $10^{12}$\,cm$^{-2}$; $\rho\le2$ for correlation lengths up to about $8$\,nm; gate-defined InAs--Al wires are $100$ to $120$\,nm wide in Ref.~\citenum{Nichele2017}; the instance is at $100$\,nm and holds only near this width, as $q_0/2k_2$ exceeds $0.3$ below about $95$\,nm; for white noise at $50$\,meV\,nm, the ratio $l_b/l_\mu$ grows linearly with $w$ and stays below 1 up to about $150$\,nm; a hard-wall wire $100$\,nm wide has a subband spacing of about $4$\,meV, consistent with the single subband of A22 \\
\textbf{I12} $E_C\ge90\,\mu$eV, $k_BT\le8.617\,\mu$eV ($100$\,mK) & Measured & R28 & Coulomb-blockaded Al island of Ref.~\citenum{Mannila2022}, at integer gate charge \\
\textbf{I13} Switching times of $14.5\,\mu$s and $12.4$\,ms (central values of Ref.~\citenum{Tetron2025}) for the loop that bridges the two wires and the loop along one wire of a purported tetron, labelled X and Z in that work; for the first, an operational assignment error, the probability that two successive measurements disagree, of $16\%$ at an integration time of $2\,\mu$s & Claimed & R24, R31, R37 & Ref.~\citenum{Tetron2025}, taken at face value, without implying that they are correct; its authors attribute the first mainly to the residual coupling of the zero modes of a wire and the second to poisoning by external quasiparticles; Ref.~\citenum{InAsPb2026} claims about $20$\,s for a loop along one wire of a purported InAs--Pb tetron, attributes it to the larger gap of Pb, and contains no measurement of a loop that bridges two wires \\
\textbf{I14} Parity switching time of a minimal Kitaev chain, $1.85\pm0.03$\,ms, entered as $T\le1.88$\,ms & Measured & R31 & Ref.~\citenum{vanLoo2026}, from a hidden Markov analysis of the parity record of the same device as the readout of I1 \\
\textbf{I15} Values claimed for purported Majorana devices: topological gaps of $20$ to $60\,\mu$eV, with Hall bars of $\mu\le10^5$\,cm$^2$/Vs and $m^*\le0.032\,m_e$; for a purported InAs--Pb tetron, topological gaps of up to about $70\,\mu$eV and an operating field that, with the $g$ factor of up to $6.4$ of Ref.~\citenum{Aghaee2023}, gives $\Delta_{\rm top}<353\,\mu$eV; $L/\xi\gtrsim1$ & Claimed & R18, R19; comparison with R7 & Refs.~\citenum{Aghaee2023}, \citenum{InAsPb2026}, and \citenum{Tetron2025}, respectively; taken at face value, without implying that they are correct; they enter only the conditional statements of R18 and R19 and the comparison of the claimed $L/\xi$ with the requirement of R7; Supplementary Section~S7 gives the claimed values \\
\textbf{I16} For a purported tetron: estimated splitting of $0.1$ to $0.3\,\mu$eV, couplings of the dots to the zero modes of about $2$ to $9\,\mu$eV, a strength of the charge noise on the dots of $0.1$ to $1$\,GHz, and a drift of about $100\,\mu$V in the plunger voltages of the wires between measurements up to five days apart & Claimed & R33, R35, R37 & Ref.~\citenum{Tetron2025}, taken at face value, without implying that they are correct; the lever arm of the plunger gates on the chemical potential is not reported \\
\textbf{I17} Charge noise on gate-defined quantum dots: amplitude at $1$\,Hz of at least $0.54\,\mu$eV$/\sqrt{\mathrm{Hz}}$; ratio of the lever arms of the wire and of a dot of at least $0.162$ & Claimed; measured; simulated & R42 & $\sqrt{S_0}=0.96$ to $1.8\,\mu$eV claimed for the dots of a purported Majorana device~\cite{Aghaee2025}, converted as $A^2=S_0/\pi$ and taken at face value, without implying that it is correct; $0.6$ to $1.9\,\mu$eV$/\sqrt{\mathrm{Hz}}$ measured on Si/SiGe dots (Supplementary Section~S3); lever arms of $78$ to $85$\,meV/V simulated for the wires of an earlier device~\cite{Aghaee2023} and $0.45$ to $0.48$\,eV/V for the dots~\cite{Aghaee2025} \\
\textbf{I18} $m^*\ge0.023\,m_e$; spin--orbit coefficient $\alpha\le15$\,meV\,nm; Zeeman energy $V_Z\le1.74$\,meV & Assumed bounds & R33, R42, R43 & A mass below the band-edge mass of InAs~\cite{Vurgaftman2001}, $0.026\,m_e$, which confinement and hybridisation with Al increase; $V_Z=g\mu_BB/2$ with $g=15$ at $4$\,T or $g=27$ at $2.2$\,T, more than three times the largest value that follows from I6, chosen to allow for the larger $g$ factors that have been reported (Supplementary Section~S4); for a larger $V_Z$, the bound on $\hbar v$ of R43 grows at most as $V_Z^{1/2}$; $15$\,meV\,nm is the upper end of the coefficients estimated for the purported devices, and at $28$\,meV\,nm, the largest coefficient that we found for these quantum wells and an extremely optimistic value, the bound on $\hbar v$ is larger by $9\%$ \\
\end{longtable}
\endgroup

\end{document}


\renewcommand{\theequation}{S\arabic{equation}}
\title{Supplementary Information for\texorpdfstring{\\}{ } Machine-checked limits of topological qubits}

\author{Henry~F.~Legg}
\affiliation{SUPA, School of Physics and Astronomy, University of St Andrews,
North Haugh, St Andrews, KY16 9SS, United Kingdom}
\maketitle

Here we give the theorems, derivations, numbers, sources, and caveats behind the statements of the main text, the Methods, and the Extended Data Tables that point to the Supplementary Information. Equations of this document carry the prefix S, and equation numbers without it refer to the main text and its Methods. The labels of proved results (R) and of assumptions (A, C, and I) are those of Extended Data Tables~1 and 3. Each of Eqs.~\eqref{eq:braid}--\eqref{eq:thermal} and \eqref{eq:mobprot} follows from stated premises by a proof that the kernel has checked, Eq.~\eqref{eq:charging} is itself a premise (A17), and Eqs.~\eqref{eq:pstarSI} and \eqref{eq:condvar} are not formalised. The status of the other equations is stated where they appear.

\section{Poisoning, braids, bursts, and thermal excitation}
\label{sec:channels}

\emph{Poisoning split by island charge.} The poisoning theorem (R1) fixes only which parts of the jump operators change the parity, while the rate itself is taken from experiment. The split of Eq.~(1) by island charge (R28) assumes in addition a charge operator that commutes with the parity and a pure code state of definite island charge. For any mixture of code states of definite charge, we prove that the parity-odd parts of the charge-conserving jumps still give a lower bound on the rate at which the parity leaves the code space (\lean{mixed_rate_charge_split}). Coherent superpositions of different total charges are not covered. The charge here is the total charge of the island, not the relative charge of the two wires that enters Eq.~\eqref{eq:charging}. The suppression of charge-changing jumps assumes a gate charge away from charge degeneracy and detailed balance with a thermal source, which does not cover nonequilibrium quasiparticles above $E_C$.

\emph{Erasures.} Since the parity of a tetron anticommutes with every single Majorana operator, a single poisoning event takes the qubit out of its code space (R1), a leakage error in the terminology of Ref.~\citenum{Karzig2017} that could be detected and corrected as an erasure. If the parity is checked every $\tau$, two poisoning events between checks escape detection and flip the logical state if they occur on different wires (R2). For uncorrelated events, which form a Poisson process at rate $\Gamma$, the probability of two or more events in one interval is at most $(\Gamma\tau)^2/2$ (R28). An event that conserves the charge of the island cannot be seen by a charge sensor (R28), so it must be detected by the parity measurement itself. Eq.~(2) bounds the speed of that measurement. Local detection of quasiparticles near each zero mode has been proposed to convert such events into erasures~\cite{Alase2024}, a scheme with side information that our floors do not cover.

\emph{Braids.} Every element $U$ of the group generated by braids acts on the Majorana operators as a signed permutation,
\begin{equation}
U\gamma_jU^{-1}=\pm\gamma_{\sigma(j)},
\label{eq:braid}
\end{equation}
where $\sigma$ is a permutation of the zero modes (R3). Products of Majorana operators are therefore mapped to such products up to a sign (R4). For the four zero modes of a tetron, the group does not contain the $T$ gate (R3).

\emph{Bursts.} Suppose that a burst occurs with probability $q$ per cycle and adds a uniformly random error on the islands that it hits, whatever error was already present (A15). If the islands hit by every burst support both logical operators of a block that encodes one logical qubit, every decoder of every stabiliser code fails with probability at least $3/4$ per burst, so that the logical error per cycle obeys
\begin{equation}
P_L\geq\frac{3q}{4},
\label{eq:burst}
\end{equation}
whatever the code and its distance (R20). If only a fraction $r$ of bursts cover a logical operator, $P_L\geq qr/2$. The fraction $r$, which depends on the code distance, must come from experiment, as for superconducting qubits.

The burst bound (\lean{logical_error_floor_three_quarters}) holds for any stabiliser code, with errors of a block forming a finite abelian group, a syndrome homomorphism, and any decoder. If the distribution of the error left by a burst is invariant under a subgroup $H$ of undetectable logical operators, every decoder succeeds with probability at most $1/|H|$, so the logical error per cycle is at least $q(1-1/|H|)$, i.e., $3q/4$ for one logical qubit, $|H|=4$ (\lean{burst_subgroup_success_le_inv}, \lean{logical_error_floor_subgroup}). A code of four islands shows that these hypotheses can be met (\lean{half_block_instance}, \lean{full_block_instance}, \lean{partial_instance}). No surface code is formalised and the theorems do not establish how often bursts cover a logical operator.

\emph{Thermal excitation.} For a code system coupled to a bath that obeys detailed balance, the unique steady state is the Gibbs state if the rates connect every pair of levels (R16). Since the topological gap is below the induced gap throughout the topological phase, the thermal population $p_{\rm th}$ of a topological wire at temperature $T_{\rm b}$ then obeys
\begin{equation}
p_{\rm th}>\frac{1}{1+\e^{\Delta_0/k_BT_{\rm b}}},
\label{eq:thermal}
\end{equation}
where $k_B$ is the Boltzmann constant and $\Delta_0$ the induced gap at zero field (R21). This step identifies the excitation energy of a two-level thermal model with the gap, an identification that is not formalised (A16). These bounds concern occupation, not the rate of thermally induced errors.

A second thermal bound (R21) assumes neither detailed balance nor uniqueness nor irreducibility. Let every level outside a set $E$ of levels be excited into $E$ at a total rate of at least $a$ and every level in $E$ relax out of it at a total rate of at most $b$. Any stationary distribution $\pi$ of a master equation with non-negative rates then obeys $\pi(E)\geq a/(a+b)$ (\lean{excited_pop_ge}). If $a\geq\e^{-\Delta E/k_BT_{\rm eff}}\,b$ for an excitation energy $\Delta E$, the occupation of $E$ is at least $1/(1+\e^{\Delta E/k_BT_{\rm eff}})$, the form of Eq.~\eqref{eq:thermal} at an effective temperature $T_{\rm eff}$ that is defined by the rates and is not a property of the bath (\lean{excited_pop_ge_boltzmann}).

\emph{Thermal excitation and fractional quantum Hall states.} Neither a topological gap of tens of microelectronvolts nor a $\nu=5/2$ fractional quantum Hall state offers a qualitative thermal advantage over a transmon. The transport activation gap of the $\nu=5/2$ state, the energy of a quasiparticle--quasihole pair extracted from $R_{xx}\propto\e^{-\Delta/2k_BT}$~\cite{Pan2008}, has reached about $0.82$\,K~\cite{Chung2021}, i.e., about $35\,\mu$eV per quasiparticle, which at $20$\,mK gives an excited population above $7\times10^{-10}$ (\lean{fqh_5_2_quasiparticle_instance}). A nanowire with a topological gap of $30\,\mu$eV is excited less than 70 times as often (\lean{fqh_5_2_vs_nanowire}; the ratio itself is about 22). For the $\nu=12/5$ state, a candidate for Fibonacci anyons, Ref.~\citenum{Kumar2010} fits $R_{xx}\propto\e^{-\Delta/k_BT}$, so its gap of $80$\,mK is already the energy of one quasiparticle and gives a population of about $3\times10^{-4}$ at $10$\,mK.

\section{Readout floor: theorems, positive control, and any estimator}
\label{sec:readout}

\emph{Other readout inputs.} With the readout rate $s$ defined by $s\sqrt\tau=A/(2B)$ (Methods), Refs.~\citenum{Ibberson2021,Stehlik2015} report power ratios of $3.3$ in $50$\,ns and $76$ in $400$\,ns, i.e., $s\approx4.1$ and $6.9\,\mu\mathrm{s}^{-1/2}$. Ref.~\citenum{vanLoo2026} defines $d/(\sigma_e+\sigma_o)$, which equals $s\sqrt\tau$, and reports $1.958$ in $150\,\mu$s, i.e., $s\le0.16\,\mu\mathrm{s}^{-1/2}$ (\lean{kitaev_chain_rate_le}).

\emph{Readout floor (theorems).} Gaussian noise (C2) is that of a readout limited by its amplifier and, by the central limit theorem, of any signal that is integrated over many independent samples. The theorem \lean{readout_floor} states that, for any function $Q$ that exceeds $p$ below $z$, $\max\{Q(s\sqrt\tau),\,[1-\e^{-2\Gamma\tau}]/2\}>p$ for all $\tau\ge0$ whenever $s^2[-\ln(1-2p)/2]<\Gamma z^2$, where the second argument is the probability that the parity has switched an odd number of times at rate $\Gamma=1/T$. The maximum is a lower bound on the probability of the union of the two failure events, whatever their correlation. For Gaussian noise we use the Gaussian density of Mathlib and prove $Q(3.7)>10^{-4}$ from a bound on the Mills ratio (\lean{gaussTail_37_gt}). The certified quantiles, $z=2.635$ and $3.7$, are within $0.02$ of the sharp ones, $2.64$ and $3.72$, which are used only for the numbers stated as such.

The theorem \lean{readout_time_needed} gives Eq.~(2) for any such $Q$, so that for another noise law the same theorems hold with the value of $z_p$ of that law. For instance, a law with $z_p=1$ in place of the Gaussian $3.7$ at $p=10^{-4}$ would lower the bound on the readout time by a factor of 14 and the requirement of Eq.~(4) by $2.6$ units of $L/\xi$. For noise that is correlated in time, such as $1/f$ noise, the signal-to-noise ratio grows more slowly than $\sqrt\tau$ and the readout takes longer. The floor for any estimator of the full record (R24) holds for Gaussian noise only (C2), as discussed below.

\emph{Readout time at matched error.} For the comparison with the two-qubit gate at the same error of $0.41\%$, we prove $Q(2.635)>0.0041$, so that a Gaussian readout with this error has $s\sqrt\tau>2.635$, and Eq.~(2) then gives the times and ratios of R30 for any gate time $\tau_g\le42$\,ns. The ratios to a complete cycle of the surface code, which lasts $1108$\,ns including readout in Ref.~\citenum{Google2025}, are $3.4$ and $240$ and follow from these bounds by division.

\emph{Operations per lifetime.} For the number $N$ of measurements per lifetime of Eq.~(6), we prove $N<4$ and $3255$ at the error of the gate for the claimed tetron readout with the switching times of $14.5\,\mu$s and $12.4$\,ms claimed for its two loops (I13), the latter being the $N<3.3\times10^3$ of the main text. For the fastest dot readout with the lifetime of I2, we prove $N<1.3\times10^7$ (R31), whereas Eq.~(3) requires $N>242$. The number of gates per lifetime of a transmon is $T_1/\tau_g$, with $T_1$ the energy-relaxation time and $\tau_g$ the gate time. In the transmons of Ref.~\citenum{Bland2025} with junctions deposited in ultrahigh vacuum, the echo coherence time averages $1.2\,T_1$, so energy relaxation accounts for about $60\%$ of their decoherence rate and pure dephasing for the rest.

\emph{Positive control.} As a positive control, we apply Eq.~(3) to the transmon readout of Ref.~\citenum{Walter2017}, with $T_1=7.6\,\mu$s and a separation derived from its overlap error of $0.39\%$ at $56$\,ns, which is the sum over both states. Decay during the measurement can enter the switching rate $1/T$ as $1/T_1$, as $1/(2T_1)$, since only the excited state decays, or as $1/(4T_1)$, if a decay in the second half of the window also leaves the outcome correct. The three conventions give floors of $0.56$, $0.33$, and $0.19\%$ at $43$ to $57$\,ns, below the average assignment error of $0.79\%$ measured at $56$\,ns. In Lean, we prove that a readout with $s=6\,\mu\mathrm{s}^{-1/2}$, slower than the fastest dot readouts, and the lifetime of $0.4$\,s have an assignment error and a flip probability of at most $1\%$ each at $\tau=4\,\mu$s (\lean{readout_floor_positive_control}).

\emph{Any estimator.} For the telegraph model defined below, a forward filter assigns the final parity in the Bayes-optimal way. Table~\ref{tab:floors} compares, for the readouts considered, the floor of Eq.~(3), the minimum error of the filter, and two floors proved for any estimator: that of a continuous record at the largest window that obeys its condition (R24) and the stronger one of a sampled record (R41). The floor of Eq.~(3) is 3 to 6 times above the floor of R24, 1.6 to 3.1 times above that of R41, and 1.0 to 2.6 times above the minimum error of the filter, which is given in closed form below. The integration times at which the filter reaches the error of the gate differ by less than $2\%$ from those quoted in the main text. The floors for any estimator bound the probability of a wrong or erased outcome, i.e., the probability that a measurement fails and not that of an undetected error.

\begin{table}[h]
\caption{Lowest error of a parity measurement over all integration times, with the lifetime of I2 unless stated: floor of Eq.~(3), floor for any estimator of a continuous record (R24; proved as stated for the first two rows, a numerical evaluation of the proved expression for the others), floor for any estimator of a sampled record (R41; numerical evaluations of the proved expression for fine sampling), and minimum error of the Bayes-optimal forward filter, Eq.~\eqref{eq:pstarSI}.}
\label{tab:floors}
\begin{ruledtabular}
\begin{tabular}{lcccc}
Readout & Eq.~(3) & Any estimator (R24) & Sampled record (R41) & Bayes-optimal filter \\ \hline
Kitaev chain, $s=0.16\,\mu$s$^{-1/2}$ & $9.4\times10^{-4}$ & $1.9\times10^{-4}$ & $3.9\times10^{-4}$ & $5.0\times10^{-4}$ \\
Claimed tetron, $s=1.35\,\mu$s$^{-1/2}$, $T=14.5\,\mu$s & $7.4\times10^{-2}$ & $2.5\times10^{-2}$ & $4.6\times10^{-2}$ & $7.2\times10^{-2}$ \\
Claimed tetron, $s=1.35\,\mu$s$^{-1/2}$ & $2.3\times10^{-5}$ & $4.0\times10^{-6}$ & $8.2\times10^{-6}$ & $1.0\times10^{-5}$ \\
Dot, $s=4.1\,\mu$s$^{-1/2}$ & $3.0\times10^{-6}$ & $5.1\times10^{-7}$ & $1.0\times10^{-6}$ & $1.3\times10^{-6}$ \\
Dot, $s=6.9\,\mu$s$^{-1/2}$ & $1.2\times10^{-6}$ & $1.9\times10^{-7}$ & $3.9\times10^{-7}$ & $4.7\times10^{-7}$ \\
Dot, $s=15\,\mu$s$^{-1/2}$ & $2.8\times10^{-7}$ & $4.5\times10^{-8}$ & $9.1\times10^{-8}$ & $1.1\times10^{-7}$ \\
\end{tabular}
\end{ruledtabular}
\end{table}

\emph{Optimal estimator.} For a parity that switches at the rate $1/T$ and is recorded in white Gaussian noise (C2, C3), the forward filter of the telegraph model is the Wonham filter~\cite{Wonham1965}. In units of $u=s^2t$, its log-likelihood ratio $\ell$ for the two parities obeys $d\ell=-(2/M)\sinh\ell\,du+2\,dY_u$, where $Y$ is the record, and its stationary density is proportional to $\cosh^2(\ell/2)\exp[-(\cosh\ell)/M]$. An erased outcome never lowers the probability that a measurement fails and a longer record never raises it. The smallest probability with which any estimator assigns the final parity wrongly or erases the outcome, over all integration times, is therefore the stationary average of $1/(1+\e^{\lvert\ell\rvert})$,
\begin{equation}
P^*(M)=\frac12-\frac{M\e^{-1/M}}{2[K_0(1/M)+K_1(1/M)]}\simeq\frac{\ln(2M)+1-\gamma}{2M},
\label{eq:pstarSI}
\end{equation}
where $K_0$ and $K_1$ are modified Bessel functions, $\gamma$ is the Euler constant, and the second form holds for $M\gg1$. The leading term, $\ln M/(2M)$, is the known asymptotic error of the optimal filter~\cite{Khasminskii1996}.

A direct integration of the stationary density reproduces the closed form, and a simulation of the sampled filter with $2\times10^5$ records agrees with it within $2\%$ for $M=26$, $200$, and $970$ [numerical]. The closed form follows from filtering theory and is not formalised. It gives $7.2\%$ for the loop that bridges the two wires of the purported tetron, with the values claimed for it, and $5.0\times10^{-4}$ for the Kitaev-chain readout with the lifetime of I2. The error of the gate requires $M\approx970$ and an error of $10^{-4}$ requires $M\approx6.1\times10^4$, compared with $M>1686$ and $M>1.368\times10^5$ for the criterion of Eq.~(3), which is therefore not a bound on the optimal error and is $1.0$ to $2.6$ times above it for our readouts.

In Lean, we prove a floor for every estimator of a sampled record without the premise A20 (R41). A genie reveals the record before the last $m$ samples and the time of the last flip, which reduces the problem to tests between pairs of Gaussian records. The law of their log-likelihood ratio is proved (\lean{llr_law}) and is not a premise as in A20. For a parity that flips with probability $q$ before each of $m$ samples and is recorded as $\pm a$ in Gaussian noise of unit variance, the probability of a wrong or erased outcome is at least $q(1-q)^{m-1}\sum_{v=1}^{m}Q[(2a^2v-K)/(2\lvert a\rvert\sqrt v)]$, with $K=\ln[(1-q)/(mq)]$ (\lean{final_parity_floor_exact}), with a Chernoff form (\lean{final_parity_floor}). With $q=\Delta t/T$ and $a=s\sqrt{\Delta t}$ for a sampling interval $\Delta t$, the sum evaluates to $4.41\%$ and $4.62\%$ for the claimed tetron loop at $\Delta t=100$ and $10$\,ns and tends to $4.64\%$ for fine sampling [numerical]. For fine sampling, the floor is $62$ to $85\%$ of $P^*$ for $M$ between 10 and $10^8$ (Table~\ref{tab:floors}) and approaches $(\ln M-\ln\ln M+1)/(2M)$ for $M\gg1$. These values are numerical evaluations of the proved expression. The floor holds at every integration time, since an estimator that uses only part of the record is also an estimator of the whole record. In the sampled model the parity flips only between samples, so that a statement about a continuous record requires the limit of fine sampling, which we do not formalise.

\emph{Any estimator (theorems).} We model the parity as a symmetric telegraph process with switching time $T$ and a uniformly distributed initial value, observed in white Gaussian noise. The estimator is any measurable map from the whole record to $\{+1,-1,\text{erase}\}$, with probabilities $P_{\rm wrong}$ and $P_{\rm erase}$ of a wrong and an erased outcome. Comparing records with and without a switch in the last $\delta$ of the window gives $P_{\rm wrong}+P_{\rm erase}\ge(\delta/T)\e^{-\delta/T}/2$ for $\delta\le\tau$ whenever $2s^2\delta\le\ln(T/\delta)$ (\lean{joint_floor}, \lean{floor_weighted}). Comparing the two parities without a switch gives $P_{\rm wrong}+P_{\rm erase}\ge\e^{-\tau/T}Q(s\sqrt\tau)$ at every $\tau$ (\lean{floor_short}). Both rest on the Bayes error of a test between two Gaussian distributions~\cite{NeymanPearson1933}, which enters as a named premise (A20) and which we check by quadrature to seven digits. The reduction of the full record to these two distributions, by the Cameron--Martin theorem, is part of this premise and is not formalised in Lean. In terms of $M$, for any $M>1$ and a record of duration at least $\ln M/(4s^2)$, the probability of a wrong or erased outcome is at least $[\ln M/(8M)]\,\e^{-\ln M/(4M)}$ (\lean{any_estimator_floor_log}), so the probability of a failed measurement cannot fall faster than $\ln M/M$. With the sharp Gaussian quantile and the parity lifetime of $0.4$\,s, the floor of R24 implies that no estimator reaches the error of the gate, counting erasures as failures, more than $0.1\%$ sooner than the times of R30.

The floors of R24 and R41 hold for Gaussian noise (C2), which has the smallest Fisher information for a shift at fixed variance~\cite{Stam1959}. This does not, however, order the errors of tests between finitely shifted records, so that for other noise laws of the same variance the floors can be lower or higher. For instance, for a single sample, uniform noise gives a larger error than Gaussian noise of the same variance for shifts below about three standard deviations.

\emph{Highly optimistic case.} The highly optimistic case of the main text combines the fastest dot readout that we found, $s=15\,\mu\mathrm{s}^{-1/2}$~\cite{deJong2021}, reached at optimised drive on a double quantum dot that hosts no Majorana zero modes, with the lifetime of $0.4$\,s of an Al island at zero field~\cite{Mannila2022}. This lifetime is about 30 times longer than the $12.4$\,ms claimed for the purported tetron of Ref.~\citenum{Tetron2025}. Then $M\approx9\times10^7$ and the floor of Eq.~(3), evaluated numerically, is near $3\times10^{-7}$. This case needs a readout with $s^2$ more than 100 times larger than that claimed for the purported tetron and a parity lifetime that, in islands combining a semiconductor with Al, has reached about $0.1$\,s at zero field in the works that we found and falls exponentially with the magnetic field~\cite{Erlandsson2023}.

\section{Calibration, noise within one operation, and the charging term}
\label{sec:protected}

\emph{Echo and noise.} We compute the variance of the change of the phase $\varphi$ of the oscillating splitting $E=E_M\cos\varphi$ (A11), with amplitude $E_M$, between the two halves of an echo lasting one readout time $\tau$, for noise spectra $S(f)\propto f^{-\beta}$ at frequency $f$. For the offset charge $n_g$ of an island, in units of $2e$, with $\varphi=\pi n_g$, we take the spectra measured for charge noise in superconducting islands~\cite{Christensen2019,Tennant2022}. For the wire, with $\varphi=k_FL$ and $\delta\varphi=L\,\delta\mu/\alpha_R$, where $\delta\mu$ is the change of the chemical potential, $L=5$--$10\,\mu$m, and $\alpha_R=10$--$30$\,meV\,nm the spin--orbit coefficient, we take the spectra measured for chemical-potential noise in quantum dots~\cite{PaqueletWuetz2023,Jekat2020}. The offset charge of an island is then echoed out almost completely, whereas chemical-potential noise in the wire leaves a residual that keeps the requirement between $L/\xi\approx5$ and $11.8$. The lower value requires the most favourable noise spectrum that we considered, operation at a sweet spot, and recalibration every second. This numerical estimate uses the relation $\delta\varphi=L\,\delta\mu/\alpha_R$, which holds only when the spin--orbit energy exceeds the Zeeman energy. Otherwise, the susceptibility is $L/\hbar v$ with $\hbar v>\alpha_R$ (R43), the phase noise is smaller, and the lower value falls further. The estimate enters no theorem and no statement of the main text. We found no independent noise data for hybrid wires with the dielectrics of the proposed devices.

\emph{Drift, recalibration, and scaling (theorems).} Calibration replaces part of the protection by active stabilisation. For a Gaussian drift of the phase with variance $v$, the mean-square splitting is at least $E_M^2(1-\e^{-2v})/2$ at every operating point (R26), so that holding it below $\varepsilon^2$, with $2\varepsilon\le E_M$, requires $v\le2(\varepsilon/E_M)^2$ (\lean{variance_le_of_mean_sq}). If a calibration misses $1\%$ of the splitting, we prove that the wire still needs $L/\xi>6.8$ at the fastest dot readout (R26). If the variance is at least $Dt$ a time $t$ after the last calibration (A24), as for drift with the $1/f^2$ spectrum measured for the gate voltages of an array of ten quantum dots~\cite{Rao2025}, the interval between calibrations obeys
\begin{equation}
T_{\rm cal}\le\frac{2}{D}\left(\frac{\varepsilon}{c\Delta}\right)^{\!2}\e^{2L/\xi}
\label{eq:tcal}
\end{equation}
on the envelope (\lean{calibration_interval_diffusive_envelope}). Each unit of $L/\xi$ given up shortens this bound by $\e^2>7$ (\lean{interval_bound_scaling}, \lean{exp_two_gt_seven}). For a chemical potential that moves by at least $rt$, the tolerance of R25 gives $T_{\rm cal}\le(\pi/2)(\varepsilon/c\Delta)\e^{L/\xi}(\hbar v/L)/r$, with $\hbar v$ bounded in R43 (\lean{calibration_interval_linear_envelope}). A processor of $N$ such elements needs at least $N/T_{\rm cal}$ calibrations per unit time (\lean{calibration_rate_total}), e.g., $2\times10^6$ per second for the two wires of each of a million tetrons at the recalibration every second of the numerical estimate above. These bounds state only what parallel calibration, shared controls, or autonomous feedback~\cite{Rao2025} must provide and do not exclude such schemes.

As an example with claimed values, we take the splitting of at least $0.1\,\mu$eV estimated in Ref.~\citenum{Tetron2025}, with $L\ge3\,\mu$m and the susceptibility of the phase proved for the Rashba wire, $L/\hbar v$ with $\hbar v\le167.7$\,meV\,nm (R43, I18). Holding this splitting at a zero to within the $214$\,peV allowed at the fastest dot readout requires a chemical potential stable to within $0.19\,\mu$eV (\lean{stability_mu_velocity}, \lean{stability_mu_dispersion}). The tolerance follows for two Fermi points of the dispersion, without assuming a linear relation between the phase and the chemical potential (R33). It is proved for a limit of $214$\,peV, the value of the limit at the sharp quantile, and is $0.189\,\mu$eV for an amplitude of $0.1\,\mu$eV. At the $217$\,peV of the certified quantile (R35), the same expression gives $0.191\,\mu$eV. The bound on the Zeeman energy of I18 corresponds to $g=15$ at $4$\,T or $g=27$ at $2.2$\,T. For a wire in which the spin--orbit energy dominates the Zeeman energy, $\hbar v=\alpha_R\le15$\,meV\,nm and the value is $17$\,neV (\lean{stability_mu_instance}). For the inputs of I18, such a small $\hbar v$ is otherwise reached only close to the bottom of the band.

Ref.~\citenum{Tetron2025} reports a drift of about $100\,\mu$V in the plunger voltages of its wires between measurements taken up to five days apart, but not the lever arm that converts this voltage into a chemical potential. Away from the point to which the plunger voltages are tuned, it reports switching times of $2$ to $5\,\mu$s, compared with $14.5\,\mu$s at that point.

\emph{Noise within one operation (R42): derivation.} A calibration corrects only what can be predicted from records taken outside an operation. We write the phase of the oscillating splitting $E_M\cos\varphi$ as $\varphi(t)=\varphi_0+\eta(t)$, where the operating point $\varphi_0$ is held during an operation of duration $\tau$ and $\eta$ is a sum of independent Gaussian fluctuators with exponentially decaying correlations and the spectrum $A_\varphi^2/f$ (A31). Fluctuators slower than $0.1/\tau$ are counted in $\varphi_0$ and treated as known exactly. Every correction is a function of records taken outside the operation, so its mean-square error is at least the expected conditional variance of the rotation $\Theta$, i.e., the variance of $\Theta$ conditioned on the complete history of the noise outside the operation, averaged over this history. For such fluctuators, the history enters only through their values at the two ends of the operation. With the covariance $C(t,t')$ of $\eta$, the covariance $K(t,t')$ of $\eta$ given these values, and $M=C-K$, the expected conditional variance is
\begin{multline}
\frac{E_M^2}{\hbar^2}\,\e^{-C_0}\!\int_0^\tau\!\!\int_0^\tau\!\big[\sin^2\!\varphi_0\,(\sinh C-\sinh M)\\
+\cos^2\!\varphi_0\,(\cosh C-\cosh M)\big]\,\mathrm{d}t\,\mathrm{d}t',
\label{eq:condvar}
\end{multline}
where $C_0=C(t,t)$.

Since $K$ and $M$ are nonnegative, the two differences are at least $K$ and $K^2/2$, respectively, which gives Eq.~(5) with $\kappa_1A_\varphi^2\tau^2=\iint K\,\mathrm{d}t\,\mathrm{d}t'$ and the Cauchy--Schwarz inequality for $\iint K^2$. For one fluctuator of unit variance and rate $\lambda$, $\iint K=\tau^2[2y-4\tanh(y/2)]/y^2$ with $y=\lambda\tau$, where the integral enters Lean as a definition for which we prove this closed form (\lean{bridgeVar_eq_tanh}), and the integral over the rates of a $1/f$ spectrum gives $\kappa_1=0.85$, whatever the low-frequency cutoff, if the spectrum extends to rates far above $1/\tau$. For a spectrum that stops at $10$\,MHz or $1$\,MHz, $\kappa_1$ is $0.47$ and $0.06$ at the fastest dot readout.

In Lean, we prove the bound of Eq.~(5) for an operation sampled at $n$ times and a fixed operating point (\lean{fast_noise_floor_sampled}). The noise at each sample is a function of the record plus a Gaussian remainder that is independent of the record, with the covariances $M$ and $K$, respectively, which is the decomposition into the conditional mean and its remainder described above (A32). For every square-integrable estimator of the rotation from the record, the mean-square error is then at least the right-hand side of Eq.~(5) with $W=\e^{-C_0}$ and with $\kappa_1A_\varphi^2$ replaced by the average of $K$ over the pairs of samples. The proof uses that the remainder is uncorrelated with every function of the record, the Gaussian moments that lead to Eq.~\eqref{eq:condvar}, and the two inequalities above, and it holds for every $n$. The limit of continuous time, in which the average of $K$ becomes $\iint K/\tau^2$, is not formalised, and neither is an operating point chosen from the earlier record, for which we use the weight $W=\e^{-2C_0}$ that a numerical test by the agent that derived the bound supports.

We also checked the bound at fixed operating points against a numerical evaluation of Eq.~\eqref{eq:condvar}, itself confirmed by Monte Carlo sampling at $A_\varphi^2=0.012$ and $0.2$. At a zero, the bound agrees with Eq.~\eqref{eq:condvar} within $1\%$ for $A_\varphi^2\le0.04$. At a maximum, Eq.~\eqref{eq:condvar} exceeds the bound with the integral of $K^2$ by a factor of about $4$.

\emph{Second length threshold.} With the envelope $E_M\ge c\Delta\,\e^{-L/\xi}$, the tolerance $\theta$ on the rotation, and the readout time $\tau$, the bound of Eq.~(5) gives the second length threshold
\begin{equation}
\frac{L}{\xi}\ge\ln\frac{c\Delta\,\tau}{\hbar\theta}+\frac12\ln\!\left(W\kappa_1A_\varphi^2\right)
\label{eq:second}
\end{equation}
at a zero of the splitting and the same expression with $W\kappa_2A_\varphi^4/2$ in the second logarithm at a maximum, where $\kappa_2\tau^2A_\varphi^4$ is the integral of the square of the conditional covariance, with $\kappa_2\approx1.6\ge\kappa_1^2$. The first term is the length threshold without calibration, $11.8$ at the fastest dot readout. Table~\ref{tab:fastnoise} evaluates the second threshold with $\kappa_1=0.85$, the integral of $K^2$ in place of its Cauchy--Schwarz bound at a maximum, $W=\e^{-2C_0}$, fluctuators with rates between $0.1/\tau$ and $10^3/\tau$, and $A_\varphi=(L/\hbar v)A_\mu$ with the smallest susceptibility of R43, $L/\hbar v=0.0178\,\mu$eV$^{-1}$. For a susceptibility of $0.082\,\mu$eV$^{-1}$, as for example for a wire at zero chemical potential with a Zeeman energy of $0.3$\,meV, an effective mass of $0.028\,m_e$, and a spin--orbit coefficient of $15$\,meV\,nm, the entries rise by up to $1.5$ at a zero and $3.0$ at a maximum.

The amplitude $A_\mu$ of the noise on the chemical potential of the wire has not been measured. As a premise (A30), we take the amplitude of the charge noise on gate-defined quantum dots times a transfer factor $\eta$ in power. For the dots of a purported Majorana device, $\sqrt{S_0}=0.96$ to $1.8\,\mu$eV is claimed~\cite{Aghaee2025}, i.e., $A_\mu=0.54$ to $1.02\,\mu$eV for a spectrum $S_0/\omega$ defined at positive and negative frequencies, which is the convention that the equations of that work imply without stating it. Independently, $0.59$ to $1.87\,\mu$eV$/\sqrt{\mathrm{Hz}}$ at $1$\,Hz was measured on nine Si/SiGe dots, with device averages of $0.84$ to $1.77$~\cite{Connors2019}. The gate-referred transfer factor is the square of the ratio of the lever arms, $85$\,meV/V simulated for the plunger gate of the wire of an earlier device~\cite{Aghaee2023} ($78$ to $85$\,meV/V over the designs) and $0.45$\,eV/V for a dot~\cite{Aghaee2025} ($0.45$ to $0.48$), and the last rows assume in addition that the noise is independent between patches $0.2\,\mu$m long along a wire of $3\,\mu$m. At the readout rate claimed in Ref.~\citenum{Tetron2025}, every entry rises by $4.8$.

The Lean instances use the weaker constant $\kappa_1>0.2463$ and the weight $W\ge0.6$ and are therefore lower by up to $1.0$ at a zero, before $L/\xi$ is rounded down to an integer. With the bound proved for a sampled operation and a fixed operating point, where $W=\e^{-C_0}$, they hold for $C_0\le0.4$, i.e., $A_\varphi^2\le0.043$, and with the weight $\e^{-2C_0}$ as a hypothesis only for $A_\varphi^2\le0.028$, where $W\ge0.6$. The bound at a maximum drops a term in which the fast noise restores the first-order sensitivity, so that the true requirement there is higher by about $0.7$. The amplitudes are measured near $1$\,Hz, whereas the bound uses the noise at rates between $0.1/\tau$ and $10^3/\tau$, so the extension of the $1/f$ spectrum to $10$\,MHz and above is a premise (A31) that has not been tested for these devices, although Ref.~\citenum{Aghaee2025} itself extrapolates its $1/f$ noise to about $1$\,GHz. Noise that is not Gaussian, such as a few strong two-level fluctuators, is not covered.

\begin{table}[h]
\caption{Second length threshold $L/\xi$ at the fastest dot readout, below which no correction at a fixed operating point reaches the tolerance $\theta=2\sqrt p$ at $p=10^{-4}$ [numerical evaluation of the bound of Eq.~(5); $11.8$ without calibration].}\label{tab:fastnoise}
\begin{tabular}{llcc}
\hline\hline
Transfer of the dot noise to the wire & $A_\mu$ of the dot ($\mu$eV) & At a zero & At a maximum \\ \hline
$\eta=1$ & $0.54$ to $1.02$ (claimed) & $7.1$ to $7.8$ & $2.5$ to $3.7$ \\
$\eta=1$ & $0.84$ to $1.77$ (Si/SiGe) & $7.6$ to $8.3$ & $3.3$ to $4.8$ \\
Ratio of the lever arms, $\eta=0.036$ & $0.54$ to $1.02$ (claimed) & $5.5$ to $6.1$ & none to $0.4$ \\
Ratio of the lever arms, $\eta=0.036$ & $0.84$ to $1.77$ (Si/SiGe) & $5.9$ to $6.6$ & $0.0$ to $1.5$ \\
Lever arms and patches, $\eta=0.0024$ & $0.54$ to $1.02$ (claimed) & $4.1$ to $4.7$ & none \\
Lever arms and patches, $\eta=0.0024$ & $0.84$ to $1.77$ (Si/SiGe) & $4.5$ to $5.3$ & none \\
\hline\hline
\end{tabular}
\end{table}

Relative to the length threshold without calibration, a correction at a zero of the splitting therefore stands in numerically for about $3.5$ to $5$ units of $L/\xi$ for a transfer factor of one and for $5$ to $6.5$ units for the ratio of the lever arms. If the noise in addition averages along the wire, it stands in for up to $8$ units. The susceptibility and the transfer factor are therefore the decisive inputs. The noise within one operation is the stronger limit on calibration, since a slow drift can be tracked at the cost of R33.

\emph{Lean instances (R42).} In Lean, we prove $\kappa_1>0.2463$ for a spectrum that extends to $32/\tau$ (\lean{onef_floor}, \lean{kappa_formal_value}) and the step from Eq.~(5) to a requirement on $L/\xi$ (\lean{fast_noise_threshold}, \lean{fast_noise_threshold_zero}). We also prove instances for a susceptibility of at least $0.2\,\mu$eV$^{-1}$, both with Eq.~(5) as a hypothesis (\lean{fastest_dot_zero}, \lean{fastest_dot_any_point}, \lean{fastest_dot_zero_gate_referred}) and with the bound proved for the sampled operation (\lean{fastest_dot_zero_sampled}, \lean{fastest_dot_any_point_sampled}, \lean{fastest_dot_zero_gate_referred_sampled}). For the fluctuators of A31, the covariance of one fluctuator of unit variance and rate $\lambda$, given its values at the two ends of the operation, is $2\sinh(\lambda t)\sinh[\lambda(\tau-t')]/\sinh(\lambda\tau)$ for $t\le t'$. With this covariance at the midpoints of $n$ equal intervals, we prove that the average of $K$ over the pairs of samples is at least $0.2463A_\varphi^2$ for every $n$ (\lean{bridgeKer_avg_ge}, \lean{kappa_sampled_ge}). The instances therefore need neither Eq.~(5) nor the value of $\kappa_1$ as a hypothesis (\lean{fastest_dot_zero_ou}, \lean{fastest_dot_any_point_ou}, \lean{fastest_dot_zero_gate_referred_ou}).

The instances of the main text use the susceptibility of R43 (\lean{fastest_dot_zero_chi}, \lean{fastest_dot_zero_gate_referred_chi}). It follows from the dispersion of the lower band of the Rashba wire, $\hbar^2k_F^2/2m^*-\mu-(V_Z^2+\alpha^2k_F^2)^{1/2}=0$, where $V_Z$ is the Zeeman energy (A33). For two such Fermi points, we prove $\lvert\delta\mu\rvert\le\hbar v\lvert\delta k_F\rvert$ whenever $\hbar^2k_F/m^*\le\hbar v$ at both points and $\alpha\le\hbar v$, and $\hbar^2k_F/m^*\le\alpha+(\alpha^2+4\hbar^2V_Z/m^*)^{1/2}$ for $\mu\le V_Z$, as in the topological phase (R43; \lean{mu_step}, \lean{phase_step}, \lean{velocity_le}). The Methods give the resulting bound on $\hbar v$ with its inputs. At the fastest dot readout and this susceptibility, the proved floor at an arbitrary operating point does not exceed the tolerance for any $L/\xi\ge1$, so that we state no such instance. The simpler relation $\delta\varphi=L\,\delta\mu/\alpha$ holds only when the spin--orbit energy $m^*\alpha^2/2\hbar^2$ exceeds the Zeeman energy, which is not the case for these parameters. The instances named above without this susceptibility assume $L/\alpha\ge0.2\,\mu$eV$^{-1}$ and give $L/\xi\le8$ at a zero, $5$ at any fixed operating point, and $6$ for the ratio of the lever arms. At the readout rate claimed in Ref.~\citenum{Tetron2025}, the bounds for a transfer factor of one are $L/\xi\le11$ at a zero and $L/\xi\le5$ at any fixed operating point (\lean{claimed_readout_zero_chi}, \lean{claimed_readout_any_point_chi}), and $13$ and $10$ for a susceptibility of at least $0.2\,\mu$eV$^{-1}$ (\lean{claimed_readout_zero}, \lean{claimed_readout_any_point}, \lean{claimed_readout_zero_ou}, \lean{claimed_readout_any_point_ou}).

The instances take $A_\mu\ge0.54\,\mu$eV, the smallest of the amplitudes above, or $0.087\,\mu$eV for the smallest ratio of the lever arms. The condition $C_0\le0.4$, for which $W\ge0.6$, holds for rates between $0.1/\tau$ and $10^3/\tau$ if $A_\varphi^2\le0.043$, which the amplitudes of I17 satisfy for susceptibilities up to $0.1\,\mu$eV$^{-1}$. For stronger noise, only the numerical evaluation applies. If the claimed amplitude is smaller by a factor of $\sqrt2$, as for a one-sided reading of the spectrum of Ref.~\citenum{Aghaee2025}, only the instance for the ratio of the lever arms remains valid as stated among those with the susceptibility of R43. The same inequalities then hold for $L/\xi$ smaller by one unit, a step that we have not formalised.

\emph{Scope of the bound.} The scope of the bound of Eq.~(5) is limited in two respects. For a qubit of two wires, the bound applies to the splitting of each wire. If the noise on the two wires is independent, the unpredictable parts add, a step that we have not formalised, whereas noise common to both wires can cancel in the parity sector set by the difference of the couplings, a case that the bound does not cover. In addition, as for the length threshold, the tolerance is a criterion on the root-mean-square rotation (C1). A rotation within the tolerance is sufficient for a Pauli error below the error budget (R26), so that a rotation beyond it means that this sufficient condition fails and is not by itself a lower bound on the error probability.

\emph{Readout dots.} The quantum dots that read out the qubit are conventional devices, which topology does not protect at any $L/\xi$. The dispersive signal of a dot is the quantum capacitance, i.e., the curvature of the lower level of an anticrossing with detuning $\delta$ and tunnel coupling $t$, which falls as $[1+(\delta/2t)^2]^{-3/2}$ (\lean{hasDerivAt_Eminus'}, \lean{curv_ratio}). For a readout rate proportional to it at fixed noise (A25), keeping half of $s^2$ requires $\lvert\delta\rvert\le1.02\,t$ (\lean{detuning_window}), where the couplings of the dots to the zero modes estimated in Ref.~\citenum{Tetron2025} are about $2$ to $9\,\mu$eV.

\emph{The charging term.} On a tetron, the energy of the relative charge of the two wires, which are joined by a superconducting backbone, splits the two parity states by the charge dispersion of the Josephson link between them~\cite{vanHeck2012,Karzig2017}, $2U|\cos(\pi q/e)|$, with
\begin{equation}
U=16\left(\frac{E_{C0}E_J^3}{2\pi^2}\right)^{1/4}\e^{-\sqrt{8E_J/E_{C0}}},
\label{eq:charging}
\end{equation}
where $E_{C0}$ is the relative charging energy of the two wires, $E_J$ the Josephson energy of the link, and $q$ their relative induced charge. At $q=0$, the splitting $2U$ equals the charge dispersion of the ground level of a transmon~\cite{Koch2007,Schreier2008} with the same $E_J$ and $E_{C0}$. Eq.~\eqref{eq:charging} is a premise (A17). We define the threshold $X$ as the ratio $E_J/E_{C0}$ at which the charging part alone, $2U$, uses up the whole budget for the splitting. If the two parts of the splitting do not cancel, no wire length meets the budget below $X$ at $q=0$ without an echo (R22). With the island charging energy of $160\,\mu$eV of Ref.~\citenum{Karzig2017} as a stand-in for $E_{C0}$, which has not been reported for any purported Majorana device, $X\approx46$ at the fastest dot readout, a ratio comparable to those at which transmons operate~\cite{Koch2007}.

At the fastest dot readout, the threshold $X$ ranges from $36$ to $58$ for $E_{C0}$ from $22\,\mu$eV to $1.6$\,meV, the range measured in InAs--Al islands~\cite{Albrecht2016}, and we prove $45.6\leq X\leq47$ for a budget of $214$\,peV, taken as a hypothesis, and $E_{C0}\geq160\,\mu$eV (\lean{X_160_214_bounds}). The threshold is defined at the worst-case gate charge $q=0$, where the splitting $2U\lvert\cos(\pi q/e)\rvert$ is largest, and is unique, since $2U=E_{C0}\,g(E_J/E_{C0})$ with $g$ strictly decreasing (\lean{twoU_eq_g}, \lean{g_strictAntiOn}, \lean{below_X_fails}, \lean{above_X_ok}). If the total splitting is at least each of its two parts, or is their sum (A19), the budget $\varepsilon$ for the splitting is met only if both $L/\xi\geq\ln(c\Delta/\varepsilon)$ and $E_J/E_{C0}\geq X$ (\lean{joint_requirement_max}, \lean{joint_requirement_sum}).

The charging term vanishes at $q=e/2$, but its slope with respect to $q$ is largest there, so charge noise dephases the qubit (R23). We take the quasistatic $1/f$ form of Ref.~\citenum{Koch2007}, $T_\varphi=\hbar/(DA\sqrt\Lambda)$, with the slope $D\leq2\pi U$ of the splitting with respect to $q/e$, the noise amplitude $A$ of $q$, and a logarithmic factor $\Lambda$ of order 1 to 8 (A18). We prove that $T_\varphi\sqrt\Lambda$ is between $2.22$ and $2.23$\,ms at $E_{C0}=160\,\mu$eV, $A=10^{-3}\,e$, and $E_J/E_{C0}=50$ (\lean{dephasing_bound}, \lean{dephasing_instances_worst}). Charge noise of $10^{-4}$ to $10^{-3}\,e$, as measured in superconducting charge devices~\cite{Koch2007}, would therefore dephase such a qubit, with this assumed charging energy and $E_J/E_{C0}=50$, in about $0.8$ to $22$\,ms, a range that overlaps the lifetimes above a millisecond of the longest-lived transmons that we found~\cite{Bland2025}. An echo cancels only the static part of the term. We found no report of the charge noise of the island of a proposed Majorana device.

\emph{Status of the model premises.} The class-D criterion is theoretically exact for a single channel with weak short-range disorder, i.e., with a coherence length and a mean free path much longer than the Fermi wavelength~\cite{Brouwer2011}. It has not been tested experimentally, since no topological phase has been established. The limit on the splitting, $E\le\hbar\theta s^2/z_p^2$, uses no model of the wire (R35, \lean{splitting_budget}). Only its conversion into a length uses the exponential envelope, which we prove only for the uniform Kitaev chain (R27, R36, below). For a semiconductor wire, both the envelope and the prefactor $c=1$ are assumptions (A9), although the Majorana wave functions of a Rashba wire are known analytically and decay exponentially from the ends of the wire~\cite{Klinovaja2012}. The envelope is not a pointwise bound, since the splitting can vanish, for the chain only at chemical potentials in the oscillating range defined below (\lean{zero_modes_located}), a case that the analysis of zeros, sweet spots, calibration, and echoes covers (R10, R25, R26). A prefactor $c<1$ would lower the requirement only by $\ln(1/c)$, so that $L/\xi\le5$ at the fastest dot readout would need $c<1.7\times10^{-3}$ (\lean{small_c_needed}). At the error of the gate, the length threshold is $L/\xi>9.3$, a value that is not a separate theorem and follows from Eq.~(4) with $p=0.0041$, the certified quantile $z=2.635$, $\theta=2\sqrt p$, and otherwise the same inputs.

\emph{Randomised compiling.} For a single-qubit $Z$ rotation twirled over the four Pauli operators, randomised compiling turns a rotation by $\theta$ into a Pauli error of probability $\sin^2(\theta/2)$, between $\theta^2/\pi^2$ and $\theta^2/4$ for $0\le\theta\le\pi$ (\lean{pauli_twirl_rz}, \lean{twirl_error_ge}). With the generous criterion $\theta=2\sqrt p$, the error that it leaves is at most $p$ (\lean{generous_is_twirl}). The lower bound $\theta^2/\pi^2$ limits the gain in $L/\xi$ to $\ln(\pi/2)$.

\emph{Uniform Kitaev chain.} At zero chemical potential, the smallest singular value of the Majorana matrix obeys $h(1-\rho)\rho^{N/2}\le\varepsilon_0\le h\rho^{N/2}$, with $h$ and $\rho h$ the larger and smaller of $|\Delta_{\rm p}\pm t|$ and $N$ the number of sites, taken even. With the bulk gap of the chain, $h-\rho h$, as the gap $\Delta$ of Eq.~(4), this lower bound has $c=1$ (R27, \lean{splitting_exp_form}). For any number of sites and any chemical potential $\mu$ in the range in which the splitting oscillates, $\mu^2<4(t^2-\Delta_{\rm p}^2)$, we prove for $0<\Delta_{\rm p}<t$ that (R36)
\begin{equation}
2\Delta_{\rm p}\sin\theta\,\rho^{N/2}\lvert\sin[(N+1)\theta]\rvert\le\varepsilon_0\le\frac{(t+\Delta_{\rm p})\,\rho^{N/2}\lvert\sin[(N+1)\theta]\rvert}{\sin\theta},
\end{equation}
where $\rho=(t-\Delta_{\rm p})/(t+\Delta_{\rm p})$ and $\sin^2\theta=1-\mu^2/[4(t^2-\Delta_{\rm p}^2)]$ (\lean{eps0_lower_mu}, \lean{eps0_upper_closed}). The splitting therefore vanishes only where $\sin[(N+1)\theta]$ does, and the envelope $\rho^{N/2}$ has the same decay length at every such $\mu$. The prefactor of the lower bound, $2\Delta_{\rm p}\sin\theta$, is the bulk gap of the chain for $\lvert\mu\rvert\le2(t^2-\Delta_{\rm p}^2)/t$, an identification that is not formalised. Of any two consecutive numbers of sites, we prove that at least one has $\varepsilon_0\ge\Delta_{\rm p}\sin^2\theta\,\rho^{(N+1)/2}$, so that the maxima of the oscillations follow the envelope (R36, \lean{envelope_two_lengths}). The range $4(t^2-\Delta_{\rm p}^2)\le\mu^2<4t^2$, in which the splitting does not oscillate, is not covered.

\section{Mobility requirements, measured mobilities, and lead}
\label{sec:materials}

\emph{Mobility bounds.} In one dimension, only backscattering relaxes momentum, so the transport time $\tau_{\rm tr}$ that a mobility measures is half the backscattering time. With the backscattering rate of a spin-independent potential multiplied by the spin overlap $c$ of the two Fermi points (A23), the class-D criterion and the Drude relation $\mu m^*=e\tau_{\rm tr}$ give Eq.~(7), as derived in Sec.~\ref{sec:outside} (R32). Without spin--orbit coupling, $c=1$ and a wire with the reference mobility requires $\Delta_{\rm top}>0.2$\,meV, whatever the superconductor (R13, R18). All three gap ceilings and the topological gaps of up to about $70\,\mu$eV claimed for InAs--Pb~\cite{InAsPb2026} are below this value (see below and Sec.~\ref{sec:claims}). The gap ceiling of Eq.~(8) is proved in the single-band model and used only as an upper bound, since the induced gap cannot exceed the gap of the parent superconductor. Together, Eqs.~(7) and (8) bound the mobility that a topological wire needs in terms of quantities that are measured without a topological device. Reaching the length threshold of Eq.~(4) in a wire of given length requires a larger ratio $l/\xi=2\Delta_{\rm top}\tau_{\rm tr}/\hbar$ of the mean free path to the coherence length, which we take from our disorder simulations without spin--orbit coupling (Sec.~\ref{sec:yield}), and then
\begin{equation}
\mu\geq\left(\frac{l}{\xi}\right)_{\!\rm req}\frac{e\hbar}{2m^*\Delta_{\rm top}}.
\label{eq:mobprot}
\end{equation}
We take $m^*\le0.028\,m_e$, with $m_e$ the free-electron mass, as measured in the wafers we compare with~\cite{Suto2022}.

\emph{Requirements.} With spin--orbit coupling, the mobility that the topological phase requires is bounded by Eq.~(7) (R32, Sec.~\ref{sec:outside}). At the single-device and combined gap ceilings, it exceeds $4.9$ and $3.9\times10^4$\,cm$^2$/Vs for spin--orbit coefficients up to $10$\,meV\,nm and $7.1$ and $5.2\times10^4$\,cm$^2$/Vs for coefficients up to $5$\,meV\,nm. The requirements for the length threshold are computed without spin--orbit coupling. For this case, Table~\ref{tab:requirements} lists the mobility that an InAs wire requires at the two ceilings, each a bound proved in Lean from the stated inputs and rounded towards the weaker claim, i.e., in favour of a Majorana qubit (R13 and R14, \lean{mobility_needed}, \lean{topGap_lt_induced}). For protection, Eq.~\eqref{eq:mobprot} uses the premises of A13, i.e., the smallest values of $l/\xi$ over the Fermi wave vector at which the median splitting of our disorder simulations reaches the required splitting, about $0.2$\,neV at the fastest dot readout (Sec.~\ref{sec:yield}). For wires of $10\,\mu$m, and of $5\,\mu$m at the combined ceiling, these premises are below the class-D value of $1/2$, since the topological transition of the chain moves to stronger disorder when the Fermi energy is not far above the gap (Sec.~\ref{sec:yield}). For nanowires, at $116\,\mu$eV, the class-D criterion requires $8.9\times10^4$\,cm$^2$/Vs and the premise for a $10\,\mu$m wire $5.5\times10^4$\,cm$^2$/Vs.

\begin{table}[h]
\caption{Mobility required of an InAs wire with $m^*\le0.028\,m_e$ at the single-device and combined gap ceilings, for the topological phase [Eq.~(7), with spin--orbit coefficients $\alpha$ up to the values shown (R32) and without spin--orbit coupling (R13)] and, without spin--orbit coupling, for half of all wires of the lengths shown to reach the length threshold at the fastest dot readout [Eq.~\eqref{eq:mobprot}, median splitting].}
\label{tab:requirements}
\begin{ruledtabular}
\begin{tabular}{lcccc}
& \multicolumn{2}{c}{Single-device ceiling, $126\,\mu$eV} & \multicolumn{2}{c}{Combined ceiling, $178\,\mu$eV} \\
Requirement & $l/\xi$ & $\mu$ (cm$^2$/Vs) & $l/\xi$ & $\mu$ (cm$^2$/Vs) \\ \hline
Topological phase, $\alpha\le10$\,meV\,nm & & $4.9\times10^4$ & & $3.9\times10^4$ \\
Topological phase, $\alpha\le5$\,meV\,nm & & $7.1\times10^4$ & & $5.2\times10^4$ \\
Topological phase, $\alpha=0$ & $>1/2$ & $8.1\times10^4$ & $>1/2$ & $5.8\times10^4$ \\
Length threshold, $10\,\mu$m wire, $\alpha=0$ & $0.30$ & $4.9\times10^4$ & $0.26$ & $3.0\times10^4$ \\
Length threshold, $5\,\mu$m wire, $\alpha=0$ & $0.58$ & $9.5\times10^4$ & $0.41$ & $4.7\times10^4$ \\
Length threshold, $3.5\,\mu$m wire, $\alpha=0$ & $1.12$ & $1.8\times10^5$ & $0.62$ & $7.1\times10^4$ \\
Length threshold, $3\,\mu$m wire, $\alpha=0$ & $1.65$ & $2.7\times10^5$ & $0.84$ & $9.7\times10^4$ \\
\end{tabular}
\end{ruledtabular}
\end{table}

A superconductor in strong contact renormalises the parameters of the wire towards those of the metal~\cite{Reeg2018,Antipov2018,Mikkelsen2018}, which is why the spin--orbit coefficient of a wire under Al is uncertain. Such metallisation can also raise the effective mass~\cite{Reeg2018}. Since we convert the measured mobilities with the mass measured in the wafers we compare with~\cite{Suto2022}, our comparison is one of scattering times, $\tau=\mu m^*/e$, and is unchanged by such a renormalisation. The $g$ factors behind the ceilings were measured in the hybrids themselves, so they should include any renormalisation by the superconductor.

\emph{Measured mobilities.} Grown semiconductor nanowires fall far short of these requirements. The independently reported mobilities that we found remain at or below $2.7\times10^4$\,cm$^2$/Vs, measured in InSb nanowires~\cite{Badawy2022}, for which the same mobility corresponds to a shorter scattering time than in InAs, a factor of $3.3$ below the class-D requirement for nanowires at their gap ceiling of $116\,\mu$eV, $8.9\times10^4$\,cm$^2$/Vs, and a factor of $2.0$ below the premise for a $10\,\mu$m wire, $5.5\times10^4$\,cm$^2$/Vs. Ungated Hall bars on bare InAs two-dimensional electron gases reach $(0.9$--$1.3)\times10^5$\,cm$^2$/Vs, whether or not an epitaxial superconductor has been removed from the wafer~\cite{Suto2022}, as do bare wafers before a superconductor is deposited~\cite{Kirti2025}. A thicker barrier with a correspondingly weaker induced gap gives $10^5$\,cm$^2$/Vs~\cite{Cheah2023}. InAs quantum wells buried under a $120$\,nm barrier reach mobilities above $10^6$\,cm$^2$/Vs, even in gated Hall bars~\cite{Hatke2017}, but wells used with an epitaxial superconductor are within about $10$\,nm of it, which lowers the mobility in exchange for a stronger coupling to the superconductor~\cite{Wickramasinghe2018}.

Since a device needs gates, the relevant comparison is with gated Hall bars on the same wafers, which reach only $(1.5$--$5)\times10^4$\,cm$^2$/Vs~\cite{Suto2022}, a factor of $1.8$ to $2.6$ below the bare wafers. The highest of these, $5\times10^4$\,cm$^2$/Vs, is the highest mobility that we found in the literature for a gated device on InAs--Al wafers, measured independently of the claims under test, and is the reference mobility of the main text. It remains a highly optimistic proxy for a device, since it was measured in a wide Hall bar from which the superconductor had been removed, whereas the wire of a device is about $100$\,nm wide, is covered by the superconductor, and is defined by several gates.

As a further, extremely optimistic value, the main text considers the mobility of $1.2\times10^5$\,cm$^2$/Vs reported for a modulation-doped InAs--Al wafer by authors at Purdue University and Microsoft Quantum Lab West Lafayette~\cite{Zhang2023}. Such a value is extremely optimistic for the wire of a device. It was obtained on a Hall bar $40\,\mu$m wide from which the superconductor had been etched away, i.e., without the superconductor, the gates that define a wire about $100$\,nm wide, or the quantum dots and junctions of a qubit. If this mobility applied to the wire of a device, which has not been shown, our necessary condition for the topological phase would be met with $0.3$ to $0.4$ times the reported value for coefficients of up to $10$\,meV\,nm (R32), which does not establish the phase. Ref.~\citenum{Tetron2025} likewise claims mobilities typically above $6\times10^4$\,cm$^2$/Vs and above $10^5$\,cm$^2$/Vs in some growths for its wafers, without a value for the device. In contrast, the requirement for $99\%$ of the wires would still be $0.8$ to $4.3$ times the reported value for coefficients of up to $10$\,meV\,nm and $0.4$ to $1.7$ times for up to $15$\,meV\,nm (R38).

With spin--orbit coefficients up to $10$\,meV\,nm, Eq.~(7) requires $0.8$ to $1.0$ times the reference mobility for the topological phase (R32) and, at $15$\,meV\,nm, $0.5$ to $0.6$ times (Sec.~\ref{sec:outside}), so that our necessary conditions for the topological phase can be met at these coefficients. Without spin--orbit coupling, the reference mobility is a factor of $1.1$ to $1.6$ below the class-D requirement for the topological phase (A8), whereas the premise for half of all $10\,\mu$m wires to reach the length threshold is met at $0.6$ to $1.0$ times the reference mobility, a highly optimistic proxy for a wire in a device (above). The reference mobility is a factor of $1.4$ to $5.4$ below the requirement for this threshold in a wire $3$ to $3.5\,\mu$m long (R14), as in the purported Majorana devices of Refs.~\citenum{Aghaee2025,Tetron2025}, which are gated wires made from such wafers. These factors assume that a wire under the superconductor and the gates has the transport time of a gated Hall bar without the superconductor (A14). If the Al instead screened the charged impurities that limit a gated Hall bar, the bare wafers would be the better proxy and wires $3$ to $3.5\,\mu$m long would require about $0.5$ to $2.0$ times the highest mobility of these wafers. Factors relative to measured mobilities are computed from the bounds proved in Lean and also rounded down.

\emph{Inferred $g$ factors.} The ceilings use $g$ factors measured from the slope of subgap states in the devices that also give the gap and the critical field. Larger values have been measured in the same way in nanowires at higher carrier density, where the induced gap is softer~\cite{Vaitiekenas2018}, as expected from metallisation~\cite{Reeg2018}. Larger $g$ factors, $g^*\approx10$, have also been inferred for two-dimensional electron gases from the in-plane field that suppresses superconductivity in the semiconductor, assuming that only the Zeeman energy acts~\cite{SuominenPRB2017}. Since other mechanisms also suppress superconductivity, such inferred values bound the effective Zeeman coupling from above. Combined with the largest gap and critical field that we found for other devices, they would raise the ceiling to about $240\,\mu$eV. At this gap our simulations, with a lattice constant of $5$\,nm and without spin--orbit coupling, give a requirement of $4.3\times10^4$\,cm$^2$/Vs for a $10\,\mu$m wire, set by the topological phase itself. They give $4.9\times10^4$\,cm$^2$/Vs for a $5\,\mu$m wire and $5.6$ to $6.3\times10^4$\,cm$^2$/Vs for wires $3.5$ to $3\,\mu$m long. In this highly favourable case, which enters no theorem, the reference mobility would still fall short for wires as short as those of the purported Majorana devices.

\emph{Effects that could relax the comparison.} The reference mobility is a generous proxy for a wire in a device, but three effects could act in the opposite direction. First, at spin--orbit coefficients above the estimated range, Eq.~(7) no longer excludes the length threshold at the reference mobility. At $28$\,meV\,nm, the largest coefficient that we found for such quantum wells~\cite{Shabani2016}, it lowers the requirements without spin--orbit coupling by a factor of about $7$ to $11$ at the ceilings of the two-dimensional electron gases. Since Eq.~(7) is the lowest requirement over the topological phase, the reduction at a given field is smaller (Sec.~\ref{sec:outside}). Second, the Al could screen the charged impurities that limit a gated Hall bar (A14), the case of the bare wafers above. Third, larger $g$ factors, up to $g^*\approx10$, have been reported, but the strong coupling to the Al that gives a large and hard induced gap also reduces the $g$ factor~\cite{Reeg2018}, so the two are not expected together.

\emph{Lead.} In epitaxial InAs--Pb nanowires, the induced gap reaches $1.25$\,meV and remains hard up to at least $8.5$\,T, the largest field applied~\cite{Kanne2021}. With an induced gap this large, the ceiling reduces to half the Zeeman energy, $\Delta_{\rm top}<g^*\mu_BB/4$ at any field $B$ in the topological phase (R18), but Ref.~\citenum{Kanne2021} reports neither the effective $g$ factor nor the field at which the induced gap closes. The only other values that we found are those claimed for the purported InAs--Pb tetron itself (Sec.~\ref{sec:claims}).

\section{Yield of wires that reach the length threshold}
\label{sec:yield}

\emph{Disorder model.} The simulations use a Kitaev chain with uncorrelated on-site disorder of variance $u^2$ and a fixed velocity $v=\Delta_{\rm top}\xi/\hbar\approx3.3\times10^4$\,m/s, a model input set by $\xi=0.36\,\mu$m, which Ref.~\citenum{Pan2024} estimates for a pristine wire as a lower bound on its coherence length, together with a topological gap of $60\,\mu$eV, the largest claimed in Ref.~\citenum{Aghaee2023}, which we assume. This velocity is below the Fermi velocity of the single-band model, about $6\times10^4$\,m/s at a Zeeman energy of $0.3$\,meV, and is therefore the favourable choice, since a larger velocity lowers $L/\xi$ for a given length and raises every requirement for the length threshold. At the gap ceilings of $116$, $126$, and $178\,\mu$eV it gives $\xi=0.19$, $0.17$, and $0.12\,\mu$m. The mean free path is the Born backscattering length $l=(\hbar v_F)^2/(u^2a)$, where $v_F$ is the Fermi velocity and $a=10$\,nm the lattice constant. Each point uses 2000 realisations for the topological fraction and 400 for the median splitting. We compute the median splitting on a grid of $l/\xi$ for lengths of $3$, $3.5$, $5$, and $10\,\mu$m and read off the value of $l/\xi$ at which it reaches the required splitting. The Lyapunov exponent changes sign at $l/\xi=0.50$, in agreement with the result of Ref.~\citenum{Brouwer2011}.

The requirement for protection in Eq.~\eqref{eq:mobprot} uses the median splitting of our disorder simulations, so half of all wires with that mobility would reach the required splitting, $214$\,peV at the fastest dot readout for an error budget of $10^{-4}$ and $\theta=2\sqrt p$. A scalable architecture needs nearly every wire to reach the length threshold. Table~\ref{tab:yield} gives the values of $l/\xi$ at which $50$, $90$, and $99\%$ of the disorder realisations reach the required splitting at the Fermi wave vector $k_F=0.1\,\mathrm{nm}^{-1}$, i.e., $k_F\xi\approx12$ to $19$, and the corresponding mobilities from Eq.~\eqref{eq:mobprot} with $m^*=0.028\,m_e$. Table~\ref{tab:kf} gives the dependence on the Fermi wave vector, from which the premises of A13 are taken. These are numerical results of the model above, not bounds proved in Lean. They use the generous conversion between mobility and mean free path (A14), which, in the Born approximation, for weakly correlated disorder, spin-independent matrix elements, and a Fermi velocity that corresponds to a spin-orbit coefficient of at most $50$\,meV\,nm, overstates the mean free path of a wire $100$\,nm wide by a factor of at least $1.38$ (R29). This factor does not include the spin overlap of the two Fermi points, which reduces the backscattering of a wire with spin--orbit coupling (Sec.~\ref{sec:outside}), so that R29 does not establish the direction of the conversion for such a wire. For wires $3$ to $3.5\,\mu$m long, as in the purported Majorana devices, yields of $90$ and $99\%$ require $2.8$ to $20$ times the reference mobility at the ceilings of the two-dimensional electron gases and at this Fermi wave vector. The requirement for $99\%$ is $1.9$ to $3.3$ times that for $50\%$.

\emph{Yield of a processor (theorems).} If each of $n$ wires reaches the length threshold independently with a probability of at most $q$ (A26), all of them do with a probability $Y\le q^n\le\e^{-n(1-q)}$, so that $1-q\le\ln(1/Y)/n$ (\lean{all_wires_yield_le}, \lean{pow_le_exp_neg}, \lean{all_wires_shortfall_le}). At the mobilities of the column for $50\%$ in Table~\ref{tab:yield}, $q\le1/2$, so that $Y\le2^{-n}$ and at most a quarter of tetrons have both wires beyond the length threshold, or at most half if the two wires are not independent (\lean{yield_at_median}, \lean{tetron_fraction_independent}, \lean{tetron_fraction_le}). A probability of at least one half that every wire of a thousand (a million) tetrons reaches the length threshold requires that fewer than $3.5\times10^{-4}$ ($3.5\times10^{-7}$) of the wires fall short (\lean{shortfall_thousand_tetrons}, \lean{shortfall_million_tetrons}). Since an error-correcting code can tolerate some defective qubits, we also prove that a processor in which a fraction of at least $1-f$ of the tetrons works requires that at most a fraction $f$ of the wires falls short (\lean{wire_shortfall_le_defects}), i.e., the column for $99\%$ for $f=1\%$.

\emph{Method.} We store the splitting and the $\mathbb{Z}_2$ invariant of every realisation on a grid of $l/\xi$, with the model, lattice constant, and random seeds of the runs described above. A first scan with 1000 realisations per point locates each crossing. A second run, with an independent random stream, uses 12 to 16 points spaced by $1.5\%$ around each crossing, with 4000 to 10000 realisations per point. We read off $l/\xi$ at the first downward crossing of the quantile of the splitting through the required value, interpolating linearly in the logarithm of the splitting, with bootstrap errors from 1000 resamplings. A quadratic fit over the window agrees with these values within $1.3\%$, the last crossing within $2.4\%$, the independent first scan within $5\%$, and, in the cases that we repeated, a lattice constant halved to $5$\,nm within $2\%$.

\emph{Medians.} The median curves described above are reproduced exactly with the original seeds. With the lattice constant halved or the number of realisations quadrupled, the medians change by at most $6\%$. The medians of Table~\ref{tab:yield} are within the spans obtained, or within one bootstrap error of them, and above every premise of A13.

\begin{table}[h]
\caption{Values of $l/\xi$ at which a fraction (yield) of $50$, $90$, and $99\%$ of the disorder realisations of a Kitaev chain reaches the required splitting of $214$\,peV at the fastest dot readout, with bootstrap errors in the last digit, and the corresponding mobility $\mu$ from Eq.~\eqref{eq:mobprot} in units of $10^5$\,cm$^2$/Vs, with $m^*=0.028\,m_e$, at the three gap ceilings [numerical].}
\label{tab:yield}
\begin{ruledtabular}
\begin{tabular}{lcccccc}
& \multicolumn{2}{c}{$50\%$} & \multicolumn{2}{c}{$90\%$} & \multicolumn{2}{c}{$99\%$} \\
Ceiling, wire length & $l/\xi$ & $\mu$ & $l/\xi$ & $\mu$ & $l/\xi$ & $\mu$ \\ \hline
\multicolumn{7}{l}{Nanowire, $116\,\mu$eV} \\
\quad $10\,\mu$m & $0.586(1)$ & $1.04$ & $0.741(2)$ & $1.32$ & $0.883(6)$ & $1.57$ \\
\quad $5\,\mu$m & $0.883(3)$ & $1.57$ & $1.29(1)$ & $2.30$ & $1.71(3)$ & $3.05$ \\
\quad $3.5\,\mu$m & $1.507(5)$ & $2.69$ & $2.67(1)$ & $4.76$ & $4.13(4)$ & $7.36$ \\
\quad $3\,\mu$m & $2.46(2)$ & $4.38$ & $5.76(2)$ & $10.3$ & $11.1(2)$ & $19.8$ \\
\multicolumn{7}{l}{Single device, $126\,\mu$eV} \\
\quad $10\,\mu$m & $0.575(1)$ & $0.94$ & $0.710(3)$ & $1.16$ & $0.851(5)$ & $1.40$ \\
\quad $5\,\mu$m & $0.818(3)$ & $1.34$ & $1.161(5)$ & $1.90$ & $1.53(2)$ & $2.51$ \\
\quad $3.5\,\mu$m & $1.274(8)$ & $2.09$ & $2.13(2)$ & $3.50$ & $3.19(3)$ & $5.23$ \\
\quad $3\,\mu$m & $1.86(1)$ & $3.05$ & $3.70(3)$ & $6.08$ & $6.10(8)$ & $10.0$ \\
\multicolumn{7}{l}{Combined, $178\,\mu$eV} \\
\quad $10\,\mu$m & $0.518(2)$ & $0.60$ & $0.627(2)$ & $0.73$ & $0.719(2)$ & $0.83$ \\
\quad $5\,\mu$m & $0.656(2)$ & $0.76$ & $0.867(2)$ & $1.01$ & $1.068(6)$ & $1.24$ \\
\quad $3.5\,\mu$m & $0.847(4)$ & $0.98$ & $1.206(6)$ & $1.40$ & $1.59(1)$ & $1.85$ \\
\quad $3\,\mu$m & $0.995(4)$ & $1.16$ & $1.506(4)$ & $1.75$ & $2.06(2)$ & $2.40$ \\
\end{tabular}
\end{ruledtabular}
\end{table}

\emph{Dependence on the Fermi wave vector.} In the chain, the requirement depends on the Fermi wave vector through $k_F\xi=2E_F/\Delta_{\rm top}$, where $E_F$ is the Fermi energy measured from the bottom of the band. For $k_F\xi<2$, the smallest gap of the clean chain is found at zero wave vector and is no longer the pairing gap at the Fermi points. We therefore scan $2\le k_F\xi\le29$, up to the centre of the band, with the lattice constant, velocity, and disorder model given above, 3000 realisations per point, and the same disorder realisations at every $l/\xi$ (Table~\ref{tab:kf}). The requirement for half of the wires falls towards small $k_F\xi$ when it is below about $1.2$ and is otherwise lowest at the centre of the band, a feature of the lattice. The smallest value is $20$ to $48\%$ below that at $k_F=0.1\,\mathrm{nm}^{-1}$ for the wires of $5$ and $10\,\mu$m, where it is found at $k_F\xi=2$, and $8$ to $23\%$ below it for the wires of $3$ and $3.5\,\mu$m. The premises of A13 are the smallest values of the scan, reduced by $3\%$ for half of the wires and by $10\%$ for $99\%$ of the wires and rounded down, and never above the values used at $k_F=0.1\,\mathrm{nm}^{-1}$. The statistical scatter is about $1\%$ for the medians and $5\%$ for the values for $99\%$ of the wires.

The scan also locates the topological transition of the chain, at which the inverse localisation length of the normal chain equals $1/\xi$ (R40). With the Born mean free path, the transition is at $l/\xi=0.22$, $0.27$, $0.33$, $0.38$, $0.45$, $0.47$, and $0.48$ for $k_F\xi=2$, $2.5$, $3.5$, $5$, $8$, $12$, and $17$ at the single-device ceiling, and within $0.01$ of these values at the combined ceiling for $k_F\xi\le12$. The class-D value of $1/2$~\cite{Brouwer2011} is therefore reached only for $k_F\xi\gg1$, and at smaller $k_F\xi$ the criterion A8 and Eq.~(7) overstate the mobility that the topological phase of the chain requires, by a factor of up to $2.3$ at $k_F\xi=2$. If the Fermi energy of the lower band equals the Zeeman energy, as at zero chemical potential, a Zeeman energy of $0.3$ to $1$\,meV and the gap ceilings above give $2E_F/\Delta_{\rm top}\approx3$ to $16$. We have not repeated this scan for the Rashba wire.

\begin{table}[h]
\caption{Values of $l/\xi$ at which half (upper part) and $99\%$ (lower part) of the disorder realisations of a Kitaev chain reach the required splitting of $214$\,peV, as a function of the Fermi wave vector, with the smallest value of each row and the premise of A13 derived from it [numerical].}
\label{tab:kf}
\begin{ruledtabular}
\begin{tabular}{lcccccccccc}
& \multicolumn{2}{c}{$k_F\xi$} & \multicolumn{6}{c}{$k_F$ ($\mathrm{nm}^{-1}$)} & & \\
Ceiling, wire length & $2$ & $2.5$ & $0.03$ & $0.05$ & $0.075$ & $0.1$ & $0.125$ & $0.157$ & Smallest & A13 \\ \hline
$116\,\mu$eV, $10\,\mu$m & $0.32$ & $0.38$ & $0.51$ & $0.56$ & $0.59$ & $0.59$ & $0.58$ & $0.54$ & $0.32$ & $0.31$ \\
$116\,\mu$eV, $5\,\mu$m & $0.71$ & $0.74$ & $0.84$ & $0.86$ & $0.87$ & $0.88$ & $0.87$ & $0.79$ & $0.71$ & $0.68$ \\
$126\,\mu$eV, $10\,\mu$m & $0.31$ & $0.36$ & $0.49$ & $0.54$ & $0.57$ & $0.58$ & $0.56$ & $0.52$ & $0.31$ & $0.30$ \\
$126\,\mu$eV, $5\,\mu$m & $0.61$ & $0.65$ & $0.76$ & $0.81$ & $0.81$ & $0.82$ & $0.82$ & $0.75$ & $0.61$ & $0.58$ \\
$126\,\mu$eV, $3.5\,\mu$m & $1.30$ & $1.26$ & $1.27$ & $1.29$ & $1.28$ & $1.27$ & $1.28$ & $1.16$ & $1.16$ & $1.12$ \\
$126\,\mu$eV, $3\,\mu$m & $2.14$ & $2.05$ & $1.84$ & $1.89$ & $1.85$ & $1.86$ & $1.84$ & $1.71$ & $1.71$ & $1.65$ \\
$178\,\mu$eV, $10\,\mu$m & $0.27$ & $0.32$ & $0.39$ & $0.47$ & $0.50$ & $0.52$ & $0.50$ & $0.48$ & $0.27$ & $0.26$ \\
$178\,\mu$eV, $5\,\mu$m & $0.43$ & $0.47$ & $0.53$ & $0.62$ & $0.65$ & $0.66$ & $0.63$ & $0.61$ & $0.43$ & $0.41$ \\
$178\,\mu$eV, $3.5\,\mu$m & $0.65$ & $0.69$ & $0.75$ & $0.81$ & $0.84$ & $0.84$ & $0.83$ & $0.78$ & $0.65$ & $0.62$ \\
$178\,\mu$eV, $3\,\mu$m & $0.87$ & $0.88$ & $0.93$ & $0.98$ & $0.99$ & $1.01$ & $0.97$ & $0.90$ & $0.87$ & $0.84$ \\
\hline
$126\,\mu$eV, $3.5\,\mu$m & $4.09$ & $3.85$ & $3.34$ & $3.20$ & $3.11$ & $3.11$ & $3.26$ & $3.06$ & $3.06$ & $2.75$ \\
$126\,\mu$eV, $3\,\mu$m & $9.00$ & $7.62$ & $6.54$ & $6.19$ & $5.94$ & $6.09$ & $6.26$ & $6.10$ & $5.94$ & $5.34$ \\
$178\,\mu$eV, $3.5\,\mu$m & $1.77$ & $1.59$ & $1.65$ & $1.56$ & $1.61$ & $1.57$ & $1.62$ & $1.45$ & $1.45$ & $1.30$ \\
$178\,\mu$eV, $3\,\mu$m & $2.48$ & $2.29$ & $2.19$ & $2.10$ & $2.06$ & $2.09$ & $2.09$ & $1.94$ & $1.94$ & $1.74$ \\
\end{tabular}
\end{ruledtabular}
\end{table}

\emph{Splitting of a disordered chain (theorems).} For a Kitaev chain with hopping $t$, pairing $\Delta$, and site potentials $\mu_j$, the Majorana matrix acts on one species of Majorana operators as the tridiagonal matrix with entries $t+\Delta$, $\mu_j$, and $t-\Delta$. A discrete Green identity for this matrix gives $\lvert K\rvert/\sqrt Q\le\varepsilon_0\le\lvert K\rvert$ for every realisation, where $K$ is the Wronskian of the two zero-energy solutions and $Q\ge1$ is the sum of the squares of an explicit Green kernel (\lean{splitting_sandwich_tneq}). The substitution $x_n=\kappa^nW_n$ with $\kappa^2=(t-\Delta)/(t+\Delta)$ turns the zero-energy recursion into that of the normal chain with hopping $(t^2-\Delta^2)^{1/2}$, so that $K=-(t+\Delta)\kappa^NW_N$, where $W_N$ is the amplitude at site $N$ of the zero-energy solution of the normal chain with the same potentials (R40, \lean{K_anderson}). The decay rate of the splitting is therefore $1/\xi$ minus the inverse localisation length of the normal chain, which for weak disorder and $k_F\xi\gg1$ takes the value $1/(2l)$ of Ref.~\citenum{Brouwer2011}. That the topological phase of such a chain is set by the localisation length of the normal state is known~\cite{DeGottardi2013}; the theorems give the statement for a finite chain with explicit constants.

For independent bounded potentials with common first and second moments, $\langle W_N^2\rangle$ obeys an exact linear recursion and, by the Markov inequality, the fraction of chains with $\varepsilon_0\ge E$ is at most $(t+\Delta)^2\kappa^{2N}\langle W_N^2\rangle/E^2$ (\lean{moments_exact}, \lean{splitting_reach_moment}, \lean{moment_hyps_satisfiable}). At $t=\Delta$, where $\xi$ equals the lattice constant, $K$ is a product of the ratios $\mu_j/2t$ and both tails of the distribution of $\varepsilon_0$ are bounded (\lean{splitting_sandwich}, \lean{splitting_small_prob}, \lean{splitting_reach_prob}, \lean{splitting_yield_pz}, \lean{prob_hyps_satisfiable}). These theorems bound the required $l/\xi$ from above. A bound from below needs control of the lower tail of $\ln\lvert W_N\rvert$ close to its median, which the moments do not give, so that A13 remains a premise. In a numerical check with three sets of 200 chains at $\xi=17$ lattice constants, the lower bound $\lvert K\rvert/\sqrt Q$ equals $\varepsilon_0$ within $0.4\%$.

As a second support, we take the distribution of the splitting of Ref.~\citenum{Brouwer2011} as a premise (A29), namely that $\ln(\varepsilon_0/2\Delta_{\rm top})$ is normal with mean $-L[1/\xi-1/(2l)]$ and variance $L/(2l)$, up to a correction $\sigma$ that we allow in favour of the wire. The ratios found at $k_F\xi\approx12$ to $19$, which exceed those of A13, then follow for corrections of up to $\sigma=1.0$ to $3.0$ for the wires of $3$ and $3.5\,\mu$m (R39, \lean{ratio_of_lognormal_median}, \lean{ratio_of_lognormal_quantile}). For the wires of $10\,\mu$m, the ratios are close to the critical disorder, where the distribution does not apply, and rest on the simulations alone. A single-band Rashba nanowire with lattice constant $10$\,nm, spin--orbit coefficient $50$\,meV\,nm, induced gap $0.25$\,meV, and Zeeman energy $0.31$\,meV gives consistent splittings.

\section{Spin--orbit coupling and features of real wires outside the disorder model}
\label{sec:outside}

\emph{Spin--orbit coupling (theorems).} For the Rashba wire of the gap ceiling (A5), we prove that the lower-band spinors at the two Fermi points overlap by exactly $c=V_Z^2/(V_Z^2+\alpha^2k_F^2)$ (\lean{spin_overlap}, \lean{spin_overlap_unique}). With the backscattering rate of a spin-independent potential multiplied by this overlap (A23), the class-D criterion becomes $\hbar c/4\tau_{\rm tr}<\Delta_{\rm top}$ and the requirement without spin--orbit coupling, $\mu>e\hbar/4m^*\Delta_{\rm top}$ (R13), becomes $\mu>c\,e\hbar/4m^*\Delta_{\rm top}$ (\lean{mobility_needed_soi}). At a Fermi point with a chemical potential that does not exceed the Zeeman energy in magnitude, we prove $\alpha^2k_F^2\le8E_{\rm so}V_Z+16E_{\rm so}^2$ and therefore $c\ge[V_Z/(V_Z+4E_{\rm so})]^2$, with the spin--orbit energy $E_{\rm so}=m^*\alpha^2/2\hbar^2$ (\lean{overlap_ge_of_fermi}). Since the topological gap is below half the Zeeman energy (R18), $c\ge[\Delta_{\rm top}/(\Delta_{\rm top}+2E_{\rm so})]^2$ throughout the topological phase (\lean{overlap_ge_topological}), so that
\begin{equation}
\mu>\frac{e\hbar\,\Delta_{\rm top}}{4m^*(\Delta_{\rm top}+2E_{\rm so})^2}
\label{eq:soi}
\end{equation}
for every field and chemical potential (\lean{mobility_needed_soi_gap}, \lean{mobility_needed_soi_wire}), which is Eq.~(7) of the Methods. The right-hand side decreases with the gap for $\Delta_{\rm top}\ge2E_{\rm so}$ (\lean{soi_requirement_antitone}), so a gap ceiling then gives the smallest requirement, whereas for smaller gaps a ceiling alone gives none. With $m^*\le0.028\,m_e$ and gaps between $2E_{\rm so}$ and the ceilings of $116$, $126$, and $178\,\mu$eV, taken as hypotheses, we prove $\mu>5.1$, $4.9$, and $3.9\times10^4$\,cm$^2$/Vs for $2E_{\rm so}\le36.8\,\mu$eV, i.e., $\alpha\le10$\,meV\,nm (R32). For $2E_{\rm so}\le9.2\,\mu$eV, i.e., $\alpha\le5$\,meV\,nm, the bounds are $7.6$, $7.1$, and $5.2\times10^4$\,cm$^2$/Vs (\lean{mobility_soi_alpha10_gap116} and five further instances).

Importantly, Eq.~\eqref{eq:soi} is a worst case over the field and the chemical potential and need not be attained. In this worst case, the reference mobility meets the necessary condition for the topological phase in the two-dimensional electron gases at $10$\,meV\,nm, although not at $5$\,meV\,nm. At $15$\,meV\,nm, the upper end of the coefficients estimated for the purported devices, $2E_{\rm so}=83\,\mu$eV and Eq.~\eqref{eq:soi} evaluates to $3.0$ and $2.7\times10^4$\,cm$^2$/Vs at the two ceilings of the two-dimensional electron gases, i.e., to $0.37$ and $0.47$ times the requirement without spin--orbit coupling. These values are numerical evaluations that we did not formalise. At $28$\,meV\,nm, the factors are $0.09$ and $0.15$ and Eq.~\eqref{eq:soi} no longer excludes the topological phase at the reference mobility.

\emph{Length threshold with spin--orbit coupling (theorems).} The requirements of Tables~\ref{tab:requirements} and~\ref{tab:yield} are ratios $l/\xi\ge r$ simulated for a chain without spin. To apply them to the Rashba wire, we take as a premise that, for a splitting at the maxima of its oscillations, the same ratio is required when the transport time $\tau_{\rm tr}$ of the chain, for which $l/\xi=2\Delta_{\rm top}\tau_{\rm tr}/\hbar$, is replaced by $\tau_{\rm tr}/c$, i.e., $r\hbar c/2\tau_{\rm tr}\le\Delta_{\rm top}$ (A28). Here, $\tau_{\rm tr}$ is the time of the Drude relation, $\mu m^*=e\tau_{\rm tr}$. This premise is an identification that we do not derive. With the bound on $c$ above, it gives
\begin{equation}
\mu\ge\frac{r\,e\hbar\,\Delta_{\rm top}}{2m^*(\Delta_{\rm top}+2E_{\rm so})^2}
\label{eq:soiratio}
\end{equation}
(\lean{mobility_ratio_soi_instance}), i.e., $2r$ times the right-hand side of Eq.~\eqref{eq:soi}. The right-hand side of Eq.~\eqref{eq:soiratio} first rises and then falls with the gap, so that for a gap in a window it is at least the smaller of its values at the two ends (\lean{soi_requirement_ge_min}). We take gaps between $20\,\mu$eV, the lower end of the range claimed in Ref.~\citenum{Aghaee2023}, and the two ceilings of the two-dimensional electron gases, as hypotheses. For half and for $99\%$ of the wires, $r$ is the premise of A13, i.e., the smallest value over the Fermi wave vector in Table~\ref{tab:kf}, reduced by $3\%$ and by $10\%$. The ratios were simulated at the ceilings. We apply them at every smaller gap, where the wire is shorter in units of the coherence length and the requirement is not expected to be smaller, a step that is part of the premise.

Table~\ref{tab:soiyield} lists the sixteen instances that we prove (R38). At the reference mobility of $5\times10^4$\,cm$^2$/Vs, the requirement for half of the wires is not met in three of the four instances at $\alpha\le10$\,meV\,nm and in one of the four at $\alpha\le15$\,meV\,nm. For topological gaps of at least $20\,\mu$eV, half of such wires require more than $0.98$ to $3.2$ times the reference mobility for coefficients of up to $10$\,meV\,nm, depending on the length and the gap ceiling, and more than $0.48$ to $1.28$ times for up to $15$\,meV\,nm (R38). The requirement for $99\%$ of the wires is not met in any instance at $\alpha\le10$\,meV\,nm, by a factor of at least $2.0$, and at $\alpha\le15$\,meV\,nm the smallest requirement exceeds the reference mobility by $2\%$. The hypotheses of the instances can hold together (\lean{mobility_kf_satisfiable}). The instances without the suffix \texttt{\_kf} hold for the larger ratios found at $k_F\xi\approx12$ to $19$ (\lean{mobility_yield_soi_satisfiable}).

We tested the premise A28 numerically for a single-band Rashba wire with white-noise disorder, against a spinless chain with the same Fermi wave vector, Fermi velocity, and gap and with the disorder strength reduced by the spin overlap. At two generic operating points, the median splittings of the two models agreed within a factor of three at every mobility. At six operating points tuned to a zero of the splitting of the clean wire, the premise failed in favour of the wire, where half of the wires reached the required splitting at $1.7$ to $17$ times the reference mobility. The topological gaps at these operating points, $33$ to $100\,\mu$eV, were well below the ceilings, so that none of the bounds of Table~\ref{tab:soiyield} was violated. These tests support the premise at the operating points and for the disorder model that we simulated, for the median only, but do not establish it in general, and A28 remains the least certain premise of the bounds with spin--orbit coupling. For gaps below $20\,\mu$eV, Eq.~\eqref{eq:soiratio} gives a weaker requirement and at $28$\,meV\,nm it excludes nothing at the reference mobility.

\begin{table}[h]
\caption{\textbf{Mobility required for the length threshold with spin--orbit coupling (R38).} Lower bounds on the mobility in units of $10^4$\,cm$^2$/Vs, proved from the premise A28 for topological gaps between $20\,\mu$eV and the ceiling, $m^*\le0.028\,m_e$, and the ratio $r$ of the mean free path to the coherence length required for half and for $99\%$ of the wires. The reference mobility is $5$ in these units.}
\label{tab:soiyield}
\begin{tabular}{llcccc}
\hline
Ceiling & Wire & $r$ (half) & $r$ ($99\%$) & $\alpha\le15$\,meV\,nm & $\alpha\le10$\,meV\,nm \\
 & & & & half, $99\%$ & half, $99\%$ \\
\hline
$126\,\mu$eV & $3.5\,\mu$m & $1.12$ & $2.75$ & $4.3$, $10$ & $10$, $26$ \\
$126\,\mu$eV & $3\,\mu$m & $1.65$ & $5.34$ & $6.4$, $20$ & $16$, $52$ \\
$178\,\mu$eV & $3.5\,\mu$m & $0.62$ & $1.30$ & $2.4$, $5.0$ & $4.9$, $10$ \\
$178\,\mu$eV & $3\,\mu$m & $0.84$ & $1.74$ & $3.2$, $6.8$ & $6.6$, $13$ \\
\hline
\end{tabular}
\end{table}

The Lean names of the instances are \lean{mobility_3um5_2deg_device_yield50_alpha15_kf}, \lean{mobility_3um5_2deg_device_yield99_alpha15_kf}, \lean{mobility_3um_2deg_device_yield50_alpha15_kf}, \lean{mobility_3um_2deg_device_yield99_alpha15_kf}, \lean{mobility_3um5_2deg_optimistic_yield50_alpha15_kf}, \lean{mobility_3um5_2deg_optimistic_yield99_alpha15_kf}, \lean{mobility_3um_2deg_optimistic_yield50_alpha15_kf}, \lean{mobility_3um_2deg_optimistic_yield99_alpha15_kf}, \lean{mobility_3um5_2deg_device_yield50_alpha10_kf}, \lean{mobility_3um5_2deg_device_yield99_alpha10_kf}, \lean{mobility_3um_2deg_device_yield50_alpha10_kf}, \lean{mobility_3um_2deg_device_yield99_alpha10_kf}, \lean{mobility_3um5_2deg_optimistic_yield50_alpha10_kf}, \lean{mobility_3um5_2deg_optimistic_yield99_alpha10_kf}, \lean{mobility_3um_2deg_optimistic_yield50_alpha10_kf}, \lean{mobility_3um_2deg_optimistic_yield99_alpha10_kf}.

The spin structure also reduces the gap at the Fermi points, to about $\alpha k_F/(V_Z^2+\alpha^2k_F^2)^{1/2}$ times the induced gap, which bounds the spectral gap from above (\lean{topGap_sq_le_fermi}) and raises the requirement. At $V_Z=0.3$\,meV and zero chemical potential, the two effects together multiply the mobility required at a given induced gap by about $1.7$ at $\alpha=10$\,meV\,nm, $1.0$ at $14$\,meV\,nm, $0.9$ at $15$\,meV\,nm, and $0.2$ at $28$\,meV\,nm, the largest coefficient that we found for these quantum wells~\cite{Shabani2016}. This estimate is numerical and is not formalised. Our ceilings cap the gap in Eq.~(7) at half the Zeeman energy, as for the spectral gap. If the pairing gap at the Fermi points, which is limited only by the induced gap, is used instead, the ceilings rise to $160$ to $229\,\mu$eV and the necessary condition for the topological phase would be met at the reference mobility for the device with the highest ceiling. Which gap enters the criterion depends on the regime~\cite{BrouwerPRB2011}, an identification that we do not formalise (A8, A23).

\emph{Outside the disorder model.} Two features of real wires are outside our disorder model and are not covered by our theorems. First, when several subbands are occupied, disorder drives a wire with $N$ channels through a sequence of transitions at $l=n\xi/(N+1)$, where $n$ is an integer~\cite{Rieder2013}. A clean topological wire with odd $N\geq3$ therefore becomes trivial already at $l=N\xi/(N+1)$, above $\xi/2$, although topological windows reappear at shorter mean free paths~\cite{Rieder2013}.

Second, disorder that is smooth on the scale of the Fermi wavelength backscatters only weakly in one dimension, where only its $2k_F$ component relaxes momentum, whereas a two-dimensional mobility is limited by scattering at all angles. How strongly backscattering is suppressed depends on the spectrum of the disorder as well as on its correlation length $\lambda$.

The Hall bar, however, is measured at a Fermi wave vector $k_2\approx0.25$\,nm$^{-1}$ for a density of $10^{12}$\,cm$^{-2}$, several times larger than the $2k_F\approx0.07$\,nm$^{-1}$ at which a wire near the topological transition backscatters. The transport rate of the Hall bar also weights scattering by $1-\cos\theta$, where $\theta$ is the scattering angle. In the Born approximation, smooth disorder therefore limits the mobility far less than it backscatters the wire. Gate-defined InAs--Al wires are $100$ to $120$\,nm wide~\cite{Nichele2017}. For a wire $100$\,nm wide with a spin-orbit coefficient of $50$\,meV\,nm, the ratio $l_b/l_\mu$ of the Born backscattering length to the mean free path $l_\mu$ inferred from the mobility is $0.64$ for white noise, just below the bound $C\le0.72$ of R29. It is $0.53$ and $0.22$ for interface roughness with correlation lengths of $2$ and $5$\,nm. It is $0.004$ to $0.03$ for Gaussian correlations of $10$ to $30$\,nm, exponential correlations of $10$ to $125$\,nm, and Thomas--Fermi-screened remote charges at set-backs of $5$ to $20$\,nm. At this spin-orbit coefficient, it exceeds 1 only for Gaussian correlations longer than about $60$\,nm.

In simulations of the Kitaev chain with correlated disorder at $\Delta_{\rm top}=178\,\mu$eV, we take $l_b$ as the Born backscattering length at $2k_F$. The required $l_b/\xi$ for a $3\,\mu$m ($10\,\mu$m) wire is then $1.03$ ($0.48$) for white noise, $1.13$ ($0.59$) for Gaussian correlations with $2k_F\lambda=1$, $2.35$ ($1.28$) for $2k_F\lambda=2$, and $2.98$ ($1.86$) for dense screened charges. For $2k_F\lambda=6$ the wire is trivial at every $l_b/\xi\le4$. Only rare strong scatterers, about three charges per micrometre with peaks of $17$\,meV, let the wire reach the required splitting at a shorter Born length, $l_b/\xi\approx0.23$, since a single scatterer reflects at most completely. Such unscreened charges are outside the Born approximation and are unphysically large for a wire under Al. An independent measurement of the mean free path in a proximitised wire would resolve both features.

\emph{Hall bar and wire (theorems).} The step that needs a premise is that the wire has the transport time of the Hall bar (A14). We treat this step in the Born approximation, for a single subband in a hard-wall channel of width $w$ and a disorder spectrum $W(q)$ that is continuous, non-negative, and does not increase with $q$. Let $l_b$ be the backscattering length of the wire and $l_\mu=2v_{\rm w}\tau$ the mean free path inferred from the mobility, with $v_{\rm w}$ the Fermi velocity of the wire. Let $k_v=m^*v_{\rm w}/\hbar$, $w_{\rm eff}=2w/3$, $k_2$ the Fermi wave vector of the Hall bar, $q_0$ the largest wave vector at which the wire samples $W$ for transverse wave vectors $q_y$ with $\lvert q_y\rvert\le4\pi/w$, $\zeta$ the weight of the form factor of the wire outside this range, $\rho=W(0)/W(q_0)$, and $\kappa=(\rho-1)\pi^2(q_0/2k_2)^3/6$. The theorem \lean{l_b_le_C_l_mu_chain} (R29) takes only physical premises as hypotheses (A22) and proves $l_b\le C\,l_\mu$ with $C=k_vw_{\rm eff}(1+\kappa)/[2(1-\zeta)]$. For $k_v\le0.02$\,nm$^{-1}$, which holds for a spin-orbit coefficient of $50$\,meV\,nm, $w_{\rm eff}\le67$\,nm, i.e., a width of $100$\,nm, and $\rho\le2$, we prove $C\le0.72$, so $l_b\le0.72\,l_\mu$ and every required mobility rises by a factor of at least $1.38$ (\lean{l_b_le_072_l_mu_InAs}). We keep the generous conversion for every number that we quote.

The matrix elements in the Born rates of R29 do not depend on spin. In a band with spin--orbit coupling, the states at the two Fermi points overlap in spin by $V_Z^2/(V_Z^2+\alpha^2k_F^2)$, which is about $0.03$ for this instance at a Zeeman energy of $0.3$\,meV, so that the first-order backscattering of the wire is suppressed and the theorem bounds the spinless case only~\cite{BrouwerPRB2011}.

\section{Values claimed for purported Majorana devices}
\label{sec:claims}

The general bounds, as implications, do not rely on numbers claimed for the purported Majorana devices of Refs.~\citenum{Aghaee2023,Aghaee2025,Tetron2025,InAsPb2026}. Two numerical inputs of the requirements on the materials are tied to such numbers: the fixed velocity of the disorder simulations corresponds to a gap of $60\,\mu$eV at the coherence length of $0.36\,\mu$m, and the lower end of the gap window of R38, $20\,\mu$eV, is the smallest gap claimed in Ref.~\citenum{Aghaee2023}. The comparisons with these devices use the claimed numbers directly. We take them at face value, as inputs to our theorems and without implying that the signals of these devices measure the parity of a topological qubit, which has not been established~\cite{Legg2025TGP,Legg2026MA}.

\emph{Materials.} At the topological gaps of $20$--$60\,\mu$eV claimed in Ref.~\citenum{Aghaee2023}, Eq.~(7) without spin--orbit coupling requires $1.7$ to $5.1\times10^5$\,cm$^2$/Vs. The same work reports peak mobilities of up to $10^5$\,cm$^2$/Vs for gated Hall bars processed on the same chips as its devices, so the claimed gaps require the proximitised wire to have a scattering time at least $1.5$ to $4.5$ times longer than that claimed for these Hall bars (R19). If these Hall-bar mobilities are taken at face value, they lower the gap threshold without spin--orbit coupling (R18) to about $0.1$\,meV, below all three gap ceilings, so that our necessary condition for the topological phase would be met. Reaching the length threshold in wires $3$ to $3.5\,\mu$m long would then require about the scattering time of these Hall bars at the combined ceiling and $1.8$ to $2.9$ times it at the single-device ceiling, for effective masses of $0.028$ to $0.032\,m_e$. The regions that are claimed to be topological in devices B and C of Ref.~\citenum{Aghaee2023} are centred at $2.1$ and $1.0$\,T, respectively, and each extends over only $0.2$\,T, so that they do not overlap in field.

Ref.~\citenum{InAsPb2026} claims topological gaps reaching about $70\,\mu$eV, the upper quintile of those in the region it identifies as topological, although it reports an induced gap of about $570\,\mu$eV in its wires at zero field. At this gap, Eq.~(7) without spin--orbit coupling requires $\mu>1.4\times10^5$\,cm$^2$/Vs (R18), i.e., a scattering time at least $2.8$ times longer than that of a gated device with the reference mobility. With the $g$ factors of up to $6.4$ inferred for InAs--Al devices~\cite{Aghaee2023}, the field of $3.8$\,T stated in Ref.~\citenum{InAsPb2026} would allow a gap of up to $353\,\mu$eV, so the ceiling alone does not exclude these wires. Ref.~\citenum{InAsPb2026} also claims localisation lengths above $1\,\mu$m in its wires and a spin--orbit coefficient of $12\pm2$\,meV\,nm. With the claimed coefficient, Eq.~(7) would instead give about $4.8\times10^4$\,cm$^2$/Vs at the claimed gap, just below the reference mobility. These values come from the claims under test and enter none of our comparisons.

The authors of Ref.~\citenum{InAsPb2026} attribute the long switching time of the purported InAs--Pb tetron to the larger gap of Pb. They report neither a measurement of a loop that bridges the two wires nor a value of $L/\xi$, so that our bounds cannot be evaluated for that device, and bound the splitting only by a spectroscopic resolution of about $1\,\mu$eV.

\emph{Claims for the purported tetron device (theorems).} Ref.~\citenum{Tetron2025} claims $L/\xi\gtrsim1$ for its purported devices, whereas fault-tolerant operation requires $L/\xi\sim10$ in its own estimate and $L/\xi\gtrsim20$, or about half of that with a Pauli twirl, in the bound of Ref.~\citenum{Aasen2025}. It claims signal-to-noise ratios of $1.35$ and $0.85$ in $1\,\mu$s for the loop that bridges the two wires and for the loop along one wire, the first extrapolated from $1.9$ in $2\,\mu$s. The ratio is defined there as the separation of the two outcomes divided by twice their standard deviation, i.e., as $s\sqrt\tau$, so that the first loop gives $s=1.35\,\mu\mathrm{s}^{-1/2}$. Ref.~\citenum{Tetron2025} claims switching timescales of $14.5\,\mu$s and $12.4$\,ms for the signals of these two loops, which its authors interpret as parity lifetimes. The signal of a loop along a single wire is claimed to measure the parity of that wire, which would commute with the splitting of the wire and change only through quasiparticle poisoning [Eq.~(1)]. The same work states that, at $L/\xi\gtrsim1$, both the prefactor and the exponent of the splitting are relevant.

With the switching time of $14.5\,\mu$s of the first loop, for Gaussian noise and Poissonian switching, at no integration time are both terms of Eq.~(3), the probability of misassigning a static signal and the probability of an odd number of switches, smaller than $6\%$ (R37, \lean{tetron_X_loop_floor}, \lean{tetron_X_error_gt_6pct}). The floor assumes the failure criterion of Eq.~(3) (C2--C4) and uses no model of the wire or of the mechanism of the switching: with $M\le26.5$ and $Q(1.45)>0.06$, Eq.~(3) holds at $p=6\%$. Ref.~\citenum{Tetron2025} itself reports an operational assignment error, the probability that two successive measurements disagree, of $16\%$ for this loop at an integration time of $2\,\mu$s.

\emph{Qubit that is being measured.} The theorem \lean{measured_parity_budget} takes the switching model of Ref.~\citenum{Tetron2025} as a premise, namely that the parity that the loop is claimed to measure switches at a rate $1/T\ge\gamma E^2/(2t)^2$ for a splitting $E$ that does not commute with it (A27). Here, $t$ is the coupling of the readout dots to the zero modes and $\gamma$ the strength of the charge noise on the dots. An error of at most $p$ at some integration time then requires $E\le2ts\{[-\ln(1-2p)/2]/\gamma\}^{1/2}/z_p$. With $t\le2\,\mu$eV, $\gamma\ge0.1$\,GHz, taken as the rate $10^8\,\mathrm{s}^{-1}$, and $p=10^{-4}$, we prove $E<16.3$\,neV at the fastest dot readout and $E<1.46$\,neV at the claimed readout rate, i.e., with $c\Delta=30\,\mu$eV, $L/\xi>7.5$ and $9.9$ (R37). The value of $t$ is the lower end of the couplings of about $2$ to $9\,\mu$eV estimated in that work, for which the limit is strictest. If the largest coupling of a dot to a wire quoted there, $9.2\,\mu$eV, is taken in place of $t$, the requirement at the fastest dot readout is $L/\xi>5.9$.

At the error of the gate, the limits of this model are $0.147\,\mu$eV and $13.2$\,neV. The estimated splitting of $0.1$ to $0.3\,\mu$eV exceeds the limit at the claimed readout rate more than seven times and is below a limit only at its lower end and only for the fastest dot readout, which is not the readout of that device. The premise is built from the claimed values and reproduces them, since we prove that the model gives a switching time of at most $16\,\mu$s for a splitting of at least $0.1\,\mu$eV, compared with the $14.5\,\mu$s claimed (R37). This consistency does not test the interpretation of the signal as a parity.

\emph{Tolerance assumed for tetron arrays.} For an error of $10^{-4}$, the proposal for tetron arrays of Ref.~\citenum{Aasen2025} gives $L/\xi\gtrsim20$, or about half of that with a Pauli twirl, proposes wires $3$ to $5\,\mu$m long, and targets a signal-to-noise ratio of $3.7$ in $1\,\mu$s, compared with $0.52$ in the measurement that it cites. Its tolerance, a rotation of $10^{-4}$ during a measurement of $1\,\mu$s, corresponds to a splitting below about $0.07$\,peV, i.e., to a limit about 3000 times stricter than the limit that we obtain with the generous tolerance $\theta=2\sqrt p$ at the fastest dot readout. The splitting estimated for the purported tetron~\cite{Tetron2025} exceeds $0.07$\,peV more than $10^6$ times.

\section{Scope of the theorems}
\label{sec:scope}

The statements on poisoning and non-Clifford gates use only the algebra of Majorana operators, together with a weakly coupled bath for poisoning, and therefore hold for any Ising-type platform, including Majorana surface codes and chains of quantum dots~\cite{Leijnse2012}. The readout bound assumes in addition a signal-to-noise ratio that grows as the square root of the integration time and parity switching as a Poisson process (C2 and C3). It therefore holds for any platform that reads out its parities in this way, as the dispersive readout of the proposed devices does. Universal non-Abelian anyons, such as Fibonacci anyons~\cite{Freedman2002}, are not subject to the Clifford argument and are outside the scope of this work. Our bounds also do not rely on a slow-operation argument, since we prove that a counterdiabatic protocol reaches zero error in a two-level model (R15). All of our bounds concern single physical operations. Schemes at the level of error correction, such as Floquet codes built from native two-qubit parity measurements~\cite{Paetznick2023}, take the error and the duration of these operations as inputs and are otherwise outside the scope of this work.

\bibliography{refs_verified}